\documentclass{article}
\usepackage[style=ieee]{biblatex}
\appto{\bibsetup}{\emergencystretch=1.5em}
\usepackage{amsmath,amssymb,amsthm}

\usepackage{graphicx}
\usepackage{tikz}
\usetikzlibrary{arrows.meta, positioning, shapes, trees, calc, automata}
\usepackage{pgfplots}
\pgfplotsset{compat=1.18}

\usepackage{booktabs}  
\usepackage{array}     
\usepackage{multirow}  

\usepackage{algorithm}
\usepackage{algpseudocode}  

\usepackage{xcolor}
\usepackage{colortbl}  

\usepackage{pifont}  

\usepackage{fullpage}

\usepackage{hyperref}
\hypersetup{
  colorlinks=true,
  linkcolor=blue,
  citecolor=blue,
  urlcolor=blue
}

\newtheorem{theorem}{Theorem}[section]
\newtheorem{lemma}[theorem]{Lemma}
\newtheorem{corollary}[theorem]{Corollary}
\newtheorem{proposition}[theorem]{Proposition}

\theoremstyle{definition}
\newtheorem{definition}[theorem]{Definition}
\newtheorem{protocol}[theorem]{Protocol}

\theoremstyle{remark}
\newtheorem{remark}[theorem]{Remark}

\newcommand{\E}{\mathbb{E}}   
\newif\ifanonymous
\anonymousfalse
\newcommand{\repocite}{\ifanonymous~(anonymized for review)\else~\cite{sui-implementation}\fi}
\title{Multiplayer Lotteries Without Advanced Cryptography}
\ifanonymous
\author{Anonymous submission}
\else
\author{
Jonas Lindstr{\o}m$^{1}$,
Kostas Kryptos Chalkias$^{2}$,
Lam-Anh Phan$^{2}$\\
\\
$^{1}$Mysten Labs \qquad
$^{2}$CommandOSS
}
\fi

\begin{document}

\maketitle

\begin{abstract}
Tournament lotteries select winners on chain from the players alone: two players settle a duel by commit--reveal on secrets of their own, and the winners advance through a bracket with their aggregate weight. With one prize, equal stakes, and a bracket fixed in advance, such tournaments are known to be fair against coalitions of any size. We ask what fairness should mean when several prizes are paid, and whether it survives weighted stakes, pairings that the adversary chooses as the lottery runs, and players who join, top up, or exit.

For several prizes, fairness in expectation, the most that has been proved against an adversary, leaves the distribution of a coalition's winnings open. We define coalition dominance: for every coalition and every threshold, the probability that the coalition collects at least that much is at most its value in the ideal lottery. We show that the natural multi-winner designs, one tournament or network with several survivors and parallel tournaments, violate it, a property that the earlier works do not claim for them, and we prove that sequential rounds in which a win removes one ticket, and not the whole player, satisfy it when the tickets are fixed before the first round; with joins, top-ups, exits, or trades we obtain fairness in expectation only.

Both results rest on a composition theorem: a duel that is fair up to an error $\varepsilon$ yields an $n$-player lottery that is fair up to about $(n-1)\varepsilon$ for each prize, under adaptive pairing, late joins, top-ups, and early exits, with stake shares measured against a cap on the total stake. We instantiate it with a duel whose only cryptography is a hash function, which binds each commitment to its lottery, duel, and role, and we prove it fair in the random-oracle and quantum random-oracle models, on a chain that includes each transaction within a known delay. For an ideal oracle with 512-bit secrets and commitments and up to $2^{64}$ queries, $\varepsilon<2^{-186}$, and a reverse hash chain lets each player commit only once. The composition theorem, apart from its local-to-global lemma, the multi-winner analysis, and the classical random-oracle proofs are machine-checked in Lean~4, with exceptions that we state; the quantum proofs are by hand, with their extraction and one-way-to-hiding lemmas as hypotheses of the formalization, and the contract is tested against the model, not proved to refine it. We report the costs of a Sui implementation.
\end{abstract}

\section{Introduction}
\label{sec:intro}

On-chain lotteries require three properties at once: \emph{fairness}, so that a player's probability of winning is proportional to its stake; \emph{verifiability}, so that anyone can recompute the outcome from public data; and \emph{robustness}, so that the protocol cannot be stalled or biased by strategic behavior.  In the two-player setting, these goals are comparatively easy to achieve.  A standard commit-and-reveal protocol can already implement a fair duel between two players~\cite{bentov2014zero}.  The difficulty begins when we move from two players to many.

A direct reveal protocol among all $n$ players gives disproportionate power to the last revealer.  Once partial information about the outcome has become available, the last player can refuse to complete the protocol, thereby stalling the lottery or biasing the result in their favor.  This issue becomes even more severe when players collude.  The central challenge, then, is not merely how to generate randomness on-chain, but how to do so in a way that remains fair and auditable when many weighted players are involved.

Following PureLottery~\cite{ballweg2023purelottery} and Tyche~\cite{tyche}, we do not generate one large random outcome jointly across all players; we realize a \emph{weighted $n$-player lottery} through a binary tournament of duels.  Each player starts with a stake weight, and the protocol must select exactly one winner with probability proportional to that initial weight distribution.  Each duel in the bracket is itself a weighted duel between two players, or between two aggregate subtrees, which we call \emph{branches}, and the winner advances together with the aggregate weight of that branch.  In this way, the protocol recursively compresses the weighted population while preserving proportional fairness.

This perspective makes the protocol easy to explain.  The tournament is the protocol.  A weighted duel is simply the mechanism used to resolve each edge of the tree.  As a result, the main conceptual story is short: start with weighted players, aggregate them through weighted duels, and obtain one final winner whose probability of winning matches their original stake.  The cryptographic machinery is still necessary, but it supports the protocol rather than dominating its presentation.

Two questions motivate this work. The first concerns several prizes. The earlier analyses bound an honest player's expected payout, which leaves the distribution of a coalition's winnings open. In one tournament or network with several survivors, in parallel tournaments, and, under a reading that we state, in order randomization by commit--reveal, a coalition exceeds its ideal probability of reaching some threshold by where it places its tickets or by withholding a reveal (Section~\ref{sec:shortcuts}); these designs were not claimed to meet it.  Our analysis disagrees with a stated bound in two places: copying commitments against PureLottery's registration order (Section~\ref{sec:weighted-hash-duel}), and Tyche's perfect shuffling against a coalition, under our reading of its model (Proposition~\ref{prop:tyche-shuffle}). The second concerns the setting in which a lottery actually runs. For one prize, the fairness of a tournament of duels against coalitions is known when the stakes are equal and the bracket and the players are fixed in advance~\cite{miller2017zero,chung2021game}; a deployed lottery has weighted stakes, lets anyone pair the branches that are ready, and lets players join, top up, and exit while it runs. Along the way we note that, as written, the commitments of PureLottery and Tyche name neither the duel nor the role, a safeguard that Miller and Bentov already required~\cite{miller2017zero}; in PureLottery's unweighted two-player game, whose positions are known before the players commit, a player that copies its opponent's commitment raises its chance from $\tfrac12$ to $\tfrac34$ (Section~\ref{sec:weighted-hash-duel}). We read this as an omission in the published descriptions, not as a break of a deployed system. Our multi-winner lottery satisfies a notion about the whole distribution, coalition dominance; it rests on a composition theorem that covers weighted stakes, adaptive pairing, and dynamic participation; and our duel binds every commitment to its lottery, duel, and role, draws the winner from a fresh hash value, and is fair in the quantum random-oracle model.

\subsection{Related Approaches}
\label{sec:existing-solutions}

Randomness from outside the players, from beacons such as drand~\cite{drand}, block hashes~\cite{bonneau2015bitcoin}, threshold cryptography, delay functions or trusted hardware~\cite{vdf-lottery,threshold-lottery,fplotto,tee-consensus}, or a chain's native beacon~\cite{sui-random}, trusts a committee, an operator, or hardware; we treat it as a different trust model and compare only costs.  Lotteries in which the players produce the randomness themselves, by commit--reveal duels that turn an abort into a loss~\cite{cleve1986limits,andrychowicz2014secure,bentov2014zero}, were arranged as tournaments of duels by Miller and Bentov~\cite{miller2017zero} and Bartoletti and Zunino~\cite{bartoletti2017constant}, extended to $k$ winners by Uchizono et al.~\cite{uchizono2023constant}, to integer weights by PureLottery~\cite{ballweg2023purelottery,purelottery}, and to arbitrary payouts by Tyche~\cite{tyche}.  A line of work in cryptography studies the same tournament as game-theoretically fair leader election~\cite{chung2021game,komargodski2022logstar,klein2024impossibility}, including committee election with bounds in expectation~\cite{komargodski2022logstar}.  These works bound expected payouts, or the winning probability when there is one winner; none bounds the distribution of a coalition's payout when several prizes are paid, which is our starting point (Section~\ref{sec:multi}).  Appendix~\ref{app:related} discusses each family in detail, compares the guarantees of the tournament lotteries with ours (Table~\ref{tab:guarantees}), and states exactly what we claim about earlier work.

\subsection{Overview}
\label{sec:our-approach}

We present a practical protocol for a weighted $n$-player lottery that is self-contained, auditable, and easy to reason about.  The protocol organizes players into a binary tournament.  Each leaf corresponds to a player with some stake weight.  Each internal node is a weighted duel between two players or two branches.  If the left branch carries aggregate weight $W_L$ and the right branch carries aggregate weight $W_R$, then the left branch wins that duel with probability $W_L/(W_L+W_R)$ and the right branch wins with probability $W_R/(W_L+W_R)$.

This recursive composition is known; we prove it secure for any $\varepsilon$-fair duel and any adaptive schedule.  It turns a difficult many-player randomness problem into a sequence of simple local weighted decisions.

To implement each weighted duel on-chain, our main construction uses only hash commitments.  Each duel is a commit--reveal protocol: the two players first commit to private random secrets, later reveal them, and the contract combines the revealed values to derive the randomness of the duel.  The winner is then selected by reducing that randomness modulo the sum of the two aggregate weights.  Timeout rules ensure that a player that does not reveal forfeits rather than stalling the tournament.

Because the composition theorem uses only an abstract guarantee about each duel, other duels can be substituted.  A reverse hash chain, as in Tyche~\cite[Sec.~4.3]{tyche} and close to PureLottery's nested commitments~\cite[Sec.~5.2]{purelottery}, lets each player commit once, at registration, so that a duel takes two messages instead of four (Section~\ref{sec:chain}).  A VRF-based duel would also fit, but it needs an elliptic-curve proof verification in every duel and a validated long-term key for every player, and it is not post-quantum, while the chained hash duel matches its message count; we keep it in an appendix.

\subsection{Contributions}
\label{sec:contributions}

Our contributions are as follows. The first is our main result, the second is the tool it rests on, the third instantiates that tool with a hash function alone, and the fourth implements all three.

\begin{enumerate}
\item \textbf{Fairness with several winners.} We define coalition dominance (Definition~\ref{def:dominance}): for every coalition and every threshold, the probability of collecting at least that much is at most its ideal value. It implies fairness in expectation but not conversely, and with one prize our composition theorem gives it (Corollary~\ref{cor:one-prize}). We give a one-shot-deviation condition that suffices for it, with a partial converse (Theorem~\ref{thm:one-shot}) and derive a look-ahead obstruction (Lemma~\ref{lem:lookahead}). These explain why the natural shortcuts fail it: one tournament stopped early, Tyche's shuffling network, parallel tournaments with or without reruns, and, if the order is recomputed from the valid reveals, order randomization by commit--reveal (Section~\ref{sec:shortcuts}); none of the earlier works proves it. We prove that sequential rounds with ticket counters satisfy it, with error $(n-1)\varepsilon\sum_{r=1}^{k}T/(T-r+1)$, at most $k(n-1)\varepsilon\,T/(T-k+1)$ (Theorem~\ref{thm:sequential}). Between rounds, players may top up, join, or sell tickets for an early payout, at a price that leaves every other player's expected payout unchanged (Proposition~\ref{prop:trading}); we show by example that such trades do not preserve coalition dominance. Table~\ref{tab:prior-in-model} places each earlier construction in this model and records what each source says about the property.

\item \textbf{A generic composition theorem.} We define an $\varepsilon$-fair weighted duel (Definition~\ref{def:eps-fair-duel}). We prove that any such duel, composed through a tournament in which winners carry aggregate weight, yields an $n$-player lottery in which every honest player's expected payout is at least the stake it contributed, and its winning probability at least its stake share, both up to $(n-1)\varepsilon$, where with late joins and top-ups the share is measured against the cap $W$ on the total stake (Theorem~\ref{thm:main-fairness}), and a coalition wins with probability at most its stake share plus $(n-1)\varepsilon$ (Corollary~\ref{cor:coalition}). The bounds of Theorem~\ref{thm:main-fairness} hold against coalitions and adaptively chosen pairings, and they cover early exits at any time, late joins, and stake top-ups; Corollary~\ref{cor:coalition} assumes that honest players do none of these. For equal stakes, a fixed bracket, and no joins, top-ups, or exits, the two bounds correspond to the two notions of game-theoretic fairness of Chung et al.~\cite{chung2021game}; what is new is that they hold for weighted stakes, an adaptive schedule, and dynamic participation, and for any duel that meets Definition~\ref{def:eps-fair-duel}. The composition step is machine-checked in Lean~4; the local-to-global lemma (Lemma~\ref{lem:local-global}) and the link between the model and the contract are proved by hand (Section~\ref{sec:formal}). We also show that a player's funds are released within one duel after it requests its exit, that no creator can lock stakes, and that a lottery ends after at most $n-1$ duels (Proposition~\ref{prop:liveness}).

\item \textbf{A hash-only duel with quantum security.} We give a weighted duel built from a hash function alone and prove it $\varepsilon$-fair (Definition~\ref{def:eps-fair-duel}) in the random-oracle model (Theorem~\ref{thm:hash-duel}). Because it uses no number-theoretic assumption, it is a natural post-quantum instance; we prove it $\varepsilon$-fair in the quantum random-oracle model as well and give parameters (Theorem~\ref{thm:hash-duel-qrom}). End-to-end post-quantum security also needs post-quantum transaction authentication on the chain. A reverse hash chain, which Tyche uses with a bracket fixed in advance~\cite[Sec.~4.3]{tyche} and which PureLottery's nested commitments anticipate~\cite[Sec.~5.2]{purelottery}, reduces the commitments to one per player and the messages per duel to two; we adapt it to adaptive pairing and prove it in both models (Theorem~\ref{thm:chain-duel} and Proposition~\ref{prop:chain-lift}). Adaptive pairing has a price: a chain needs $k(n-1)$ links for $k$ prizes and at most $n$ entries, instead of about $\log_2 n$ (Lemma~\ref{lem:chain-supply}). By the composition theorem, the fairness of the whole lottery then rests on the hash function alone.

\item \textbf{An implementation.} We implement the single-winner lottery, and the multi-winner lottery with fresh commitments or hash chains and with trading between rounds, as smart contracts\repocite{}, and measure their costs (Appendix~\ref{sec:practical-implementation}). A VRF-based duel also satisfies the interface (Appendix~\ref{app:vrf-extension}); we include it for comparison.
\end{enumerate}

Neither the tournament reduction nor its weighted form is new: the reduction underlies the equal-stake lotteries of Miller and Bentov~\cite{miller2017zero} and of Bartoletti and Zunino~\cite{bartoletti2017constant} and the leader election of Chung et al.~\cite{chung2021game}, and PureLottery~\cite{ballweg2023purelottery} and Tyche's single-winner lottery~\cite{tyche} carry weights through the bracket as we do. The reverse hash chain of Section~\ref{sec:chain} is not new either: for a bracket fixed in advance, PureLottery commits once through a chain of nested commitments~\cite[Sec.~5.2]{purelottery}, and Tyche commits to a hash chain~\cite[Sec.~4.3]{tyche}. These works fix the bracket and the set of players in advance, and all but Chung et al.\ argue fairness for one specific duel. Tyche also has a generic composition theorem~\cite[Thm.~2]{tyche}: every correct monotonic shuffling network whose swappers run its duel is fair in expectation for every monotone payout. That theorem is generic in the network and the payout, for a fixed duel and a fixed schedule; ours is generic in the duel and the schedule, for one prize, and Section~\ref{sec:multi} extends it to several prizes drawn in sequence. What we add concerns first several prizes: expected-payout fairness, the notion of Tyche, leaves the distribution of a coalition's payout open, coalition dominance closes this gap, and sequential rounds with ticket counters achieve it (Section~\ref{sec:multi}). With a single prize our probability bounds already close the gap (Appendix~\ref{app:related}). For one prize we add an instance-independent formulation with a short proof that covers adaptive pairing, late joins, top-ups, and early exits, a payout bound for players who exit at any time, and a liveness bound; and a hash-only instance with an analysis in the quantum random-oracle model, which these works do not address (Table~\ref{tab:guarantees}). Table~\ref{tab:prior-in-model} states each earlier construction, single- and multi-winner, in our model, together with what our results say about it.

\subsection{Organization}
\label{sec:organization}

Section~\ref{sec:n-player-duel} introduces the weighted $n$-player lottery with a small example.  Section~\ref{sec:tournament} fixes the model, defines the weighted-duel interface, and proves the composition theorem.  Section~\ref{sec:multi} treats several winners for any $\varepsilon$-fair duel: it defines coalition dominance, shows which natural designs fail it, proves that sequential rounds with ticket counters meet it, and adds top-ups, joins, and early payouts between rounds.  Section~\ref{sec:hash-duel} gives the hash-based duel, proves it fair in the random-oracle model and against quantum adversaries, and reduces the commitments to one per player.  Section~\ref{sec:contract} states what the contract must enforce, proves liveness, bounds \emph{griefing}, the fees that an adversary can make honest players pay, and describes the machine-checked proofs.  The appendices discuss the closest work in detail (Appendix~\ref{app:related}), give the proofs deferred from the body (Appendix~\ref{app:deferred}), bound the modulo bias, give the VRF-based instance, collect robustness remarks, describe our implementation and its costs, cover further related work and the details of the counterexamples of Section~\ref{sec:shortcuts} (Appendix~\ref{sec:related-work}), and summarize what is machine-checked.

\section{The Weighted \texorpdfstring{$n$}{n}-Player Lottery}
\label{sec:n-player-duel}

A \emph{weighted $n$-player lottery} takes $n$ players with positive stake weights $w_1,\dots,w_n$ and returns one winner, where $P_i$ wins with probability $w_i/W$ for $W=\sum_j w_j$.  We want to realize it on-chain, without an external randomness beacon and robustly against aborts.  Instead of sampling the winner globally, we compose \emph{weighted duels} in a binary tournament.

\label{sec:n-player-example}
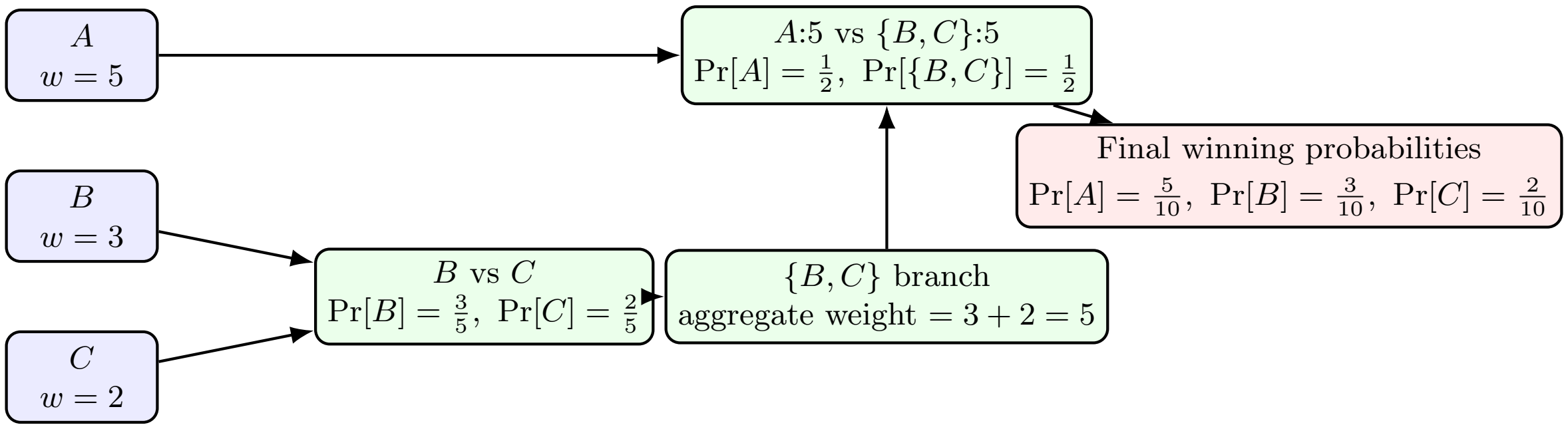
\begin{figure}[t]
\centering
\begin{tikzpicture}[
    >=Latex,
    font=\small,
    player/.style={draw, rounded corners, thick, minimum width=1.5cm, minimum height=0.9cm, align=center, fill=blue!8},
    branch/.style={draw, rounded corners, thick, minimum width=2.1cm, minimum height=0.9cm, align=center, fill=green!8},
    outcome/.style={draw, rounded corners, thick, minimum width=2.5cm, minimum height=1.0cm, align=center, fill=red!8},
    lbl/.style={font=\small}
]

\node[player] (A) at (0,2.5) {$A$\\$w=5$};
\node[player] (B) at (0,0.9) {$B$\\$w=3$};
\node[player] (C) at (0,-0.7) {$C$\\$w=2$};

\node[branch] (BCduel) at (4,0.1) {$B$ vs $C$\\$\Pr[B]=\frac{3}{5},\ \Pr[C]=\frac{2}{5}$};

\node[branch] (BCagg) at (8,0.1) {$\{B,C\}$ branch\\aggregate weight $=3+2=5$};

\node[branch] (Final) at (8,2.5) {$A{:}5$ vs $\{B,C\}{:}5$\\$\Pr[A]=\frac{1}{2},\ \Pr[\{B,C\}]=\frac{1}{2}$};

\node[outcome] (Result) at (12,1.3) {Final winning probabilities\\[2pt]
$\Pr[A]=\frac{5}{10},\ \Pr[B]=\frac{3}{10},\ \Pr[C]=\frac{2}{10}$};

\draw[->, thick] (B) -- (BCduel);
\draw[->, thick] (C) -- (BCduel);
\draw[->, thick] (BCduel) -- (BCagg);
\draw[->, thick] (A) -- (Final);
\draw[->, thick] (BCagg) -- (Final);
\draw[->, thick] (Final) -- (Result);

\end{tikzpicture}
\caption{A simple weighted $3$-player lottery. Players $B$ and $C$ first resolve a weighted duel; their branch then advances with aggregate weight $3+2=5$ and faces $A$ in the final. The resulting winning probabilities remain exactly proportional to the original stake distribution.}
\label{fig:three-player-example}
\end{figure}
Suppose that $A$, $B$, and $C$ have weights $5$, $3$, and $2$, so $W=10$ and the target is $\Pr[A]=\tfrac{5}{10}$, $\Pr[B]=\tfrac{3}{10}$, $\Pr[C]=\tfrac{2}{10}$ (Figure~\ref{fig:three-player-example}).  Let $B$ and $C$ play first: $B$ wins with probability $\tfrac35$ and $C$ with probability $\tfrac25$.  The winner enters the final not with its own weight but with the aggregate weight $3+2=5$ of the branch $\{B,C\}$, so the final is a duel between two branches of weight $5$, each won with probability $\tfrac12$.  Hence $\Pr[A]=\tfrac12$, $\Pr[B]=\tfrac35\cdot\tfrac12=\tfrac{3}{10}$, and $\Pr[C]=\tfrac25\cdot\tfrac12=\tfrac{2}{10}$, exactly proportional to the weights.

In general, a branch of aggregate weight $W_L$ beats a branch of aggregate weight $W_R$ with probability $W_L/(W_L+W_R)$, and the winner advances with weight $W_L+W_R$.  Once a subtree is resolved, the rest of the tournament needs only its current representative, the player that won it, and its aggregate weight, the sum of the weights below it; how the subtree was resolved no longer matters.  By induction over the tree, with ideal duels every player wins with probability proportional to its weight.

\section{Tournament Construction and Main Fairness Guarantee}
\label{sec:tournament}

This section states the tournament as an algorithm, fixes the model and the interface that a duel must satisfy, and proves the composition theorem.

\subsection{Tournament Construction}
\label{sec:tournament-construction}
\begin{figure}[t]
\centering
\begin{tikzpicture}[
    >=Latex,
    font=\small,
    leaf/.style={draw, rounded corners, thick, minimum width=1.5cm, minimum height=0.85cm, align=center, fill=blue!8},
    nodebox/.style={draw, rounded corners, thick, minimum width=2.2cm, minimum height=0.95cm, align=center, fill=green!8},
    rootbox/.style={draw, rounded corners, thick, minimum width=2.5cm, minimum height=1.0cm, align=center, fill=red!8}
]

\node[leaf] (P1) at (0,0) {$P_1$\\$w_1$};
\node[leaf] (P2) at (2.2,0) {$P_2$\\$w_2$};
\node[leaf] (P3) at (5.8,0) {$P_3$\\$w_3$};
\node[leaf] (P4) at (8.0,0) {$P_4$\\$w_4$};

\node[nodebox] (L) at (1.1,2.0) {left subtree\\weight $W_L=w_1+w_2$};
\node[nodebox] (R) at (6.9,2.0) {right subtree\\weight $W_R=w_3+w_4$};

\node[rootbox] (Root) at (4.0,4.2) {root duel\\$\Pr[\text{left}]=\frac{W_L}{W_L+W_R}$\\$\Pr[\text{right}]=\frac{W_R}{W_L+W_R}$};

\draw[->, thick] (P1) -- (L);
\draw[->, thick] (P2) -- (L);
\draw[->, thick] (P3) -- (R);
\draw[->, thick] (P4) -- (R);
\draw[->, thick] (L) -- (Root);
\draw[->, thick] (R) -- (Root);

\node[draw, dashed, rounded corners, inner sep=6pt, align=left] at (11.2,2.2) {After a subtree is resolved,\\future duels only need:\\
(1) its representative\\
(2) its aggregate weight};

\end{tikzpicture}
\caption{Tournament composition for the weighted $n$-player lottery. Each internal node compares two branches using only their aggregate weights. Once a subtree has been resolved, its internal history no longer affects future duels beyond its representative and aggregate weight.}
\label{fig:tournament-composition}
\end{figure}
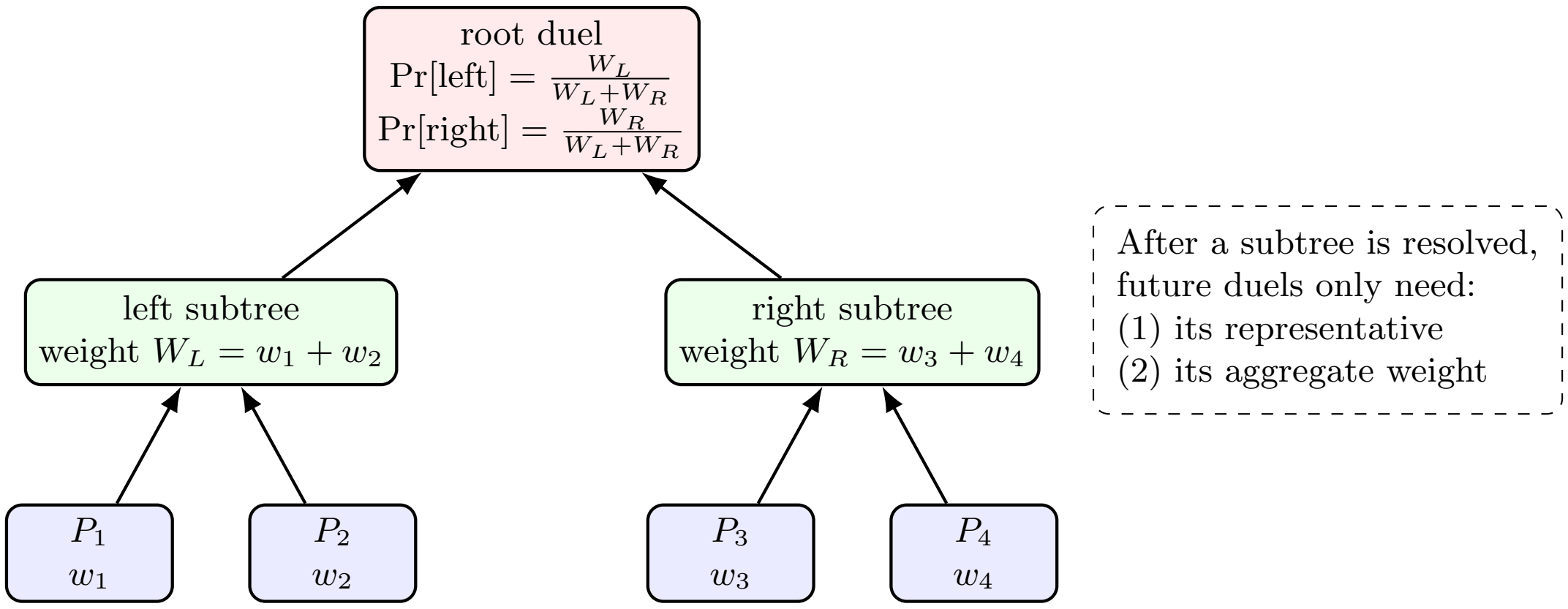
Algorithm~\ref{alg:tournament-winner-selection} works with \emph{branches}.  A branch is a set of players that has been reduced to one of them, its \emph{representative}, which carries the branch's \emph{aggregate weight}, the sum of the weights of its players; initially every player is its own branch.  The \emph{frontier} is the set of branches that remain in the lottery, are not in an open duel, and have not requested an exit.  Any two branches of the frontier can be paired, so the tree of Figure~\ref{fig:tournament-composition} is built while the lottery runs and need be neither balanced nor fixed in advance.  The winner of a duel replaces both inputs and carries their aggregate weight, and the lottery ends when one branch remains.
\begin{algorithm}[t]
\caption{Tournament Winner Selection}
\label{alg:tournament-winner-selection}
\begin{algorithmic}[1]
\State \textbf{Input:} players $P_1,\dots,P_n$ with weights $w_1,\dots,w_n$
\State Initialize the frontier
\[
\mathcal{F} \gets \{(P_1,w_1),\dots,(P_n,w_n)\}.
\]
\While{$|\mathcal{F}|>1$}
    \State Select two frontier branches $(F_L,W_L)$ and $(F_R,W_R)$; $F_L$ plays role $A$.
    \State Run an $\varepsilon$-fair weighted duel (e.g., $\mathsf{WD}_H$) between $F_L$ and $F_R$ with weights $W_L,W_R$.
    \State Remove both input branches.
    \If{the duel returns a winner $F^\star$}
        \State Insert $(F^\star,W_L+W_R)$ into the frontier.
    \Else
        \State Insert $(F_L,W_L+W_R)$ into the frontier (both players are corrupted; Appendix~\ref{app:mutual-abort}).
    \EndIf
\EndWhile
\State \Return the representative of the sole remaining branch, if one exists.
\end{algorithmic}
\end{algorithm}
\subsection{Model and the Weighted-Duel Interface}
\label{sec:model}

\paragraph{Players and adversary.}  At most $n$ players $P_1,\dots,P_n$ take part; $n$ counts all registrations, including late joins, and is at most $W$ divided by the minimum stake.  Each registration is an \emph{entry}; an address may own several entries, and the model treats each entry as a player, so $P_1,\dots,P_n$ are the entries.  Player $P_i$ registers with stake $w_i\in\mathbb{N}_{>0}$, and $c_i$ denotes the total stake it actually contributes, including top-ups; $c_i$ may be random, since an eliminated player cannot top up.  $W$ is a bound on the total stake ever contributed, fixed before the lottery starts; the contract enforces it as a cap (Section~\ref{sec:contract}).  Without joins or top-ups, $c_i=w_i$ and we take $W=\sum_j w_j$.  A fixed bound is needed because the adversary may decide adaptively whether to join (Appendix~\ref{app:dynamic-join-formal}).  An adversary statically corrupts a set of addresses, fixed before the lottery starts, and controls their actions; $C$ is the set of entries that these addresses own, including entries they register later, and honest players follow the protocol.  An \emph{honest execution} is one in which every player does.  The adversary also schedules the tournament: it chooses which two frontier branches are paired next, which branch plays which role, and when each duel is opened.  Honest players choose their top-ups and the time of an early exit by any strategy, possibly depending on the public history.  A branch can top up only while it is not in an open duel, which the contract enforces, and an exit requested during a duel takes effect once that duel is resolved.

\paragraph{Chain.}  The chain is an ordered public bulletin board that executes the contract correctly.  We assume a known bound $\Delta$ such that a transaction submitted by an honest player is included within time $\Delta$.  Every duel deadline lies at least $\Delta$ after the event that starts it, and honest players stay online for the duration of the lottery; in particular, an honest player must answer within every commit and reveal window of its duels, at times chosen by the adversary.  Censorship beyond $\Delta$ is outside the model (Appendix~\ref{rem:appendix-censorship}).

\paragraph{Threat model in brief.}  The adversary corrupts a set of addresses fixed before the lottery starts, and with them the set $C$ of at most $n-1$ entries that these addresses own and sees every transaction as soon as it is submitted, before it is included.  It may order transactions, front-run, and delay the transactions of honest players, but each of them is included within $\Delta$ of its submission; it also decides which branches are paired and when each duel is opened.  Honest players keep their secrets private, sample fresh secrets, and stay online, answering within every window; the contract enforces windows longer than $\Delta$.  The chain executes the contract correctly and authenticates transactions.  We assume no honest majority among the players, no honest creator, and no operator or service outside the chain.  Every step that is not a payout to a specific player (starting the tournament, opening a duel, claiming an expired timeout, executing a requested exit, finalizing) can be taken by anyone, so an honest player can always push the lottery forward itself (Proposition~\ref{prop:liveness}).  Fairness needs only that each honest player's own transactions are included within $\Delta$; liveness also needs some party to take these steps, and Table~\ref{tab:liveness} lists which guarantee rests on which assumption.  Censorship of an honest player for longer than $\Delta$ (Appendix~\ref{rem:appendix-censorship}), corruption during the lottery, and a chain that executes incorrectly or forks are outside the model.

\begin{definition}[$\varepsilon$-fair weighted duel]
\label{def:eps-fair-duel}
A \emph{weighted duel} is a two-player protocol with deadlines, run between the representatives $A$ and $B$ of two branches with aggregate weights $w_A$ and $w_B$.  A player \emph{aborts} a duel if it misses one of its deadlines, and it \emph{forfeits} the duel if it aborts and its opponent does not; the duel then outputs the opponent.  With ideal duels, to forfeit is to choose to lose.  A duel in which both players abort is a \emph{mutual abort}, which is not a forfeit.  The duel terminates with an output in $\{A,B\}$ unless both players abort; in that case an instance may output either player or nothing.  Consider a whole lottery that uses this duel at every internal node, with any adversary as above and any strategies of the honest players.  A \emph{selection rule} decides, each time a duel is opened and as a function of the public history (the chain transcript up to and including the opening transaction) and of $C$, whether to mark one of its roles whose player is honest; it may also depend on parameters fixed in advance, such as a set $S\supseteq C$, a threshold $t$, or an index $j$, and it marks at most one duel in the whole lottery.  Let $D$ be the event that a duel is marked, and let $w$ and $N$ be the aggregate weight of the marked player's branch and the total weight of that duel, fixed when it is opened.  The duel is \emph{$\varepsilon$-fair} if, for every such lottery and every selection rule,
\[
\E\Big[\mathbf{1}[D]\,\big(N\,\mathbf{1}[\text{the marked player wins the marked duel}]-w\big)\Big]\;\ge\;-\varepsilon W.
\]
\end{definition}

For a single duel with fixed weights and a uniformly random winner selection, the left side is $0$, so the definition asks that no adversary can push the honest player's expected gain in weight below $-\varepsilon W$.  We use two rules: the rule that marks $P$'s $k$-th duel, if $P$ plays one (Theorem~\ref{thm:main-fairness}), and the rule that marks the honest player of the $j$-th duel with exactly one honest player (Corollary~\ref{cor:coalition}).  Because the definition averages over the history rather than conditioning on it, it is also meaningful for quantum adversaries.  For $\mathsf{WD}_H$ the error cannot be made proportional to $\Pr[D]$: whoever opens a duel knows its context before submitting the opening transaction, so an adversary can search for two role-$B$ openings with the same commitment under that context and open the marked duel only if the search succeeds.  Then $\Pr[D]$ is the success probability of the search, while the expected loss given $D$ is $w_Aw_B/N$.

\paragraph{A local sufficient condition.}  Definition~\ref{def:eps-fair-duel} is the form that the composition proof consumes, but it is no harder to establish than a game on a single duel whose context the adversary chooses.  \begin{definition}[Local game]
\label{def:local-game}
Fix a role $r\in\{A,B\}$ and resources, for example a bound on the number of oracle calls.  The \emph{local game} with an adversary $\mathcal{B}$ has two stages.
\begin{enumerate}
    \item \emph{Choose.}  $\mathcal{B}$ gets the oracles of the instance (for $\mathsf{WD}_H$, the random oracle) and an oracle that runs the honest player, with its long-term keys, in duels with any contexts of $\mathcal{B}$'s choice.  It outputs a bit $m$ and the context $\mathsf{ctx}$ of a duel that has not been run, which fixes $w_A$, $w_B$, and $N=w_A+w_B\le W$.
    \item \emph{Play.}  $\mathcal{B}$ plays that duel, in the role other than $r$, against an honest player in role $r$ that uses fresh randomness, and keeps both oracles.
\end{enumerate}
The duel is \emph{locally $\delta_r$-fair} if $\E[m\,(N\,\mathbf 1[\text{the honest player wins}]-w_r)]\ge-\delta_r W$ for every $\mathcal{B}$ with the given resources.
\end{definition}

\begin{lemma}[Local to global]
\label{lem:local-global}
Suppose that an honest player uses fresh randomness in each duel and that its messages in a duel depend only on that randomness, its long-term keys, and the duel's context, which is unique.  Let the duel be locally $\delta_A$-fair and locally $\delta_B$-fair against adversaries with the resources of a whole lottery.  If honest players have no long-term keys, the duel is $(\delta_A+\delta_B)$-fair.  If they have long-term keys, the bound of Definition~\ref{def:eps-fair-duel} holds with $\varepsilon=\delta_A+\delta_B$ for every selection rule that marks only duels of one fixed player, and the duel is $(n-|C|)(\delta_A+\delta_B)$-fair.
\end{lemma}

\begin{proof}
Fix an adversary, the honest players' strategies, and a selection rule; if honest players have long-term keys, let the rule mark only duels of one fixed honest player $P$.  Splitting the rule into the part that keeps only marks of role $A$ and the part that keeps only marks of role $B$ splits the left side of Definition~\ref{def:eps-fair-duel} into two terms, so it suffices to bound the role-$r$ term by $-\delta_rW$.  The local adversary $\mathcal{B}$ runs the whole lottery internally.  It plays the corrupted players, the contract, and every honest player, sampling their keys and randomness itself, except that, with long-term keys, $P$ is the honest player of the local game: $\mathcal{B}$ registers its public key and runs its unmarked duels through the oracle.  When the rule marks a duel in which the marked player has role $r$, $\mathcal{B}$ outputs $m=1$ and the duel's context, relays the messages of the external honest player in that duel, and continues the lottery to the end; if the lottery ends without such a mark, $\mathcal{B}$ outputs $m=0$.  Because the mark is decided when the duel is opened, and the marked player's randomness in that duel is fresh and unused before, $\mathcal{B}$'s simulation has exactly the distribution of the real lottery, with $m=\mathbf 1[D^r]$.  The two expectations are therefore equal.  Finally, with long-term keys, an arbitrary rule is the sum of its at most $n-|C|$ parts that keep only the marks of one honest player, and each part is a rule of the kind just treated.
\end{proof}

For $\mathsf{WD}_H$ an honest player has no long-term key, so the second oracle is not needed, and the local game is the experiment of Theorem~\ref{thm:hash-duel} with an adversarially chosen context; our Lean development checks this reduction for $\mathsf{WD}_H$ in the ROM, including the re-sampling of the marked player's secret (Section~\ref{sec:formal}).  For the VRF-based duel the oracle supplies the honest player's outputs and proofs on other inputs, which is the full-pseudorandomness experiment (Appendix~\ref{app:vrf-extension}).

The ideal weighted duel of Definition~\ref{def:ideal-weighted-duel} is $0$-fair.  The hash-based duel of Section~\ref{sec:hash-duel} and the VRF-based duel of Appendix~\ref{app:vrf-extension} are $\varepsilon$-fair for negligible $\varepsilon$.  Nothing below depends on how a duel is implemented.

\subsection{Fairness}
\label{sec:main-fairness}

\begin{theorem}[Composition]
\label{thm:main-fairness}
Run the tournament of Algorithm~\ref{alg:tournament-winner-selection} with an $\varepsilon$-fair weighted duel at every internal node, under any pairing schedule chosen adaptively by the adversary, and assume that the lottery ends, which any honest player can ensure by opening the duels and claiming expired timeouts itself (Proposition~\ref{prop:liveness}).  Let $P_i$ be honest, and let $X_i$ be its payout from the \emph{staked funds}, the stakes of the players without the \emph{seed prize}, an optional amount that the creator adds to the pot: the aggregate weight it receives if it exits early, the final aggregate weight if it wins, and $0$ if it is eliminated.  Then
\[
\E[X_i]\;\ge\;\E[c_i]-(n-1)\,\varepsilon W .
\]
If $P_i$ does not exit early, then
\[
\Pr[P_i \text{ wins}] \;\ge\; \frac{\E[c_i]}{W}-(n-1)\,\varepsilon .
\]
With ideal duels, no forfeits or mutual aborts, and no joins, top-ups, or early exits, $\Pr[P_i \text{ wins}]=w_i/W$ for every $i$.
\end{theorem}

\begin{proof}
Track the aggregate weight $X_i(t)$ of $P_i$'s branch and the stake $c_i(t)$ that $P_i$ has contributed, both after the $t$-th event (duel resolution, join, top-up, or exit), with $X_i(t)=0$ once $P_i$ is eliminated.  At registration $X_i=c_i=w_i$.  A top-up raises $X_i$ and $c_i$ by the same amount, and events that do not involve $P_i$'s branch change neither.  So $X_i-c_i$ changes only in $P_i$'s duels.  Let $D_k$ be the event that $P_i$ plays a $k$-th duel, and $w^{(k)}$ and $N^{(k)}$ the aggregate weight of its branch and the total weight of that duel; the duel changes $X_i-c_i$ by $N^{(k)}\mathbf{1}[P_i\text{ wins}]-w^{(k)}$.  Stopping the process when $P_i$ exits, is eliminated, or the lottery ends,
\[
X_i-c_i\;=\;\sum_{k\ge 1}\mathbf{1}[D_k]\,\big(N^{(k)}\,\mathbf{1}[P_i\text{ wins its $k$-th duel}]-w^{(k)}\big).
\]
$P_i$ plays at most $n-1$ duels, since each one eliminates another player.  Taking expectations and applying Definition~\ref{def:eps-fair-duel} with the rule that marks $P_i$'s $k$-th duel, for each $k$, gives $\E[X_i]\ge\E[c_i]-(n-1)\varepsilon W$.  The schedule, the joins, and the exit time may depend on the history in any way; Definition~\ref{def:eps-fair-duel} already quantifies over all such adversaries and strategies.

If $P_i$ does not exit early, the single branch left at the end carries weight $W_T\le W$, and $X_i=W_T$ if $P_i$ wins and $0$ otherwise.  Hence $\mathbf{1}[P_i\text{ wins}]=X_i/W_T\ge X_i/W$, and taking expectations gives the second bound.  With ideal duels and no forfeits every term of the sum has expectation $0$, and with no mutual aborts, joins, top-ups, or early exits $W_T=W$ and $c_i=w_i$, so both bounds hold with equality.
\end{proof}

Theorem~\ref{thm:main-fairness} does not assume a fixed or balanced bracket, so it covers lazy frontier execution, late joins, and stake top-ups (Section~\ref{sec:contract}).  Its first bound is the natural guarantee for a player who may exit at any time: for every exit strategy, its expected payout is at least its expected contribution, up to the duel error. The bound concerns the unconditional expectation; it does not say that the payout given an exit at a particular time is at least the stake. Since the ideal share depends only on the total stake, splitting or merging stake across entries does not change the guaranteed share; it changes only the error term, through the number $n$ of entries.  Without joins, top-ups, or early exits, a player's payout from the staked funds is either $0$ or $W$, so the second bound also says that its payout stochastically dominates that of the ideal lottery up to $(n-1)\varepsilon$, the notion used by Miller and Bentov~\cite{miller2017zero}.  Transaction fees are paid on top of the stakes and are not part of the payout (Appendix~\ref{sec:practical-implementation}).

\paragraph{Shares are relative to the cap.}  With late joins or top-ups enabled, $W$ is the cap on the total stake, not the stake deposited, so the probability bound can be far below the realized share: a player that stakes $100$ of the $200$ deposited, under a cap of $10^6$, is guaranteed a winning probability of only about $10^{-4}$ by the second bound.  The expectation bound still returns its stake up to $(n-1)\varepsilon W$, and without joins or top-ups $W$ is the total stake and the bound is the stake share.  We therefore call the guarantees with dynamic participation fairness in expectation relative to the cap.

\begin{corollary}[Coalitions]
\label{cor:coalition}
Suppose that no honest player joins late, tops up, or exits early, and let $W_H$ be the honest players' total stake.  Then
\[
\Pr[\text{the winner is in } C]\;\le\;1-\frac{W_H}{W}+(n-1)\,\varepsilon .
\]
Without joins or top-ups, $1-W_H/W=W_C/W$, where $W_C$ is the coalition's stake.
\end{corollary}

\begin{proof}
Let $X_H$ be the total weight of the honest branches; initially $X_H=W_H$.  A duel between two honest players only moves weight between them, since neither misses a deadline, and duels between corrupted players, as well as their joins, top-ups, and exits, leave $X_H$ unchanged.  So $X_H$ changes only in duels with exactly one honest player, by $N\,\mathbf{1}[\text{the honest player wins}]-w$.  For $j\le n-1$, apply Definition~\ref{def:eps-fair-duel} with the rule that marks the honest player of the $j$-th opened duel with exactly one honest player.  At most $n-1$ duels are played, so at the end $\E[X_H]\ge W_H-(n-1)\varepsilon W$.  The total weight of all branches never exceeds $W$, and $X_H=0$ whenever the winner is in $C$, so $\mathbf 1[\text{the winner is in }C]\le 1-X_H/W$; taking expectations gives the claim.
\end{proof}

Summing the second bound of Theorem~\ref{thm:main-fairness} over the honest players would give the weaker error $(n-|C|)(n-1)\varepsilon$; counting duels instead of players removes the factor $n-|C|$.  For the VRF-based duel the value of $\varepsilon$ for this rule contains the factor $n-|C|$ itself (Appendix~\ref{app:vrf-extension}).

\begin{remark}
\label{rem:refined-loss}
For the instances in this paper, the loss $\varepsilon$ has two parts: the modulo bias $\mu$, which arises only in duels that are actually played, and the probability of the bad events in the proofs of Theorems~\ref{thm:hash-duel} and~\ref{thm:hash-duel-qrom}.  Keeping the first part separate in the proof of Theorem~\ref{thm:main-fairness} gives $\Pr[P_i\text{ wins}]\ge\E[c_i]/W-\mu\,\E[d_i]-(n-1)\,\varepsilon'$, where $d_i$ is the number of duels $P_i$ plays and $\varepsilon'=\varepsilon-\mu$ (the bad-event terms of the lift in Section~\ref{sec:hash-duel-rom}, or $2\varepsilon_{\mathrm{bad}}$ in the QROM).
\end{remark}

\subsection{Complexity}
\label{sec:tournament-complexity}

The tournament also has a clean operational structure.

A binary tournament on $n$ leaves contains exactly $n-1$ internal nodes, so the protocol performs $O(n)$ duel executions in total.  The \emph{depth} of a bracket is the length of its longest chain of duels in which each duel needs the winner of the one before.  Duels that do not depend on each other can run in parallel, in \emph{layers}.  A balanced bracket has depth
\[
O(\log n).
\]
The contract does not fix the bracket, so the depth depends on the pairing schedule: it is at least $\lceil\log_2 n\rceil$, with equality when the branches are paired layer by layer as in a balanced bracket, and at most $n-1$ under an adversarial schedule. Pairing branches as soon as they are ready need not give a balanced bracket when duels take different times: with $n=8$, the winners of the first two first-layer duels to end may meet while the other two are still running, and the winner of that duel may then meet the two remaining branches one after the other, a chain of four duels.  Anyone may open a duel between two frontier branches, so honest players and third parties can pair branches as soon as they enter the frontier.

\section{Multiple Winners}
\label{sec:multi}

Theorem~\ref{thm:main-fairness} and Corollary~\ref{cor:coalition} are probability bounds, and with one prize they say everything: every payout is either $0$ or the whole pot.  Many applications pay several prizes, for example several committee seats or several equal rewards.  This section asks what fairness should mean then, shows why the natural shortcuts, some of them sketched in earlier work, do not provide it (one of them under a reading that we state), and gives a construction from any $\varepsilon$-fair duel that does.

\subsection{Coalition Dominance}
\label{sec:dominance}

Measure stakes in \emph{tickets}, multiples of a minimum stake, and let $T$ be the total number of tickets.  The ideal lottery $\mathcal{F}$ pays $k$ prizes $p_1\ge p_2\ge\dots\ge p_k\ge 0$ by drawing $k$ tickets uniformly without replacement; the player holding the $j$-th ticket drawn receives $p_j$.  For a set $S$ of players, let $X_S$ be its total payout in the protocol and $X^*_S$ its payout under $\mathcal{F}$.

\begin{definition}[Coalition dominance]
\label{def:dominance}
A lottery protocol is \emph{$\delta$-dominated} by $\mathcal{F}$ if, for every adversary corrupting a set $C$, every set $S\supseteq C$, and every $t\in\mathbb{R}$,
\[
\Pr[X_S\ge t]\;\le\;\Pr[X^*_S\ge t]+\delta .
\]
\end{definition}

Equivalently, $\E[u(X_S)]\le\E[u(X^*_S)]+\delta\,(\sup u-\inf u)$ for every non-decreasing utility $u$; that is, $X^*_S$ dominates $X_S$ in the first-order stochastic order, up to $\delta$. Miller and Bentov ask that an honest player's payout stochastically dominate its ideal payout with one prize~\cite{miller2017zero}; the definition asks it of every coalition's payout, bounded from above, with several prizes, and the honest-player form follows below.  So no coalition gains in any respect it values more of: expected payout, a guaranteed minimum, the chance of at least one seat, or an external reward that the creator or another contract pays whenever the coalition holds a winning ticket.  The definition also protects honest players: taking $S$ to be all players except an honest $P_i$, and using $X_i=\sum_j p_j-X_S$ and that payouts take finitely many values, gives $\Pr[X_i\ge t]\ge\Pr[X^*_i\ge t]-\delta$.  Because $\mathcal{F}$ depends only on ticket counts, the bound does not change when an address splits its stake across entries.  Under $\mathcal{F}$ a player with several tickets may win several prizes; for committee seats that must go to distinct players, the ideal would draw players instead, and our results are stated for $\mathcal{F}$ as defined.

\paragraph{A simulation-based alternative.}  A stronger definition would compare the real lottery with an ideal one in which the adversary may only discard tickets of corrupted players, adaptively as the draws proceed, and require the joint distribution of all payouts to be close to the ideal one.  It implies Definition~\ref{def:dominance}.  Order the tickets uniformly at random and give the $j$-th remaining ticket the prize $p_j$, with $p_j=0$ for $j>k$.  Discarding the ticket at position $i$ moves every later ticket up by one, so $S$ loses $p_i$ and each later ticket of $S$ at position $l$ gains $p_{l-1}-p_l\ge0$; these gains add up to at most $p_i$.  So discarding never raises $X_S$ in this coupling, also when the decision depends on the draws so far, since the order of the remaining tickets stays uniform.  We do not prove the simulation-based notion, which also constrains how the honest players share the prizes.

Fairness in expectation, which Tyche uses~\cite[Def.~5]{tyche}, is strictly weaker.  The reason is the following elementary fact.

\begin{lemma}
\label{lem:equal-means}
Let $X,Y\ge 0$ with $\E[X]=\E[Y]<\infty$ and $\Pr[X\ge t]\le\Pr[Y\ge t]$ for all $t$.  Then $X$ and $Y$ have the same distribution.
\end{lemma}

\begin{proof}
$\E[Y]-\E[X]=\int_0^\infty(\Pr[Y\ge t]-\Pr[X\ge t])\,dt$ is an integral of a non-negative function that equals $0$, so the integrand vanishes almost everywhere, and, both functions being left-continuous, everywhere.
\end{proof}

A protocol whose output positions have the right marginals gives every coalition the ideal expected payout.  By Lemma~\ref{lem:equal-means}, if the coalition's payout distribution differs from the ideal one in any way, some threshold $t$ has $\Pr[X_C\ge t]>\Pr[X^*_C\ge t]$.

\begin{corollary}[One prize]
\label{cor:one-prize}
With $k=1$, and if no player, honest or corrupted, joins late, tops up, or exits early, the lottery of Theorem~\ref{thm:main-fairness} is $(n-1)\varepsilon$-dominated by $\mathcal{F}$.
\end{corollary}

\begin{proof}
$X_S$ and $X^*_S$ take only the values $0$ and $W$.  Without exits these are the only values, and for $t\le 0$ both sides are $1$.  For $0<t\le W$ we need $\Pr[S\text{ wins}]\le\sum_{i\in S}w_i/W+(n-1)\varepsilon$ for every $S\supseteq C$.  The proof of Corollary~\ref{cor:coalition} marks, in each duel between a player outside the coalition and one inside it, the player outside.  For $S\supseteq C$ every player outside $S$ is honest, whether the player inside $S$ is corrupted or honest, so the same selection rules apply with $S$ in place of $C$ and give this bound.  A coalition that may exit early is excluded because an exit pays its stake back, a value strictly between $0$ and $W$ that $X^*_S$ never takes.
\end{proof}

With one prize the fair probability of winning is clearly the stake share.  With several prizes it is natural to ask the same of every position, and this is impossible as long as each player can win only once.

\begin{proposition}[Proportional positions]
\label{prop:positions}
Let the stakes be $w_1,\dots,w_n$ with total $W$, and let $2\le k\le n$.
\begin{enumerate}
    \item If each player receives at most one prize, some distribution over the assignments of the $k$ prizes gives every player every prize with probability $w_i/W$ if and only if $\max_i w_i\le W/k$.  For $k=n$ this means that all stakes are equal.
    \item Under $\mathcal{F}$, every player receives every prize with probability $w_i/W$.
\end{enumerate}
\end{proposition}

\begin{proof}
(1) A player who receives each of the $k$ prizes with probability $w_i/W$ receives some prize with probability $kw_i/W$, which is at most $1$.  Conversely, let $\max_i w_i\le W/k$ and $k<n$.  Put $w_i/W$ in the first $k$ columns of row $i$ of an $n\times n$ matrix, and $(1-kw_i/W)/(n-k)\ge0$ in the other $n-k$; every row and every column sums to $1$.  By the Birkhoff--von Neumann theorem the matrix is a convex combination of permutation matrices, and each permutation restricted to the first $k$ columns assigns the prizes to distinct players.  For $k=n$ the row sums force $w_i=W/n$.  (2) Each ticket is equally likely to be the $j$-th one drawn.
\end{proof}

With stakes $60\%$, $30\%$, $10\%$ and two prizes, no rule that lets each player win once gives the $60\%$ player $60\%$ of the second prize; removing the winner's entry and drawing again by weight, for example, gives second-place probabilities $32.4\%$, $48.3\%$, and $19.3\%$.  So the difficulty with later positions is a property of the player-level ideal, not of lotteries with several winners: at ticket level every position is proportional, and Theorem~\ref{thm:sequential} realizes that ideal.

\subsection{A Sufficient Condition, and Shortcuts That Fail}
\label{sec:shortcuts}

We first give a sufficient condition for Definition~\ref{def:dominance}, with a partial converse, and then show why the natural ways to obtain several winners do not.  Some of these ideas are sketched in earlier work and some are our own attempts.

Model a protocol with ideal duels as a finite tree.  Its internal nodes are chance moves (coins, honest players, duel outcomes) and decisions of the coalition: forfeits, pairings, the placement of tickets, and, in a duel between two of its members, which one advances.  At each coalition node, the honest strategy is a fixed distribution over the children.  For a node $v$, let $G_v$ be the distribution of $X_S$ in an honest execution from $v$ on, and write $G\preceq G'$ if $\Pr_G[\,\cdot\ge t]\le\Pr_{G'}[\,\cdot\ge t]$ for every $t$.

\begin{theorem}[One-shot deviations]
\label{thm:one-shot}
\leavevmode
\begin{enumerate}
    \item If $G_u\preceq G_v$ for every coalition node $v$ and every child $u$ of $v$, then no coalition strategy, even one that sees the whole history, raises $\Pr[X_S\ge t]$ above its honest value, for any $t$.
    \item If, at some coalition node $v$ that is reached with positive probability in an honest execution and that the coalition can recognize, a child $u$ has $\Pr_{G_u}[\,\cdot\ge t]>\Pr_{G_v}[\,\cdot\ge t]$, then playing honestly except for choosing $u$ at $v$ raises $\Pr[X_S\ge t]$ above its honest value.
\end{enumerate}
In particular, if honest execution realizes $\mathcal{F}$, condition~1 implies that the protocol is $0$-dominated by $\mathcal{F}$, and a protocol that violates condition~1 at a node as in~2 is not.
\end{theorem}

\noindent Condition~1 is sufficient but not necessary: it also constrains nodes that an honest execution never reaches and nodes that the coalition cannot tell apart, where a violation does no harm.  With perfect information, an exact condition is the backward recursion $V_v(t)=\max_u V_u(t)$ at coalition nodes, the mixture of the children's values at chance nodes, and $V_v(t)=\mathbf 1[X_S\ge t]$ at leaves: if honest execution realizes $\mathcal{F}$, the protocol is then $0$-dominated by $\mathcal{F}$ if and only if $V_{\mathrm{root}}(t)\le\Pr[X^*_S\ge t]$ for every $S$ and $t$.  With hidden information a node-wise recursion over the coalition's information sets is not exact, because the value of a decision depends on the coalition's beliefs, which depend on its strategy elsewhere.  We use condition~1 because it is local and suffices for our positive results, and part~2 for the negative ones.

\begin{proof}
(1) By induction from the leaves: at a chance node the value of any strategy is a mixture of the children's values, each at most the honest one; at a coalition node it is a mixture over children $u$ of values at most $\Pr_{G_u}[\,\cdot\ge t]\le\Pr_{G_v}[\,\cdot\ge t]$.  (2) The deviation changes $\Pr[X_S\ge t]$ by the probability of reaching $v$ times $\Pr_{G_u}[\,\cdot\ge t]-\Pr_{G_v}[\,\cdot\ge t]$.
\end{proof}

\begin{lemma}[Look-ahead]
\label{lem:lookahead}
Let the honest strategy at a coalition node $v$ choose, possibly by a chance move such as the outcome of a duel, between children $u$ and $u'$ with probabilities $\rho$ and $1-\rho$, $0<\rho<1$.  Then condition~1 holds at $v$ only if $G_u=G_{u'}$.  For a forfeit, where $u$ is winning a duel against an honest player and $u'$ is losing it, condition~1 holds at the forfeit decision only if $G_{u'}\preceq G_u$.
\end{lemma}

\begin{proof}
$G_v=\rho G_u+(1-\rho)G_{u'}$.  If the two differ at some $t$, the larger of the two values at $t$ exceeds the mixture.  For a forfeit, the honest strategy mixes winning and losing, and $\rho G_u+(1-\rho)G_{u'}\succeq G_{u'}$ is equivalent to $G_u\succeq G_{u'}$.
\end{proof}

The lemma has a direct reading.  When two coalition members meet, the coalition chooses which one advances; this is harmless only if the two choices lead to the same future, as seen by the coalition.  When a coalition member could win a duel, losing it on purpose must never be better.  Both fail as soon as the coalition has seen randomness that bears on later prizes and treats the choices differently.  Theorem~\ref{thm:one-shot} and Lemma~\ref{lem:lookahead} are machine-checked in Lean for finite binary trees.

Table~\ref{tab:prior-in-model} states the earlier constructions in our model.  The single-winner ones are fixed brackets of duels, a special case of the adaptive schedules of Theorem~\ref{thm:main-fairness}.  The multi-winner ideas that we analyze fail Definition~\ref{def:dominance}, one of them under a reading that we state, as we now show.  None of the sources proves coalition dominance: Tyche proves fairness in expectation, and PureLottery sketches its variants for several leaders as extensions, saying that they preserve its security properties~\cite[Sec.~8]{purelottery}, without a fairness analysis.  Tyche's perfect-shuffling construction~\cite[Sec.~5.4]{tyche} draws the positions one at a time, each with a sequence of two-party lotteries; Tyche proves it uniform in an honest execution and fair in expectation~\cite[Thms.~4 and~5]{tyche}.  We analyze it at the end of Section~\ref{sec:shortcuts} (Proposition~\ref{prop:tyche-shuffle}): it is $0$-dominated against one deviating player but, under a reading that we state, not against two.  Apart from that proposition, nothing below contradicts the theorems of the sources, which are about expectations.  We use these ideas as a map of the natural approaches and of the reason each one fails.

\begin{table}[tp]
\centering
\footnotesize
\renewcommand{\arraystretch}{1.05}
\begin{tabular}{@{}>{\raggedright\arraybackslash}p{3.3cm}>{\raggedright\arraybackslash}p{3.2cm}>{\raggedright\arraybackslash}p{4.9cm}>{\raggedright\arraybackslash}p{2.6cm}@{}}
\toprule
Construction & In our model & What our results say & Dominance in the source \\
\midrule
Miller--Bentov~\cite{miller2017zero}, Bartoletti--Zunino~\cite{bartoletti2017constant}, Chung et al.~\cite{chung2021game}; one winner, equal stakes & fixed bracket of equal-weight duels & Theorem~\ref{thm:main-fairness} applies once the duel is shown $\varepsilon$-fair (Definition~\ref{def:eps-fair-duel}) & one prize; Cor.~\ref{cor:one-prize} \\
PureLottery~\cite[Sec.~5]{purelottery}; one leader & fixed bracket of weighted duels; chained commitments for $n=2^m$ & as above; Proposition~\ref{prop:chain-lift} covers chained commitments under adaptive pairing & one prize; Cor.~\ref{cor:one-prize} \\
Tyche, single winner~\cite{tyche} & fixed bracket of weighted duels & as above & one prize; Cor.~\ref{cor:one-prize} \\
Tyche's shuffling network~\cite[Fig.~7]{tyche} & one network of fair-coin swaps & winning sets not uniform (Proposition~\ref{prop:dyadic}); by placement, $64$ of $128$ tickets never leave empty-handed with three prizes, against $12.2\%$ & no; fair in expectation~\cite[Thm.~2]{tyche}, order dependence noted~\cite[Sec.~5.3]{tyche} \\
PureLottery's sketches for several leaders~\cite[Sec.~8.2]{purelottery}: one tournament stopped early; tournaments in a row, winner removed; parallel tournaments with de-election & one bracket with several survivors; sequential rounds with entry removal; parallel rounds & winning sets not uniform, placement pays (Proposition~\ref{prop:nonuniform}); later positions not proportional once stakes are unequal (Proposition~\ref{prop:positions}), while with equal stakes tournaments in a row coincide with our sequential lottery; a pair across the bracket wins both prizes w.p.\ $\tfrac3{16}$ instead of $\tfrac16$ & not proved; sketched as extensions said to preserve the security properties~\cite[Sec.~8]{purelottery}; variability noted, and tournaments in a row presented as a way around it \\
Order from revealed values~\cite[Sec.~5.3]{tyche}, \cite[Sec.~8.2]{purelottery} & commit--reveal permutation, then a network & selective sacrifice if the order is recomputed from the valid reveals: at least one prize w.p.\ $\tfrac{131}{135}$ instead of $\tfrac9{10}$ in an example; in that example, profitable in expectation only with an external reward above the pot (Appendix~\ref{sec:related-work}) & not proved; PureLottery says that the permutations solve the variability problem, and Tyche argues that the mitigation suffices against almost risk-neutral adversaries \\
Not from earlier work: parallel tournaments with reruns, or with speculative second tournaments (our simplified variants) & parallel rounds & fail Lemma~\ref{lem:lookahead}: $\tfrac{23}{27}$ instead of $\tfrac56$, and $\tfrac14$ instead of $\tfrac16$ & not applicable; the naive generalizations of~\cite[Sec.~5.2]{tyche} differ (see the text) and are not analyzed here \\
Tyche's perfect shuffling~\cite[Sec.~5.4]{tyche} & sequential draws, each a sequence of two-party lotteries & $0$-dominated against one deviator; two colluders take first place with probability $3/4$ instead of $2/3$ for $n=3$; $0$-dominated if each step uses all values of the round (Proposition~\ref{prop:tyche-shuffle}) & no; uniform in an honest execution and fair in expectation~\cite[Thms.~4 and~5]{tyche} \\
This work & sequential rounds with ticket counters; trades between rounds & $\delta$-dominated without trades (Theorem~\ref{thm:sequential}); with trades, fair in expectation only (Proposition~\ref{prop:trading}) & proved here (Definition~\ref{def:dominance}) \\
\bottomrule
\end{tabular}
\caption{Earlier constructions stated in our model.  The last column records what the source says about coalition dominance or an equivalent statement about the distribution of the winning set; none of the multi-winner sources proves such a statement, and with one prize it reduces to the winning probability (Corollary~\ref{cor:one-prize}).  A selective sacrifice withholds one reveal to choose among several orders.  All numbers are exact or rounded as shown, reproduced by scripts in the repository, and, except those of Proposition~\ref{prop:tyche-shuffle}, which come from an exhaustive search, checked in Lean; the counterexamples are described in this section.}
\label{tab:prior-in-model}
\end{table}

The most direct idea takes several winners from one tournament or one network.  It fails Definition~\ref{def:dominance} even in an honest execution.

\begin{proposition}
\label{prop:nonuniform}
Consider $k$ equal prizes and a protocol in which a coalition can choose the input positions of its tickets.  If the set of $k$ winning positions is not uniformly distributed over the $\binom{n}{k}$ sets, some coalition of $k$ tickets wins all $k$ prizes with probability greater than $1/\binom{n}{k}$, which is its probability under $\mathcal{F}$.
\end{proposition}

\begin{proof}
Some set $A$ of $k$ positions wins with probability above $1/\binom nk$; the coalition places its tickets on $A$.
\end{proof}

\begin{proposition}
\label{prop:dyadic}
Let a network of fixed swaps, each made with probability $\tfrac12$, act on $n=2^m$ wires, and let $2\le k\le n-2$.  Then the set of the first $k$ outputs is not uniformly distributed.
\end{proposition}

\begin{proof}
Every outcome of $s$ swaps has probability a multiple of $2^{-s}$, so every event has a dyadic probability.  By Kummer's theorem, the exponent of $2$ in $\binom{2^m}{k}$ is the number of carries when adding $k$ and $2^m-k$ in base $2$, which is $m-v_2(k)$.  So $\binom{2^m}{k}=2^{m-v_2(k)}\cdot r$ with $r$ odd, and $r>1$ for $2\le k\le n-2$ because $\binom{2^m}{k}>2^m$ there.  Then $1/\binom{2^m}{k}$ is not dyadic.
\end{proof}

Tyche's network for $n=2^m$~\cite[Fig.~7]{tyche} is of this kind, so by Propositions~\ref{prop:dyadic} and~\ref{prop:nonuniform} it fails Definition~\ref{def:dominance} for every $2\le k\le n-2$ by ticket placement alone.  The two propositions rule out exact uniformity only: they give no lower bound on the deviation, and a deeper network whose winning sets are within a negligible $\delta$ of uniform is not excluded.  Both sources know the phenomenon.  Tyche notes that the outcomes of a correct but not perfect network depend on the initial order, and describes the difference as one of variance~\cite[Sec.~5.3]{tyche}; PureLottery names it the winning outcome variability problem for one tournament stopped early, with an example of four players in which two adjacent entries obtain one leader for sure~\cite[Sec.~8.2]{purelottery}.  That example is already more than a difference in variance, and we prove the general statement: dominance fails, that is, some threshold is reached with a probability above the ideal one.  Concretely, every layer but the last preserves the parity of the wires, so a coalition holding all odd input wires holds exactly one of every two adjacent outputs.  With two equal prizes it receives exactly one, whereas under $\mathcal{F}$ it receives none with probability $(n-2)/(4(n-1))$, which tends to $\tfrac14$ (Appendix~\ref{sec:related-work}).  With $n=128$, $64$ coalition tickets, and three equal prizes, it receives one of the first two prizes for sure and the third with probability $\tfrac12$, so it never leaves empty-handed, against $12.2\%$ under $\mathcal{F}$.  If the initial order is the order of registration, a coalition obtains these positions by registering last; under the reading discussed below, the commit--reveal mitigation replaces this choice by a selective one.

Running $k$ tournaments in parallel, one for each prize, saves time.  PureLottery sketches this option, without a fairness analysis, together with a rule that de-elects a player who already won another tournament and replaces it by its last opponent~\cite[Sec.~8.2]{purelottery}.  The winning sets are then not uniform even in an honest execution: with four equal players and two prizes, a pair that spans both halves of the bracket wins both prizes with probability $\tfrac3{16}$ instead of $\tfrac16$ (Appendix~\ref{sec:related-work}).  This is another instance of the winning outcome variability that PureLottery itself points out.  PureLottery also sends each player's values for all tournaments in one message, so that a player who withholds in one tournament is disqualified in all; this rule does not change the honest execution, so it does not change this count.

Randomizing the order first need not help either.  Tyche adds one commit--reveal step whose values determine the initial permutation, and disqualifies a player who does not reveal~\cite[Sec.~5.3]{tyche}.  PureLottery reshuffles the positions between the layers of its tournament with a number computed from all values revealed in the previous one~\cite[Sec.~8.2]{purelottery}.  Tyche observes that an adversary can bias the permutation by not revealing and must give up expected payout to do so, which it regards as sufficient against almost risk-neutral adversaries; neither source says explicitly how the order is computed when a value is withheld.  We assume that it is a function of the values that were revealed, as PureLottery's wording suggests, and what follows depends on this reading.  The numbers are for Tyche's step before the network; we do not analyze PureLottery's reshuffle between layers.  If the order is computed from the values that were revealed, a coalition that reveals last can withhold the value of one ticket to choose among several orders; we call this a \emph{selective sacrifice}.  It raises the probability that it wins at least one prize above the ideal one, so dominance fails.  It costs one ticket's expected payout, which vanishes as $n$ grows.  In our example the deviation lowers the coalition's expected payout, so it is profitable only with a reward from outside the lottery for holding a winning ticket, and only if that reward exceeds the pot.  The conclusion also holds if the remaining tickets keep their order and close up, and we found no gain, for up to eight tickets, if the position of a withheld ticket stays empty (Appendix~\ref{sec:related-work}).  A fair order is itself an $n$-player lottery.

Two further ways to run the tournaments in parallel are correct in an honest execution, and both fail Lemma~\ref{lem:lookahead}.  They are simplified variants that we chose for analysis.  Tyche discusses related ideas, rejection sampling over parallel instances and a retrospective simulation of sequential instances~\cite[Sec.~5.2]{tyche}; it presents them as naive generalizations.  We have not analyzed its constructions and do not claim that our numbers carry over to them: Tyche discards an instance that selects an earlier winner and does not rerun, and in its retrospective simulation with a pseudo-random generator all openings derive from those of one live instance, so a player cannot withhold in one instance alone.  PureLottery's rule that a player who withholds in one tournament is disqualified in all excludes the same move.  Our variants allow a forfeit in a single tournament.  The first runs $k$ independent tournaments and reruns them if a ticket wins twice.  With four equal players, two prizes, and a coalition of two, a coalition member that is about to win both finals forfeits one of them to an honest opponent and turns a rerun into a sure prize: the coalition gets at least one prize with probability $\tfrac{23}{27}$ instead of $\tfrac56$.  The second runs, in parallel with the first tournament, a second tournament for each possible winner of the first and keeps the one that matches.  When two coalition members meet in the first tournament, the coalition sees the early results of their two second tournaments and lets advance the member whose second tournament is going its way; in the same setting it wins both prizes with probability $\tfrac14$ instead of $\tfrac16$.  The values of the examples in this section are exact or rounded as shown; they are reproduced by a script in the repository\repocite{} and checked in Lean, except those for the alternative readings of the order, which come from the script alone.  Also checked in Lean are Propositions~\ref{prop:nonuniform} and~\ref{prop:dyadic} and the parity property of Tyche's network for every $n=2^m$.

\paragraph{Why naive parallelization can fail.}  In the sequential lottery below, the randomness of round $r+1$ does not exist when round $r$ is decided, the two outcomes of a duel between coalition members leave the coalition with the same number of tickets, and winning a round is never worse than losing it (Step~1 of Theorem~\ref{thm:sequential}); so condition~1 holds.  A design that resolves any duel of a later prize before the earlier prize is fixed gives the coalition information about later prizes while it can still act on the earlier one, and once two of its members can meet in the deciding duel of the earlier prize, as when the adversary chooses the pairings, Lemma~\ref{lem:lookahead} applies whenever that information bears on its later payout.  With duels each prize then needs a tournament of its own, of depth $\lceil\log_2 m\rceil$ over $m$ remaining players, which is what the sequential lottery spends.  This is not a lower bound: we do not exclude protocols that overlap rounds in other ways, or that use multiparty primitives.

\paragraph{Tyche's perfect shuffling.}
Tyche~\cite[Sec.~5.4]{tyche} builds the ranking from the last place up.  In each round the $m$ remaining players reveal one committed value each, and up to $m-1$ two-party lotteries are evaluated in sequence: the $i$-th moves the $i$-th remaining player to the back with probability $1/(m-i+1)$, the first move ends the round, and if none happens the $m$-th player is moved.  The moved player takes the worst free position.  A player who withholds its value loses the lottery that it is due to play, or is put at the back if that lottery is not evaluated, and each opening carries the commitment for the next round.  Section~5.4 of the source does not say which two players' values decide each lottery.  Its general multi-winner protocol settles a match by comparing the exclusive or $a\oplus b$ of the two matched players' openings with a weight share~\cite[Fig.~9]{tyche}, and it orders the players by registration.  Our reading follows this: a two-party lottery is one whose outcome is a function of the revealed values of two players; which two may depend on the round and on the order, the rule is public, and the order of the first round is the order of registration, known when the values for that round are committed.  We do not consider the optional commit--reveal permutation of the initial order~\cite[Sec.~5.3]{tyche}.  If every lottery of a round instead uses all values of that round, part~(3) below shows that there is no gain.  We give every player one ticket, so $\mathcal{F}$ is a uniform ranking.

\begin{proposition}[Tyche's perfect shuffling]
\label{prop:tyche-shuffle}
Let the two-party lotteries be exact.
\begin{enumerate}
\item Against a single deviating player, the construction is $0$-dominated by $\mathcal{F}$, for every set $S$ that contains that player.
\item Let $n=3$, and let the coalition be the two players whose values decide the first lottery of the first round.  By committing to values that fix the outcome of that lottery, for example by agreeing on $a\oplus b$ in advance, it takes the first place with probability at least $3/4$ instead of $2/3$, and the honest player takes it with probability at most $1/4$.  This holds for every public rule, fixed in advance, that chooses which two players' values decide each lottery as a function of the round and the order.
\item If every lottery of a round instead uses randomness of its own derived from all values revealed in that round, for example a hash of its index and those values, so that the lotteries of a round are independent, and if players who withhold their values in a round take the worst free positions, in a public order, after which the round ends, the construction is $0$-dominated by $\mathcal{F}$ against every coalition.  A single value such as the exclusive or of the reveals, reused by every lottery of the round, does not suffice: for $m=3$ it moves the three players with probabilities $1/3$, $1/6$, and $1/2$.
\end{enumerate}
\end{proposition}

\noindent The proof is in Appendix~\ref{app:proof-prop:tyche-shuffle}.

The gain in~(2) is the situation of Lemma~\ref{lem:lookahead}: in a lottery decided by two of its members, the coalition chooses whether one of them or a later player is moved, and the two futures differ.  It withholds nothing, so the abort rules do not limit it.  With a payout that gives the whole pot to the first place, the honest player's expected payout is at most a quarter of the pot, below the bound of~\cite[Def.~5]{tyche}, which asks for it against any misbehavior of the other participants, and the source describes its protocols as resistant against majority coalitions.  So, under the reading stated above, the guarantee of~\cite[Thm.~5]{tyche} holds for a single deviator but does not extend to coalitions; with lotteries that use all values of a round, as in~(3), it does.  An exhaustive search, by a script in the repository, finds no gain for one deviator with $n\le 7$, and none for the variant in~(3) with $n\le 6$, every coalition, and every threshold on the number of top positions it holds; when the $i$-th lottery is decided by the values of the $i$-th and the $m$-th player, or of the $i$-th and the $(i+1)$-th, the largest gain in such a probability for $n\le 6$ is $1/3$ and $5/12$.  The variant in~(3) needs no extra transaction, since every remaining player reveals in each round anyway.

\subsection{Sequential Lotteries with Ticket Counters}
\label{sec:sequential}

Our construction draws the prizes one at a time, as $\mathcal{F}$ does.  PureLottery already proposes to run tournaments in a row, each among the players that have not yet been elected, and notes that this multiplies time and cost by the number of leaders~\cite[Sec.~8.2]{purelottery}; Tyche lists the same sequential construction~\cite[Sec.~5.2]{tyche}.  PureLottery presents it as a way around the variability problem, without a fairness analysis.  We change what a win removes, from the whole player to one ticket, and prove the result fair against coalitions.  Each entry holds a ticket counter, initially its number of tickets.  A \emph{round} draws one prize.  In round $r=1,\dots,k$, the entries with a positive counter run the tournament of Section~\ref{sec:tournament}, with their counters as weights and any pairing schedule; the winner is assigned $p_r$, which it can claim at once, and its counter decreases by one.  Every duel uses fresh secrets or, with the hash chain of Section~\ref{sec:chain}, the next link of each entry.  A round has at most $n-1$ duels, and the whole lottery at most $k(n-1)$, in $k\lceil\log_2 n\rceil$ duels in sequence for a balanced schedule.  The counter keeps the cost proportional to the number of entries rather than tickets, and it removes only the winning ticket; removing the winner's whole entry, as in PureLottery's tournaments in a row and in the iterative definition of Tyche, rewards splitting stake across entries~\cite[Thm.~1]{tyche} and makes later positions disproportionate when stakes are unequal (Proposition~\ref{prop:positions}); with equal stakes and one ticket for each entry the two rules coincide.  For example, with stakes $6,3,1$ and two equal prizes, the address with $60\%$ expects $46.2\%$ of the pot as one entry and $62.9\%$ as six.

\begin{theorem}[Sequential lottery]
\label{thm:sequential}
Let $1\le k\le T$, let no entry join, top up, exit, or transfer tickets once the first round has started, and let the duel be $\varepsilon$-fair, with Definition~\ref{def:eps-fair-duel} applied to the duels of all rounds and the bound $W=T$.  Then the sequential lottery with ticket counters and prizes $p_1\ge\dots\ge p_k\ge0$ is $\delta$-dominated by $\mathcal{F}$, where
\[
\delta\;=\;(n-1)\,\varepsilon\sum_{r=1}^{k}\frac{T}{T-r+1}\;\le\;\frac{k\,(n-1)\,\varepsilon\,T}{T-k+1}.
\]
With ideal duels, $\delta=0$ against every adversary, including one that forfeits duels adaptively.
\end{theorem}

By Lemma~\ref{lem:local-global}, a duel that is locally fair satisfies the hypothesis, since the local adversary can simulate any number of rounds; in particular the hash-based duel $\mathsf{WD}_H$ of Section~\ref{sec:hash-duel} does.  For its chained variant $\mathsf{WD}_H^{\mathrm{chain}}$ (Section~\ref{sec:chain}) the hypothesis holds in both models by Proposition~\ref{prop:chain-lift}.

\begin{proof}
Fix $S\supseteq C$ and $t$.  Before round $r$, let $c_r$ be the number of tickets of $S$, $s_r$ its payout so far, and $m_r=T-r+1$ the number of tickets left; $m_r$ is deterministic.  Let $f_r(c,s)$ be the probability under $\mathcal{F}$ that the final payout of $S$ is at least $t$, starting from round $r$ with $c$ of the $m_r$ tickets and payout $s$:
\[
f_{k+1}(c,s)=\mathbf 1[s\ge t],\qquad f_r(c,s)=\frac{c}{m_r}\,f_{r+1}(c-1,s+p_r)+\Big(1-\frac{c}{m_r}\Big)f_{r+1}(c,s).
\]
Then $\Pr[X^*_S\ge t]=f_1(c_1,0)$.

\emph{Step 1: a prize now is worth at least the ticket.}  Let $\Gamma_r=f_{r+1}(c_r-1,s_r+p_r)-f_{r+1}(c_r,s_r)$, the gain in $f$ from winning round $r$, when $1\le c_r<m_r$, and $\Gamma_r=0$ otherwise.  We claim $0\le \Gamma_r\le 1$.  The upper bound holds because $f$ is a probability.  For the lower bound, compare the ideal draws from the two states: the first has one more honest ticket $h$ and payout $s_r+p_r$, the second has one more ticket $x$ of $S$ and payout $s_r$.  Identify $h$ with $x$.  The draws then coincide, and the payouts differ only in that $x$ may win one later prize, which is at most $p_r$.  So the payout from the first state is at least that from the second in every outcome.

\emph{Step 2: accounting.}  Let $Z_r=\mathbf 1[\text{$S$ wins round $r$}]$.  The definition of $f_r$ gives $f_{r+1}(c_{r+1},s_{r+1})=f_r(c_r,s_r)+(Z_r-c_r/m_r)\,\Gamma_r$, also when $c_r\in\{0,m_r\}$, where $Z_r=c_r/m_r$.  Summing over $r$ and taking expectations,
\[
\Pr[X_S\ge t]\;=\;\Pr[X^*_S\ge t]+\sum_{r=1}^k\E\Big[\Gamma_r\Big(Z_r-\frac{c_r}{m_r}\Big)\Big].
\]

\emph{Step 3: each round.}  We show $\E[\Gamma_r(Z_r-c_r/m_r)]\le(n-1)\varepsilon T/m_r$.  Let $X_H$ be the total weight of the branches of players outside $S$ in round $r$; it starts at $m_r-c_r$ and ends at $0$ or $m_r$, so $Z_r=1-X_H/m_r$ at the end of the round.  As in the proof of Corollary~\ref{cor:coalition}, $X_H$ changes only in duels between a player outside $S$, who is honest, and a player in $S$, by $N\,\mathbf 1[\text{the honest player wins}]-w$.  Write $\Gamma_r=\int_0^1\mathbf 1[\Gamma_r>u]\,du$.  For each $u$ and each $j\le n-1$, the rule that marks the $j$-th such duel of round $r$ if $\Gamma_r>u$ is a selection rule, because $\Gamma_r$ is fixed before round $r$ starts.  Definition~\ref{def:eps-fair-duel} bounds each marked term below by $-\varepsilon T$; integrating over $u$ and summing over $j$ gives $\E[\Gamma_r(X_H-m_r+c_r)]\ge-(n-1)\varepsilon T$.  Dividing by $m_r$ gives the claim, and summing over $r$ gives $\delta$.

With ideal duels, $S$ wins round $r$ with probability at most $c_r/m_r$ given the history, since forfeits only lower it, so every term of Step~2 is at most $0$ by Step~1.
\end{proof}

\begin{corollary}[Error of the sequential lottery]
\label{cor:sequential-error}
In Theorem~\ref{thm:sequential}, $\delta=(n-1)\,\varepsilon\,T\,(H_T-H_{T-k})\le(n-1)\,\varepsilon\,T\ln\frac{T}{T-k}$ for $k<T$, and $\delta=(n-1)\,\varepsilon\,T H_T$ for $k=T$, where $H_m=\sum_{i=1}^{m}1/i$.  If, for every $B\le W$, the duel satisfies Definition~\ref{def:eps-fair-duel} with $B$ in place of $W$ for every selection rule that marks only duels of total weight $N\le B$, as $\mathsf{WD}_H$ does in the random-oracle model (Proposition~\ref{prop:hash-lift-rom}), then $\delta=k(n-1)\varepsilon$.
\end{corollary}

\begin{proof}
The first statement rewrites $\sum_{r=1}^{k}T/(T-r+1)=T\sum_{i=T-k+1}^{T}1/i$ and bounds the sum by $\int_{T-k}^{T}dx/x$.  The factor $T/(T-r+1)$ comes from normalizing every duel by the cap $W=T$ while round $r$ has only $m_r=T-r+1$ tickets.  Every duel of round $r$ has $N\le m_r$, and $m_r$ is fixed in advance, so the rules of Step~3 mark only duels with $N\le m_r$; with such a duel the bound used there holds with $m_r$ in place of $T$, and each round contributes $(n-1)\varepsilon$. The bound $B$ must be fixed in advance. Normalizing instead by the realized weight, $-\varepsilon\,\E[\mathbf 1[D]\,N]$ on the right, fails for $\mathsf{WD}_H$: an adversary that opens the marked duel only after finding two role-$B$ openings with the same commitment (the remark after Definition~\ref{def:eps-fair-duel}) makes the left side $-\Pr[D]\,w_Aw_B/N$, so $\Pr[D]$ cancels and an equal-weight duel would need $\varepsilon\ge\tfrac14$. Our quantum proof (Proposition~\ref{prop:hash-lift-qrom}) normalizes the hiding step by $W$ and gives only the form with $W$.
\end{proof}

\noindent We do not know whether the factor $n-1$ is necessary.

The order of the prizes matters.  If a smaller prize is drawn before a larger one, Step~1 fails and losing on purpose pays: with three tickets, one of them held by the coalition, and prizes $1$ then $3$, a coalition that loses round~1 on purpose wins the prize of $3$ with probability $\tfrac12$ instead of $\tfrac13$.  Theorem~\ref{thm:sequential} is machine-checked in Lean up to one step: the accounting identity of Step~2, the gain bound of Step~1 (by induction on the rounds rather than by coupling), Step~3 in the contract model of Theorem~\ref{thm:main-fairness}, where the integral over $u$ becomes an induction on the values of $\Gamma_r$, and the conclusion from per-round bounds; that the per-round quantity of the abstract model is the one bounded in the contract model is argued by hand.  This example and those of Section~\ref{sec:shortcuts} are checked in Lean as well, and a script also checks exhaustively that forfeits never help for up to ten tickets and $k\le 4$, for equal prizes and for prizes $k,\dots,1$.  Our implementation includes this lottery (Appendix~\ref{sec:practical-implementation}).

\subsection{Top-Ups, Late Joins, and Early Payouts}
\label{sec:trading}

Theorem~\ref{thm:sequential} fixes the tickets before the first round.  As in the single-winner lottery, players may want to add stake, to join after the start, or to exit with their share before all prizes are drawn.  We allow this between rounds.  Let $R$ be the money left for the prizes not yet drawn and $T$ the number of tickets in play.  Prize $r$ is the share $b_r/(b_r+\dots+b_k)$ of $R$, for fixed shares $b_1\ge\dots\ge b_k>0$, so the current prize is the largest share of $R$.  Without trades the prizes are non-increasing; a purchase raises $R$ and can make a later prize larger than an earlier one, which the propositions below do not need.  Before the first duel of a round, an entry may buy tickets at the price $R/T$ each, which is a top-up or a late join, or sell tickets at the same price, which is an early payout; at least one ticket per remaining prize stays in play.  Each prize is paid as soon as its round ends.  Under $\mathcal{F}$, $t$ tickets are worth $tR/T$.

\begin{proposition}[Trading between rounds]
\label{prop:trading}
\leavevmode
\begin{enumerate}
    \item A trade at the price $R/T$ leaves the value $tR/T$ of every other holding unchanged.
    \item With ideal duels, every honest entry's expected prizes and sale proceeds are at least its expected purchases, registration included, whatever the other entries do; if no duel is forfeited, they are equal. The contract rounds purchase prices up and sale values down; with this rounding, subtract one unit of the currency for each trade of the entry.
    \item With $\varepsilon$-fair duels, the expected prizes and sale proceeds of every honest entry are at least its expected purchases minus $k(n-1)\varepsilon W\pi$, where $W$ bounds the number of tickets in play, $\pi$ bounds the price $R/T$, and $n$ counts all entries, and minus one unit for each of its trades with the contract's rounding.
\end{enumerate}
\end{proposition}

\noindent The proof is in Appendix~\ref{app:proof-prop:trading}.

Trades keep $R/T$ and a round can only lower it, since $p\ge R/T$, so without rounding $\pi$ is the price of a ticket at registration.  The rounding only favors the entries that stay, and costs a trading entry at most one unit of the currency per trade: with two units left for the prizes and three tickets, a ticket costs one unit and sells for zero.  Trades must not happen during a round.  Once duels have moved weight between branches, a holding whose branch carries other entries' tickets no longer has value $tR/T$, and a sale at that price shifts value between the others: with three entries of one ticket and two equal prizes, after entry~$1$ has beaten entry~$2$, a sale by entry~$3$ at $R/T$ raises the value of entry~$2$ from $\tfrac34$ to $1$ and lowers that of entry~$1$ by as much.  Each round therefore waits a trading window before its first duel, and the contract refuses trades once a duel of the round has been opened.  Part~(1), the identity for one round, $\Gamma\ge0$, and this example are machine-checked in Lean, and a script checks~(2) exactly for random histories and trading strategies.  Table~\ref{tab:modes} summarizes which guarantee holds in which mode.

\begin{table}[t]
\centering
\footnotesize
\begin{tabular}{@{}>{\raggedright\arraybackslash}p{3.6cm}>{\raggedright\arraybackslash}p{5.2cm}>{\raggedright\arraybackslash}p{4.6cm}@{}}
\toprule
Mode & Guarantee for an honest player & Coalition dominance \\
\midrule
One prize, no joins, top-ups, or exits & $\Pr[\text{win}]\ge w_i/W-(n-1)\varepsilon$, $W$ the total stake (Thm.~\ref{thm:main-fairness}) & $(n-1)\varepsilon$ (Cor.~\ref{cor:one-prize}) \\
One prize, with joins, top-ups, or exits & $\E[X_i]\ge\E[c_i]-(n-1)\varepsilon W$ and $\Pr[\text{win}]\ge\E[c_i]/W-(n-1)\varepsilon$, $W$ the cap (Thm.~\ref{thm:main-fairness}) & fails with exits: with $n\ge3$ equal stakes $w$, winning one duel and exiting gives $\Pr[X\ge 2w]=1/2$ against $1/n$ \\
$k$ prizes, tickets fixed before the first round & $\Pr[X_i\ge t]\ge\Pr[X^*_i\ge t]-\delta$ for every $t$ (Section~\ref{sec:dominance}) & $\delta=(n-1)\varepsilon\sum_{r=1}^{k}T/(T-r+1)$ (Thm.~\ref{thm:sequential}) \\
$k$ prizes, trades between rounds & expected prizes and sales at least expected purchases minus $k(n-1)\varepsilon W\pi$, minus one unit per trade (Prop.~\ref{prop:trading}) & fails for $k\ge2$: an entry that sells its tickets if it loses the first round is paid a positive amount with probability $1$, which $\mathcal{F}$ does not do \\
\bottomrule
\end{tabular}
\caption{Which guarantee holds in which mode.  The probability bounds with joins or top-ups are relative to the cap $W$, not to the stake deposited.}
\label{tab:modes}
\end{table}

Proposition~\ref{prop:trading} cannot be strengthened to Definition~\ref{def:dominance}: trades between rounds do not preserve coalition dominance, even with ideal duels.  The outcome of a round can change what other players do next.  Take two equal prizes and a pot of $3$ at a ticket price of $1$.  The coalition holds one ticket and an honest entry two, and the honest entry reinvests by buying one ticket after it wins the first prize.  In an honest execution, the coalition ends with a net payout of at least $\tfrac54$, by winning the second prize after that purchase, with probability $\tfrac23\cdot\tfrac13=\tfrac29$.  If it loses the first round on purpose, the purchase always happens and the probability becomes $\tfrac13$, at an expected cost of $\tfrac14$.  Like a selective sacrifice (Section~\ref{sec:shortcuts}), this gives up expected payout to shift the distribution; the values are checked in Lean.  Step~1 of Theorem~\ref{thm:sequential} says that winning a round is worth at least the ticket; once others react to the result, losing can still lead to a distribution the coalition prefers.  A search over instances with up to four prizes and six tickets, exhaustive over the coalition's strategies and with randomly chosen trading rules for the other players, finds such gains in about a third of the instances in which the other players' trades depend on the history, and in a few cases where only the coalition trades, both buying and selling; it finds none when the coalition only buys or only sells and no one else trades.  Trading therefore gives fairness in expectation, like joins, top-ups, and exits in the single-winner lottery, which Corollary~\ref{cor:one-prize} also excludes.  A lottery that needs coalition dominance should disable trading, and our contract makes this a choice at creation.

\section{A Hash-Based Weighted Duel}
\label{sec:hash-duel}
\label{sec:duel-implementation}

This section gives the main instance of the weighted-duel interface (Definition~\ref{def:eps-fair-duel}).  It uses a single hash function $H:\{0,1\}^*\to\{0,1\}^{\ell}$ (Section~\ref{sec:pq} allows a longer output $\ell_c$ on commitment inputs) and nothing else: no number-theoretic assumption, no group structure, and no trusted setup.  We describe the protocol, prove that it is an $\varepsilon$-fair weighted duel in the random-oracle model (ROM), and then discuss quantum adversaries.

\subsection{Protocol}
\label{sec:weighted-hash-duel}
\label{sec:equal-weight-duel}

Let $A$ and $B$ represent branches of weights $w_A$ and $w_B$, let $N=w_A+w_B$, and let $\lambda$ be the length of the players' secrets.  Each duel has a public context
\[
\mathsf{ctx}=(\mathsf{lotteryId},\mathsf{duelId},w_A,w_B),
\]
where $\mathsf{duelId}$ is unique per duel and the weights are fixed when the duel is opened.  All hash inputs are encoded injectively (fixed-length fields or length prefixes) and begin with a tag, so commitment queries and sampling queries never share an input.

\begin{protocol}[Hash-based weighted duel $\mathsf{WD}_H$]
\label{prot:hash-duel}
\leavevmode
\begin{enumerate}
    \item \textbf{Commit.} $A$ samples $a\leftarrow\{0,1\}^{\lambda}$ and posts $c_A=H(\texttt{commit},\mathsf{ctx},A,a)$.  $B$ samples $b\leftarrow\{0,1\}^{\lambda}$ and posts $c_B=H(\texttt{commit},\mathsf{ctx},B,b)$.  The two commitments may arrive in either order before the commit deadline.
    \item \textbf{Reveal.} The contract accepts openings only after \emph{both} commitments are stored.  Each player then posts its secret before the reveal deadline, and the contract checks it against the stored commitment.
    \item \textbf{Sample.} If both openings are valid, the contract computes
    \[
    Y=H(\texttt{draw},\mathsf{ctx},a,b)\in\{0,\dots,2^{\ell}-1\},\qquad R=Y \bmod N,
    \]
    and declares $A$ the winner if $R<w_A$ and $B$ the winner otherwise.
    \item \textbf{Timeouts.} A player that alone has not committed by the commit deadline, or has not posted a valid opening by the reveal deadline, forfeits and the other player wins.  If both players miss the same deadline, branch $A$ advances.  An honest player never misses a deadline, so this policy only moves weight between corrupted players and does not affect Theorem~\ref{thm:main-fairness}; it guarantees that the funds held by the contract can always be released.
\end{enumerate}
\end{protocol}

Exactly $w_A$ of the $N$ residues are assigned to $A$ and $w_B$ to $B$.  The reduction is exactly uniform only when $N$ divides $2^{\ell}$; Section~\ref{sec:implementation-error} bounds the bias in general.

Two details matter for security.  First, openings must not be accepted before both commitments are fixed: if $A$ could reveal $a$ while $B$ had not yet committed, $B$ could search for a $b$ that makes it win.  Second, the role label and the tags keep the commitment domains of $A$ and $B$ and the sampling domain disjoint, which the proof below uses.

\paragraph{Commitment copying.}  Binding each commitment to its duel and its role is needed for more than the proof, and the need is known: Miller and Bentov make the player's public key a prefix of the opened value, and in their Bitcoin version honest players refuse a tournament with two equal commitment hashes~\cite[Secs.~3 and~5]{miller2017zero}.  Suppose a player committed to $H(s)$ alone and the duel were settled by $a\oplus b$, with a zero result awarded to a fixed position.  A player~$B$ that sees $c_A$ before committing can post $c_B=c_A$, wait for $A$ to open, and open the same value; the result is then zero whatever $a$ is.  If $B$ holds the favored position it wins with probability~$1$; otherwise it can commit honestly and win with probability~$1/2$.  When positions are fixed before the commitments and $B$ holds the favored one with probability~$1/2$, this \emph{selective copying} raises its chance from $1/2$ to $3/4$ without breaking any cryptographic assumption, and an honest player who opens as prescribed against a copier in the favored position wins with probability~$0$.  No control over the ordering is needed when positions are known before committing; when they follow the order of the commitments, front-running gives the copier the favored position.  In $\mathsf{WD}_H$ the attack fails twice.  First, $c_A$ is a role-$A$ commitment under $\mathsf{ctx}$, so opening it in role~$B$ requires a role-$B$ input with the same hash value.  Second, even an opening $b=a$ would not fix the outcome, since $Y=H(\texttt{draw},\mathsf{ctx},a,b)$ is a fresh oracle value.  Copying is therefore one of the strategies that Theorem~\ref{thm:hash-duel} covers: outside the events $E_2$ and $E_3$ of its proof, $B$'s opening is fixed when $c_B$ is stored and is independent of $a$.  The guarantee does not depend on how roles are assigned, and the binding costs no extra hash evaluation, round, or commitment length.  Since $\mathsf{ctx}$ contains $\mathsf{lotteryId}$ and a $\mathsf{duelId}$ unique to the duel, and the contract accepts the commitment of a role only from the player who holds it, a commitment cannot be replayed in another duel, round, or lottery either; the links of Section~\ref{sec:chain} carry $\mathsf{lotteryId}$, the entry, and the index for the same reason.

As written, PureLottery commits to $\mathrm{hash}(x_i\|r_i)$~\cite{purelottery} and Tyche to $h(x\|v)$ and $h(c_{\mathrm{new}}\|v)$~\cite{tyche}; neither binds the commitment to its player, duel, or lottery. PureLottery's two-party game settles a duel by the exclusive or of two bits and awards a zero to the first participant~\cite[Sec.~5.1]{purelottery}. It numbers participants by registration and allows registration and commitment in separate stages, so positions are known before anyone commits and selective copying applies as described; it contradicts the statements there that the ordering confers no advantage and that an honest participant wins with probability at least $1/2$ whatever the opponent does. Since a participant may also resign with a refund during sign-up~\cite[Sec.~6]{purelottery}, a copier can leave whenever its position is unfavorable and win every two-party lottery it stays in. PureLottery's weighted game instead adds the two values modulo the weight $k$ of the node and awards the residues below the left weight $l$ to the first participant~\cite[Sec.~5.4]{purelottery}. A copy then yields $2x\bmod k$ for the victim's uniform $x$: if $k$ is odd this is uniform, and if $k$ is even the first participant wins with probability $l/k$ for even $l$ and $(l+1)/k$ for odd $l$, so copying gains at most $1/k$. In Tyche's two-player protocol the positions follow the order of the commitments and a zero exclusive or pays the first~\cite[Sec.~4.2]{tyche}, so a copier who commits after its victim takes the unfavored position and loses; the attack then needs front-running or other influence over transaction order. A client that refuses to open a copied commitment leaves both commitments unopened, and Tyche breaks such a tie by a deterministic rule such as registration order~\cite[Sec.~4.2]{tyche}, which need not favor it. We therefore read the missing binding as a safeguard that the published descriptions dropped, rather than as a break of their deployed systems.

\paragraph{Canonical encoding.}  Every hash input is a concatenation of fields, and the bounds above assume that distinct tuples give distinct strings.  Without that, two different tuples, for example identifiers of variable length whose boundary moves, can encode to the same string and hash to the same value by construction: a serialization collision, which no hash function prevents.  Every input therefore has to be encoded canonically, either with a fixed width for every field or with each field prefixed by its length.  The implementation uses fixed widths throughout: 32-byte object identifiers and addresses, 8-byte weights, rounds and indices, a one-byte role, and secrets and links of exactly 64 bytes, which the contract checks.  Each input starts with a domain tag, and no tag is a prefix of another, so inputs from different domains cannot coincide either.

\paragraph{Where the randomness comes from.}  The only random inputs to a duel are the two secrets $a$ and $b$: the winner is a function of $\mathsf{ctx}$, $a$, $b$, and $H$, and the contract reads no block hash, timestamp, validator output, beacon, or oracle; it reads the clock only to enforce deadlines.  This is what we mean by \emph{no external randomness}: no party outside the duel contributes to its outcome, and none can predict or bias it.  It does not make the chain irrelevant.  Validators, and anyone else who controls transaction ordering, can reorder and delay transactions.  Before both openings are posted this gives them nothing beyond the powers of the adversary of Section~\ref{sec:model}: an honest player's secret is fixed when it commits and its opening is checked against that commitment, so ordering decides at most which commitment arrives first, and Theorem~\ref{thm:hash-duel} holds for either order.  Once both openings are posted the outcome is determined, and no ordering changes it.  What ordering can do is delay a transaction past a deadline and turn the duel into a forfeit; the inclusion bound $\Delta$ rules this out, and longer censorship is outside the model (Appendix~\ref{rem:appendix-censorship}).  Independence from beacons is therefore not independence from the chain: like any on-chain protocol, the lottery trusts the chain for correct execution, ordering, timely inclusion, and transaction authentication, and a validator that is also a player has no more power than the adversary of Section~\ref{sec:model}.

\subsection{Security in the Random-Oracle Model}
\label{sec:hash-duel-rom}

\paragraph{Query budgets.}  We count oracle calls in two ways.  Theorems~\ref{thm:hash-duel} and~\ref{thm:hash-duel-qrom} and Theorem~\ref{thm:chain-duel} are statements about one duel, and there $q$ bounds the calls of the adversary.  Propositions~\ref{prop:hash-lift-rom}, \ref{prop:hash-lift-qrom}, and~\ref{prop:chain-lift}, and every parameter derived from them, are statements about a whole lottery, and there $q=q_{\mathcal{A}}+q_{\mathrm{hon}}+q_{\mathrm{ctr}}$ counts the calls of the adversary, of the honest players, and of the contract.  With fresh commitments, honest players and the contract make a constant number of calls per duel, so $q_{\mathrm{hon}}+q_{\mathrm{ctr}}=O(kn)$; with chains, each honest entry also makes two calls per link to build its chain, at most $2k(n-1)$ per entry.  Both are far below the $q_{\mathcal{A}}\le2^{64}$ of our parameters: for $n=1000$ and $k=50$ they are below $2^{27}$.

\begin{theorem}[Fairness of $\mathsf{WD}_H$]
\label{thm:hash-duel}
Model $H$ as a random oracle with $\ell$-bit output on sampling inputs and $\ell_c$-bit output on commitment inputs; $\ell_c=\ell$ for a single oracle, and Section~\ref{sec:pq} builds $\ell_c=2\ell$.  Let an adversary corrupt one of $A,B$ and make at most $q<2^{\lambda-1}$ oracle queries in total, and let the honest player $X$ have its transactions included before each deadline.  Then
\[
\Pr[\mathsf{WD}_H \text{ outputs } X]
\;\ge\;
\frac{w_X}{N} \;-\; \mu_N \;-\; \frac{2q}{2^{\lambda}} \;-\; \frac{q^2+2q+2}{2^{\ell_c+1}},
\qquad
\mu_N=\frac{1}{\lfloor 2^{\ell}/N\rfloor}.
\]
\end{theorem}

\begin{proof}
The protocol is symmetric up to labels, so assume $A$ is honest and $B$ is corrupted.  If $B$ fails to commit or to reveal, $A$ wins by forfeit; it therefore suffices to bound the probability that $B$ posts a valid opening $b$ and $R\ge w_A$.  Let $t^\ast$ be the time at which $c_B$ is stored.  By the ordering rule, $A$ has not revealed $a$ at time $t^\ast$.  Consider three bad events.
\begin{itemize}
    \item $E_1$: before $A$ reveals, the adversary queries $H$ on an input that contains $a$.  Until then the adversary's only information about $a$ is $c_A$, the oracle value at a point it has not queried.  Each query therefore hits $a$ with probability at most $1/(2^{\lambda}-q)\le 2/2^{\lambda}$, and $\Pr[E_1]\le 2q/2^{\lambda}$.
    \item $E_2$: two distinct commitment queries for role $B$ return the same value.  $\Pr[E_2]\le q^2/2^{\ell_c+1}$.
    \item $E_3$: $B$ later opens $c_B$ to a value $b$ whose commitment query was not made before $t^\ast$.  The oracle value at that point is then uniform and independent of $c_B$, so $\Pr[E_3]\le (q+1)/2^{\ell_c}$.
\end{itemize}
Outside $E_2\cup E_3$, the only opening $B$ can post is the unique preimage of $c_B$ among its queries before $t^\ast$, so $b$ is a function of the adversary's view at $t^\ast$.  Outside $E_1$, that view is independent of $a$, and the sampling input $(\texttt{draw},\mathsf{ctx},a,b)$ has not been queried before $A$ reveals; by tag separation it differs from every commitment input.  Hence $Y$ is uniform on $\{0,\dots,2^{\ell}-1\}$ and independent of the choice of $b$.  After $A$ reveals, $B$ may compute $Y$, but it can only post the fixed $b$ or abort, and aborting makes $A$ win.  By the cumulative modulo-bias bound (Lemma~\ref{lem:appendix-modulo-cdf}), $\Pr[R\ge w_A]\le w_B/N+\mu_N$.  A union bound over $E_1,E_2,E_3$ gives $2q/2^{\lambda}+q^2/2^{\ell_c+1}+(q+1)/2^{\ell_c}$, which is the bound stated.
\end{proof}

The proof bounds the bad events unconditionally, so it extends to a whole lottery.

\begin{proposition}[$\mathsf{WD}_H$ in a lottery, ROM]
\label{prop:hash-lift-rom}
In the setting of Theorem~\ref{thm:hash-duel}, let $q$ count all oracle calls made during the whole lottery, including those of the other honest players and of the contract.  Then $\mathsf{WD}_H$ is an $\varepsilon$-fair weighted duel (Definition~\ref{def:eps-fair-duel}) with
\[
\varepsilon\;=\;\mu+\frac{2q}{2^{\lambda}}+\frac{q^2+3q+2}{2^{\ell_c}},\qquad \mu=\max_{N\le W}\mu_N .
\]
A duel between two honest players contributes at most $\mu$. More generally, for every $B\le W$, the bound of Definition~\ref{def:eps-fair-duel} holds with $B$ in place of $W$ and the same $\varepsilon$ for every selection rule that marks only duels of total weight $N\le B$.
\end{proposition}

\begin{proof}
Honest players of $\mathsf{WD}_H$ have no long-term keys and sample a fresh secret in each duel, and each $\mathsf{duelId}$ is unique, so by Lemma~\ref{lem:local-global} it suffices to show that $\mathsf{WD}_H$ is locally $\delta_r$-fair in each role $r$, with $\delta_A+\delta_B=\varepsilon$.  The local adversary can simulate the other honest players and the contract, so $q$ bounds its oracle calls.  The secret of the marked player is sampled after the context, and with it the mark and the weights $w,N$, is fixed, so the argument of Theorem~\ref{thm:hash-duel} applies to a context that the adversary chooses, with the following count in each role.  A direct count over the uniform marked secret bounds $E_1$ by $q/2^{\lambda}$, without the slack of the estimate in that proof.  Collisions among at most $q+1$ commitment values, those of the $q$ calls made before the adversary's commitment and the honest commitment, cost $q(q+1)/2^{\ell_c+1}$.  The calls made after the adversary's commitment, together with its final opening, cost $(q+1)/2^{\ell_c}$.  So the bad events of one role cost at most $q/2^{\lambda}+(q^2+3q+2)/2^{\ell_c+1}$, and the two roles together cost the last two terms of $\varepsilon$.  Outside the bad events the outcome is $Y\bmod N$ for a $Y$ that is uniform given everything before the reveal.  The modulo bias is paid only in role $B$, since in role $A$ the bias of $Y\bmod N$ favors the marked player; this gives $\mu$. Each of these costs is a probability times at most $w\le N$, or at most $N\mu_N\le N\mu$, and the proof of Lemma~\ref{lem:local-global} does not use the value of $W$; so for a rule that marks only duels with $N\le B$, the same argument gives the bound with $B$ in place of $W$.  If both players are honest, $Y$ is uniform and only $\mu$ remains.
\end{proof}

\noindent The bound and its split by role are machine-checked for $\ell_c=\ell$ (Section~\ref{sec:formal}).

\begin{corollary}[Concrete parameters]
\label{cor:hash-duel-params}
For $\lambda=\ell=\ell_c=256$, $q\le 2^{64}$, and $W<2^{64}$, $\mathsf{WD}_H$ is an $\varepsilon$-fair weighted duel with $\varepsilon<2^{-127}$.  By Theorem~\ref{thm:main-fairness}, every honest player that neither tops up nor exits early wins an $n$-player lottery with probability at least $w_i/W-(n-1)\,2^{-127}$.  Our implementation uses $\lambda=\ell_c=512$ and $\ell=256$, for which Proposition~\ref{prop:hash-lift-rom} gives $\varepsilon<2^{-191}$, dominated by the modulo bias.
\end{corollary}

The $q^2/2^{\ell}$ term is tight up to a constant: a birthday search finds two role-$B$ openings with the same commitment, after which $B$ can choose its opening once it sees $a$.

\subsection{Quantum Adversaries}
\label{sec:pq}

$\mathsf{WD}_H$ relies on no number-theoretic assumption, so its security against quantum adversaries depends only on the hash function.  The proof of Theorem~\ref{thm:hash-duel} reads the adversary's oracle queries, which a quantum adversary may make in superposition.  We therefore prove the same statement in the quantum random-oracle model (QROM), replacing the two classical steps by quantum counterparts: the one-way-to-hiding (O2H) lemma for hiding, and online extraction based on Zhandry's compressed oracle~\cite{zhandry2019compressed} for binding.  We use extraction rather than collapse-binding~\cite{unruh2016collapse} because the proof needs a classical value, fixed when $c_B$ is posted, against which to argue that $Y$ is independent of $B$'s opening.

Let $\ell_c$ be the output length of the hash on commitment inputs and $\ell$ its output length on sampling inputs.  The two may differ: a $2\ell$-bit commitment can be formed as $H(\texttt{commit}_0,\cdot)\,\|\,H(\texttt{commit}_1,\cdot)$, which is again a random oracle, now with $2\ell$-bit output.  A quantum query to either half can be answered with one query to the combined oracle, by putting the other half of the output register in the uniform superposition, so the query count $q$ is unchanged.  The swap is controlled on the tag, so this also covers a query in superposition over both tags and over other inputs.  Formally, for $\ell_c=2\ell$ the commitment to a message $m$ is $H(\texttt{commit}_0,m)\,\|\,H(\texttt{commit}_1,m)$, and $H(\texttt{commit},m)$ in Protocol~\ref{prot:hash-duel} and in the theorems below stands for this string.  The link function $L_e$ of Section~\ref{sec:chain} is formed in the same way, from the two tags $\texttt{link}_0$ and $\texttt{link}_1$.

\begin{lemma}[Semi-classical O2H~{\cite[Thm.~1, Thm.~2, Cor.~1]{ambainis2019o2h}}]
\label{lem:o2h}
Let $S$ be a random set, $G$ and $H$ random functions with $G(x)=H(x)$ for all $x\notin S$, and $z$ a random string, with $(S,G,H,z)$ arbitrarily distributed.  Let $\mathcal{A}$ make at most $q$ quantum queries.  Then
\[
\bigl|\Pr[\mathcal{A}^{H}(z)=1]-\Pr[\mathcal{A}^{G}(z)=1]\bigr|\;\le\;2\sqrt{(q+1)\,P_{\mathrm{find}}},\qquad
P_{\mathrm{find}}=\Pr[\mathsf{Find}:\mathcal{A}^{G\setminus S}(z)],
\]
where the oracle $G\setminus S$ answers like $G$ but first measures whether the query input lies in $S$, and $\mathsf{Find}$ is the event that some such measurement returns $1$.  Moreover, $P_{\mathrm{find}}\le 4q\cdot\Pr[T\in S]$, where $T$ is the outcome of measuring the input register of the $i$-th query in the run $\mathcal{A}^{G}(z)$, for a uniformly random $i\in\{1,\dots,q\}$.  In particular, if all queries of $\mathcal{A}$ are made by a first stage whose input $z_1$ is such that $S$ is independent of $(G,z_1)$, then $P_{\mathrm{find}}\le 4q\cdot\max_x\Pr[x\in S]$.  Here the oracles have a finite domain, and $T=\bot$ if $\mathcal{A}$ makes fewer than $i$ queries.
\end{lemma}

\begin{lemma}[Online extraction~{\cite[Thm.~2, Cor.~3 and~4; Thm.~4.3, Cor.~4.7 and~4.8 in the full version, ePrint 2021/280]{don2022online}}]
\label{lem:extract}
There is a simulator $\mathcal{S}$ of a random oracle with $\ell_c$-bit output and an extraction query $\mathcal{S}.\mathsf{E}$ such that the following holds for every adversary that makes $q_1$ queries, outputs a classical value $t$, makes $q_2$ further queries, and finally outputs $x$, with $q=q_1+q_2$.  This is the case $f(x,y)=y$ of~\cite{don2022online}, for which their parameters $\Gamma(f)$ and $\Gamma'(f)$ equal $1$, on a finite domain.  Running the adversary with $\mathcal{S}$ and computing $\hat{x}\leftarrow\mathcal{S}.\mathsf{E}(t)$ when $t$ is output changes the joint distribution of its outputs, its final state, and the oracle value at $x$ by at most $8\sqrt{2}\,(q_2+1)/2^{\ell_c/2}$ in trace distance, and in the simulated game
\[
\Pr[x\neq\hat{x}\ \wedge\ \mathcal{S}.\mathsf{RO}(x)=t]\;\le\;\frac{8\sqrt{2}\,(q_2+1)}{2^{\ell_c/2}}+\frac{40e^2(q+2)^3+2}{2^{\ell_c}}.
\]
The adversary never sees $\hat{x}$.
\end{lemma}

In our proofs the adversary posts its commitment when it chooses, and it may never open it.  Lemma~\ref{lem:extract} fixes the number $q_1$ of queries before $t$ in advance, so we extend it.

\begin{lemma}[Extraction at an adaptive time]
\label{lem:extract-adaptive}
Let an adversary make at most $q$ queries in total, output a classical value $t$ after a number of queries that it chooses during the run, and at the end output either $x$ or $\bot$, where $\bot$ is never a valid opening.  Then the bounds of Lemma~\ref{lem:extract} hold with $q+1$ in place of $q_2+1$, where the extraction failure is the event that $x\ne\bot$, $x\ne\hat{x}$, and $\mathcal{S}.\mathsf{RO}(x)=t$.
\end{lemma}

\noindent The proof is in Appendix~\ref{app:proof-lem:extract-adaptive}.

\begin{theorem}[Fairness of $\mathsf{WD}_H$ in the QROM]
\label{thm:hash-duel-qrom}
Model $H$ as a quantum random oracle.  Let an adversary corrupt one of $A,B$ and make at most $q$ quantum oracle queries in total, and let the honest player $X$ have its transactions included before each deadline.  Then
\[
\Pr[\mathsf{WD}_H \text{ outputs } X]
\;\ge\;
\frac{w_X}{N}-\mu_N-\frac{4(q+1)}{2^{\lambda/2}}-\frac{16\sqrt{2}\,(q+1)}{2^{\ell_c/2}}-\frac{40e^2(q+2)^3+2}{2^{\ell_c}}.
\]
\end{theorem}

\noindent The proof is in Appendix~\ref{app:proof-thm:hash-duel-qrom}.

\begin{proposition}[$\mathsf{WD}_H$ in a lottery, QROM]
\label{prop:hash-lift-qrom}
In the setting of Theorem~\ref{thm:hash-duel-qrom}, let $q$ count every quantum oracle call made during the whole lottery, by the adversary, the honest players, and the contract.  Then $\mathsf{WD}_H$ is an $\varepsilon$-fair weighted duel (Definition~\ref{def:eps-fair-duel}) against quantum adversaries, with
\[
\varepsilon=\mu+2\varepsilon_{\mathrm{bad}},\qquad
\varepsilon_{\mathrm{bad}}=\frac{4(q+1)}{2^{\lambda/2}}+\frac{16\sqrt{2}\,(q+1)}{2^{\ell_c/2}}+\frac{40e^2(q+2)^3+2}{2^{\ell_c}},\qquad \mu=\max_{N\le W}\mu_N,
\]
for every selection rule, so Theorem~\ref{thm:main-fairness} and Corollary~\ref{cor:coalition} apply unchanged.
\end{proposition}

\noindent The proof is in Appendix~\ref{app:proof-prop:hash-lift-qrom}.

\paragraph{Parameters.}  Table~\ref{tab:qrom-terms} evaluates each term.  For $q\le 2^{64}$ quantum queries and $\lambda=512$, the hiding term is below $2^{-189}$.  The extraction terms depend on $\ell_c$.  With $\ell_c=512$ they are below $2^{-187}$, so even with the factor $2$ from the lift to Definition~\ref{def:eps-fair-duel}, $\varepsilon<2^{-186}$.  With $\ell_c=256$ the extraction terms would give only $\varepsilon\approx 2^{-54.7}$ for $q=2^{64}$, where the cubic term dominates, or about $2^{-82.5}$ for $q=2^{40}$, where the linear term dominates.  The cubic term is not an artifact of the proof: the quantum collision search of Brassard, H{\o}yer, and Tapp~\cite{bht1998} finds two role-$B$ openings with the same 256-bit commitment with probability about $q^3/2^{256}$.  The two terms that dominate at 512 bits, the linear extraction term and the hiding term, come from square-root bounds and are not known to be tight.  The secret length matters too: with $\lambda=256$ the hiding term alone is about $2^{-62}$ at $q=2^{64}$.  This is a statement about the proven bound, not an attack; we choose $\lambda=\ell_c=512$ to make the proven bound small.  The hiding term can be halved with the direct form of the lemma~\cite[Thm.~3]{ambainis2019o2h}; we keep the form above, which is the one that the arithmetic of our formalization uses.  In these figures $q$ counts every oracle call of the lottery, including those of the honest players and of the contract, as in Section~\ref{sec:hash-duel-rom}; $\varepsilon$ stays below $2^{-186}$ up to about $1.18\cdot2^{64}$ calls.  Our implementation therefore uses a 512-bit commitment, the concatenation of two domain-separated SHA3-256 hashes (Appendix~\ref{sec:practical-implementation}); the sampling hash stays at 256 bits, since only $\mu_N$ depends on $\ell$.  These bounds are for an ideal oracle.  Classically they carry over to SHA3 when the Keccak permutation is modeled as a random permutation: the sponge is indifferentiable from a random oracle up to a term of order $M^2/2^{c}$ for $M$ permutation calls and capacity $c$~\cite{bertoni2008sponge}, far below the terms above for $c=512$, and distinct tags give independent oracles; $q$ then counts permutation calls.  Against quantum adversaries no proof gives concrete parameters for SHA3: the sponge is known to be collapsing, and hence collision resistant, only when its block function is a random function or a non-invertible random permutation~\cite{czajkowski2018sponge}, and it is known to be quantum indifferentiable for a random permutation only with a loose bound~\cite{alagic2025sponge}.  The quantum figure for SHA3 is therefore heuristic: it holds for the ideal oracle, and for SHA3 it rests on the absence of a better generic attack.  We know of none.  Every committed input has a fixed length of at most two SHA3-256 blocks, and the chaining value of the sponge is its 512-bit capacity, so the multi-block attacks on concatenated hashes of Joux~\cite{joux2004multicollisions} gain nothing; a collision must match both halves at once; and an internal-state collision needs a collision on the capacity, which costs as much as one on the 512-bit output and would be needed in both halves.  The capacity thus caps this construction, and a third half would not raise its security.  The best generic quantum collision search is then that of~\cite{bht1998} on $512$ bits, about $2^{171}$ queries.  The Sui framework exposes only 256-bit hash functions to contracts, hence the concatenation; a native 512-bit hash would make this argument unnecessary.  End-to-end post-quantum security also requires post-quantum transaction authentication on the underlying chain; the lottery logic itself adds no quantum-vulnerable assumption.  In contrast, the VRF-based instance of Appendix~\ref{app:vrf-extension} relies on elliptic-curve assumptions and is not post-quantum.

\begin{table}[t]
\centering
\small
\renewcommand{\arraystretch}{1.15}
\begin{tabular}{@{}cccccccc@{}}
\toprule
$\lambda$ & $\ell_c$ & $q$ & hiding & extraction, linear & extraction, cubic & $\varepsilon_{\mathrm{bad}}$ & $2\varepsilon_{\mathrm{bad}}$ \\
 & & & $\frac{4(q+1)}{2^{\lambda/2}}$ & $\frac{16\sqrt2\,(q+1)}{2^{\ell_c/2}}$ & $\frac{40e^2(q+2)^3+2}{2^{\ell_c}}$ & & \\
\midrule
512 & 512 & $2^{40}$ & $2^{-214.0}$ & $2^{-211.5}$ & $2^{-383.8}$ & $2^{-211.3}$ & $2^{-210.3}$ \\
512 & 512 & $2^{64}$ & $2^{-190.0}$ & $2^{-187.5}$ & $2^{-311.8}$ & $2^{-187.3}$ & $2^{-186.3}$ \\
512 & 256 & $2^{40}$ & $2^{-214.0}$ & $2^{-83.5}$ & $2^{-127.8}$ & $2^{-83.5}$ & $2^{-82.5}$ \\
512 & 256 & $2^{64}$ & $2^{-190.0}$ & $2^{-59.5}$ & $2^{-55.8}$ & $2^{-55.7}$ & $2^{-54.7}$ \\
256 & 256 & $2^{40}$ & $2^{-86.0}$ & $2^{-83.5}$ & $2^{-127.8}$ & $2^{-83.3}$ & $2^{-82.3}$ \\
256 & 256 & $2^{64}$ & $2^{-62.0}$ & $2^{-59.5}$ & $2^{-55.8}$ & $2^{-55.7}$ & $2^{-54.7}$ \\
\bottomrule
\end{tabular}
\caption{Error terms of Theorem~\ref{thm:hash-duel-qrom}, rounded to one decimal in $\log_2$.  The lottery is $\varepsilon$-fair with $\varepsilon=\mu+2\varepsilon_{\mathrm{bad}}$ (Proposition~\ref{prop:hash-lift-qrom}); with a 256-bit sampling hash and $W<2^{64}$, $\mu<2^{-192}$ (Appendix~\ref{app:hash-sampling}).  The first row pair is our implementation.}
\label{tab:qrom-terms}
\end{table}

\subsection{Modulo Reduction}
\label{sec:implementation-error}

The term $\mu_N$ in Theorem~\ref{thm:hash-duel} is the only gap between $\mathsf{WD}_H$ and the ideal duel that remains when no bad event occurs.  It comes from reducing an $\ell$-bit digest modulo $N$ and is bounded in Appendix~\ref{app:hash-sampling}: for $\ell=256$ and $N<2^{64}$, $\mu_N<2^{-192}$.  An implementation must reduce the full $\ell$-bit digest.  Truncating the digest to 128 bits, for example, raises the bias to about $N/2^{128}$, which is about $2^{-65}$ when weights are denominated in the chain's smallest unit.

\subsection{One Commitment per Player}
\label{sec:chain}

$\mathsf{WD}_H$ takes four messages per duel, two of them commitments.  A player who plays several duels can commit to all its secrets at once.  PureLottery, in its version for $n=2^m$, commits with a single hash to one secret for each of the $\log_2 n$ layers of its bracket, through a chain of nested commitments~\cite[Sec.~5.2]{purelottery}, and Tyche commits to a hash chain, in the manner of Lamport's one-time passwords, and opens one link in each layer~\cite[Sec.~4.3]{tyche}.  In both, the bracket is fixed in advance, so the number of duels of each player is known at registration.  Recall that an entry is one registration and that an address may own several.  We use the same reverse hash chain when the pairing is adaptive, where the contract must track which link each entry opens next, and we prove the resulting duel fair in both models.  For an entry $e$, let $L_e(j,x)=H(\texttt{link},\mathsf{lotteryId},e,j,x)$, with $\lambda$-bit output; the links are both secrets and hash values, so they have length $\lambda$. In the contract's strict chain mode, the configuration that we analyze, the identifier $e$ is the pair of the owner's address and the entry's sequence number among that owner's chained entries in the lottery, so distinct entries never share link inputs, and whether an entry is corrupted is determined by its identifier. The honest addresses are fixed before the lottery and independent of $H$, so the set of link inputs of honest entries is fixed in advance; every other link input counts as corrupted, whichever addresses the adversary registers later. Theorem~\ref{thm:chain-duel} and Proposition~\ref{prop:chain-lift} use only that the link inputs of distinct honest entries are distinct. In the contract's other chain mode, $e$ is the owner's address alone, so two chained entries of one owner would share a link function; there the two results hold only if every honest owner registers at most one chained entry, a rule for honest clients that the contract does not enforce. In either mode an owner must never use one seed for two entries, since the openings of one would then disclose the links of the other.

\begin{protocol}[Chained hash duel $\mathsf{WD}_H^{\mathrm{chain}}$]
\label{prot:chain-duel}
\leavevmode
\begin{enumerate}
    \item \textbf{Registration.} Let $n$ be the bound on the number of entries (Section~\ref{sec:model}) and $k$ the number of prizes, with $k=1$ for a single prize; both are fixed at creation and enforced by the contract.  Entry $e$ fixes a number $m\ge k(n-1)$ of links, samples $x_m\leftarrow\{0,1\}^{\lambda}$, computes $x_{j-1}=L_e(j,x_j)$ for $j=m,\dots,1$, and registers the head $x_0$.  The contract stores for each entry its head $h_e$ and the index $j_e$ of the last link it opened, initially $x_0$ and $0$.
    \item \textbf{Open.} In a duel with context $\mathsf{ctx}$, each entry posts its next link $y$.  The contract accepts it if $y\in\{0,1\}^{\lambda}$ and $L_e(j_e+1,y)=h_e$, and then sets $h_e\leftarrow y$ and $j_e\leftarrow j_e+1$.  There is no commit phase: the opening window starts when the duel is opened.
    \item \textbf{Sample.} Once both links $y_A,y_B$ are stored, $Y=H(\texttt{draw},\mathsf{ctx},y_A,y_B)$, and $A$ wins if $Y\bmod N<w_A$, as in Protocol~\ref{prot:hash-duel}.
    \item \textbf{Timeouts.} An entry that alone has not opened by the deadline forfeits; if neither has, $A$ advances.  An entry is in at most one open duel, and its head cannot be changed while it is.
\end{enumerate}
\end{protocol}

An honest entry opens $x_j$ in its $j$-th duel, and it posts no commitment after registration, so a duel takes two messages instead of four, as many as the VRF duel of Appendix~\ref{app:vrf-extension}.  The direction of the chain matters.  Opening $x_j$ discloses $x_{j-1},\dots,x_0$, which are already public, but nothing about $x_{j+1}$, a preimage of $x_j$; a forward chain would disclose every later secret (Section~\ref{sec:contract}).  Because the entry and the index are part of the input of $L_e$, the link functions of different entries and positions are independent, so a link can neither be copied from another entry nor used twice.  The duel context is no longer part of a commitment, and both links are fixed before the duel, its weights, and its opponent are; the context enters only the sampling input.  This suffices, because the opponent's next link is fixed as well and the honest link stays hidden until it is opened.

\begin{lemma}[Link supply]
\label{lem:chain-supply}
In a lottery with $k$ prizes and at most $n$ entries, an entry is a player of at most $n-1$ duels for each prize, hence of at most $k(n-1)$ duels, and this number is attained.  An honest entry that follows Protocol~\ref{prot:chain-duel} therefore holds an unopened link whenever a duel is opened on it, and it never aborts.
\end{lemma}

\begin{proof}
Fix one prize, that is, one round of the lottery of Section~\ref{sec:sequential} or the whole single-winner tournament, and an entry $e$.  A duel is opened only between two branches of positive weight, and the representative of the branch that loses it, by the draw or by a timeout, takes no further part in that round; an entry that joins late is one of the $n$ entries.  So $e$ plays no duel after one that it loses, and an opponent that it has beaten does not return: the opponents of $e$ in the round are distinct entries other than $e$, at most $n-1$ of them.  The contract advances $j_e$ only when it accepts a link of $e$, in an open duel of $e$ and once per duel.  We show by induction over the duels of an honest entry $e$, in the order in which they are opened, that $e$ has opened fewer than $m$ links when each of them is opened.  If this holds for its first $d-1$ duels, then $e$ opened one link in each of them, also in those that its opponent forfeited, and its opening was included within $\Delta$, before the deadline; so none of them was a mutual abort, the count above applies, and $d\le k(n-1)$.  When its $d$-th duel is opened, $e$ has therefore opened $d-1<k(n-1)\le m$ links.  The number is attained when, for every prize, $n-1$ corrupted entries with one ticket each forfeit, one after the other, to an entry with at least $k$ tickets.
\end{proof}

\begin{theorem}[Fairness of $\mathsf{WD}_H^{\mathrm{chain}}$]
\label{thm:chain-duel}
Let the honest player $X$ have a chain of at most $m$ links, not all of them opened when the duel is opened, let the adversary corrupt the other player, and let $q$ count all oracle calls, including those that compute the honest chains.  In the ROM,
\[
\Pr[X\text{ wins}]\;\ge\;\frac{w_X}{N}-\mu_N-\frac{4mq+q+1}{2^{\lambda}}-\frac{q^2+2m^2}{2^{\lambda+1}} .
\]
In the QROM,
\[
\Pr[X\text{ wins}]\;\ge\;\frac{w_X}{N}-\mu_N-\varepsilon^{\mathrm{chain}}_{\mathrm{bad}},\qquad
\varepsilon^{\mathrm{chain}}_{\mathrm{bad}}=\frac{4\,(q+1)}{2^{\lambda/2}}+\frac{16\sqrt2\,(q+1)}{2^{\lambda/2}}+\frac{40e^2(q+2)^3+2}{2^{\lambda}} ,
\]
the error terms of Theorem~\ref{thm:hash-duel-qrom} with $\ell_c=\lambda$.
\end{theorem}

\noindent The proof is in Appendix~\ref{app:proof-thm:chain-duel}.

In a lottery the marked entry, the link it opens, and its role are chosen adaptively, and every honest entry has a chain.  The next proposition lifts the bounds to Definition~\ref{def:eps-fair-duel}.

\begin{proposition}[$\mathsf{WD}_H^{\mathrm{chain}}$ in a lottery]
\label{prop:chain-lift}
Run a lottery with $\mathsf{WD}_H^{\mathrm{chain}}$ at every internal node.  Let $h\le n-|C|$ be the number of honest entries, each computing at most $m$ links, let $\kappa$ be the length in bits of the encoding of a context, every context being encoded with exactly $\kappa$ bits, let $q$ count all oracle calls, those of the adversary, the honest entries, and the contract, and let $\mu=\max_N\mu_N\le 1$.  Put
\[
\varepsilon_{\mathrm{ext}}=\frac{16\sqrt2\,(q+2)}{2^{\lambda/2}}+\frac{40e^2(q+2)^3+2}{2^{\lambda}},\qquad
\eta_0=\frac{4\,(q+1)}{2^{\lambda/2}},\qquad \theta=\sqrt{(\kappa+2\lambda+1)/2} .
\]
Assume that every honest entry follows Protocol~\ref{prot:chain-duel} with one chain, which it never replaces, that the numbers of links of these chains are fixed before the lottery starts, and that an honest entry uses its links only to register its head and to open them, so that its other actions depend on the public history alone.
\begin{enumerate}
\item In the ROM, for every selection rule,
\[
\E\big[\mathbf 1[D]\,(N\,\mathbf 1[\text{the marked player wins}]-w)\big]\;\ge\;-\mu W\Pr[D]-W\Big(\frac{3q}{2^{\lambda}}+\frac{q^2}{2^{\lambda+1}}\Big),
\]
so $\mathsf{WD}_H^{\mathrm{chain}}$ is $\varepsilon$-fair with $\varepsilon=\mu+3q/2^{\lambda}+q^2/2^{\lambda+1}$.
\item In the QROM, for every selection rule,
\[
\E\big[\mathbf 1[D]\,(N\,\mathbf 1[\text{the marked player wins}]-w)\big]\;\ge\;-\mu W\Pr[D]-W\Big(\varepsilon_{\mathrm{ext}}+(2+\mu)\,\eta_0+\frac{\theta}{2^{\lambda/2}}+\frac{1}{2^{\lambda}}\Big),
\]
so $\mathsf{WD}_H^{\mathrm{chain}}$ is $\varepsilon$-fair with $\varepsilon=\mu+\varepsilon_{\mathrm{ext}}+(2+\mu)\eta_0+\theta/2^{\lambda/2}+2^{-\lambda}$.
\end{enumerate}
\end{proposition}

\noindent The proof is in Appendix~\ref{app:proof-prop:chain-lift}.

\paragraph{Parameters.}  Let $\lambda=512$, $q\le2^{64}$, $\mu\le2^{-192}$, $n\le2^{16}$, and $\kappa\le1023$, so that $\theta\le32$.  Then $\varepsilon<2^{-191}$ in the ROM and $\varepsilon<2^{-186}$ in the QROM, for every selection rule and any number of honest entries and links within the query budget $q$.  Theorem~\ref{thm:main-fairness}, Corollary~\ref{cor:coalition}, Theorem~\ref{thm:sequential}, and Proposition~\ref{prop:trading} therefore apply unchanged, with $(n-1)\varepsilon<2^{-175}$ and $(n-1)\varepsilon<2^{-170}$.  In the ROM, the bound of a single duel is machine-checked, in a sharper form without the collision event, and so is its lift to Definition~\ref{def:eps-fair-duel} for one honest entry and a rule that marks a duel in which it opens a given link in a given role; Proposition~\ref{prop:chain-lift} is proved by hand (Section~\ref{sec:formal}).

\paragraph{The chain and the ticket counter.}  In the multi-winner lottery of Section~\ref{sec:sequential} each entry keeps two counters.  Its ticket counter sets its weight; it falls by one when the entry wins a round, and changes when the entry trades tickets (Section~\ref{sec:trading}).  Its link index counts the duels it has played and selects the link it must open next.  The two are independent: the weights enter only the sampling input, through $\mathsf{ctx}$, and the index enters only the link function.  An entry with many tickets still needs a single chain, since it plays as one branch.  By Lemma~\ref{lem:chain-supply}, $k(n-1)$ links cover a lottery with $k$ prizes, and a shorter chain does not, since the adversary can make an honest entry play that many duels.  This is more than in a fixed bracket, where about $\log_2 n$ links suffice~\cite{purelottery,tyche}; it is the price of adaptive pairing.  Our contract caps $n$ at $1000$ and $k$ at $50$, so a chain has at most $49\,950$ links, which a client computes once, at registration.  Outside strict chain mode, the contract also lets the owner of an entry that is not in a duel replace its head, and the index keeps counting; strict mode, which our analysis covers, forbids it.  Replacing the head of a corrupted entry gains nothing, because a corrupted entry chooses its links anyway; what the proofs use is that the head is fixed while the entry is in a duel.  An honest entry never replaces its head, and we do not analyze replacement.  Without a further rule, replacement cannot stand in for a long chain: whoever settles a duel can open the next duel on its winner in the same transaction, so an entry that has opened its last link gets no time to replace its head. We ran this sequence against an earlier version of our contract on the Sui testnet: an honest entry with a chain of one link won its first duel by its opponent's timeout, was paired again in the transaction that claimed the timeout, was refused a new head, and lost the second duel by timeout; with a chain of two links it played on. Outside strict mode the contract therefore lets an entry be paired only $15$\,s after its round begins and after its previous duel is settled, which gives its owner time to replace a head that is used up; this adds at most $15$\,s for each duel in sequence to the bounds of Proposition~\ref{prop:liveness} and changes nothing in the fairness analysis, which assumes $m\ge k(n-1)$ and no replaced head.  Strict mode, in which heads never change, has no rest, and an entry needs $k(n-1)$ links: for $n=1000$ and $k=50$, $49\,950$ links of $64$ bytes, which a client computes in about $1.8$\,s (Appendix~\ref{sec:practical-implementation}).  Our client replaces a head only after a transaction that carried a link was refused, which makes the link public; this cannot happen when inclusion takes at most $\Delta$, and it is outside the analysis.  For lotteries without a small bound on $n$, a contract could store the length of each chain and delay the pairing of an entry whose chain is used up by a window longer than $\Delta$, at the price of that window in the liveness bound; we do not analyze this variant.  The bounds of Proposition~\ref{prop:chain-lift} do not depend on the number of links, apart from the oracle calls that compute the chains, which $q$ counts.  Only the bound of Theorem~\ref{thm:chain-duel} for a single duel, which contains $m$, and the machine-checked variants of Section~\ref{sec:formal} need a cap: the machine-checked QROM figures assume $m\le2^{16}$, which the caps of our contract satisfy.

\subsection{Message Flow and Other Instances}
\label{sec:vrf-extension-relation}
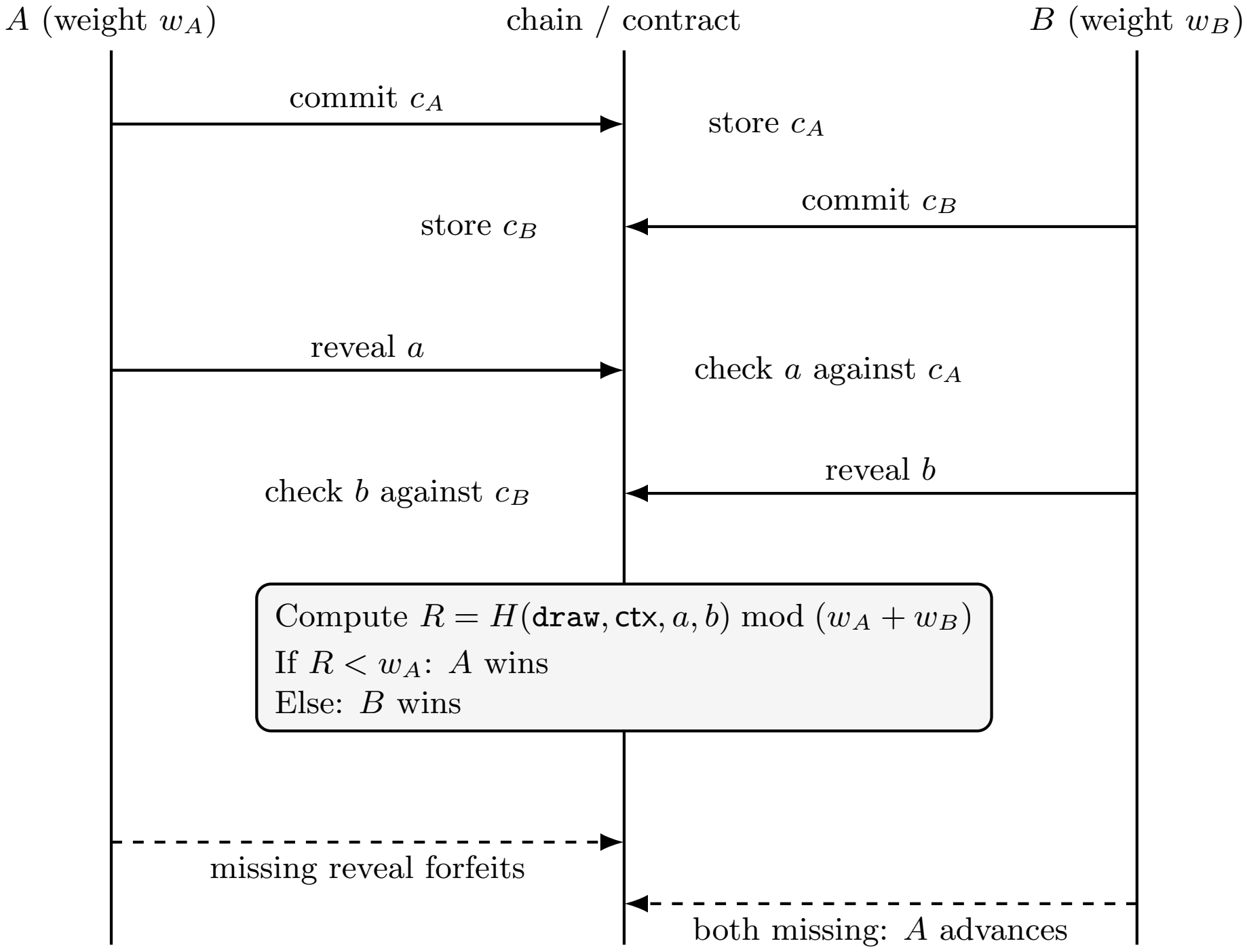
\begin{figure}[t]
\centering
\begin{tikzpicture}[
    >=Latex,
    font=\small,
    lifeline/.style={thick},
    msg/.style={->, thick},
    timeout/.style={->, thick, dashed},
    box/.style={draw, rounded corners, thick, align=left, fill=gray!8, inner sep=5pt}
]

\node (A) at (0,0) {$A$ (weight $w_A$)};
\node (Chain) at (5,0) {chain / contract};
\node (B) at (10,0) {$B$ (weight $w_B$)};

\draw[lifeline] (A) -- (0,-9.0);
\draw[lifeline] (Chain) -- (5,-9.0);
\draw[lifeline] (B) -- (10,-9.0);

\draw[msg] (0,-1.0) -- node[above, sloped] {commit $c_A$} (5,-1.0);
\node[align=left] at (6.4,-1.0) {store $c_A$};
\draw[msg] (10,-2.0) -- node[above, sloped] {commit $c_B$} (5,-2.0);
\node[align=left] at (3.6,-2.0) {store $c_B$};

\draw[msg] (0,-3.4) -- node[above, sloped] {reveal $a$} (5,-3.4);
\node[align=left] at (7.0,-3.4) {check $a$ against $c_A$};
\draw[msg] (10,-4.6) -- node[above, sloped] {reveal $b$} (5,-4.6);
\node[align=left] at (2.8,-4.6) {check $b$ against $c_B$};

\node[box] at (5,-6.2) {Compute $R = H(\texttt{draw},\mathsf{ctx},a,b) \bmod (w_A+w_B)$\\[2pt]
If $R < w_A$: $A$ wins\\
Else: $B$ wins};

\draw[timeout] (0,-8.0) -- node[below, sloped] {missing reveal forfeits} (5,-8.0);
\draw[timeout] (10,-8.6) -- node[below, sloped] {both missing: $A$ advances} (5,-8.6);

\end{tikzpicture}
\caption{Hash-based duel.  The two players first commit to private secrets, then reveal them.  The contract verifies both openings and derives the randomness of the duel from the revealed secrets.}
\label{fig:hash-duel-sequence}
\end{figure}

Figure~\ref{fig:hash-duel-sequence} shows the normal commit--reveal path and the timeout path of $\mathsf{WD}_H$.  It takes four messages per duel (two commitments and two openings).

Theorem~\ref{thm:main-fairness} only uses Definition~\ref{def:eps-fair-duel}, so any other $\varepsilon$-fair weighted duel can replace $\mathsf{WD}_H$ without changing the tournament.  Appendix~\ref{app:vrf-extension} gives a VRF-based instance: it takes two messages per duel and lets a single public value certify the outcome, but it relies on elliptic-curve assumptions.  The chained hash duel of Section~\ref{sec:chain} also takes two messages per duel, so we use hash duels as the main construction.

\section{Contract Requirements, Liveness, and Machine-Checked Proofs}
\label{sec:contract}

The analysis needs little from the chain: an ordered public bulletin board that executes the lottery contract correctly and includes every transaction within $\Delta$.  This section lists what the contract must enforce, bounds liveness and griefing, and describes the machine-checked proofs.  Appendix~\ref{sec:practical-implementation} describes our implementation and its costs.

\paragraph{Contract state and operations.}  The contract holds an \emph{escrow}, the funds deposited by the creator and the players, and the remaining branches, each with a representative and an aggregate weight; it never stores a bracket.  Its operations are: register (before a registration deadline); start the tournament after that deadline if at least two players registered; withdraw a registration before the start; open a duel between any two frontier branches; commit, reveal, and claim a timeout in a duel; join late or top up a frontier branch (before a join deadline and within the cap $W$); request an exit and execute a requested exit; and finalize the lottery and claim the prize.  Anyone may start the tournament, open duels, claim timeouts, execute requested exits, and finalize; only a registered player may withdraw its registration or request its exit, and only the winner may claim the prize.

\paragraph{Requirements from the analysis.}  The contract must enforce the conditions used in the proofs.  Openings are accepted only after both commitments are stored.  Every window is longer than $\Delta$.  With hash chains, the bound $n$ on the number of entries and the number $k$ of prizes are fixed at creation, since the length of an honest chain depends on them (Lemma~\ref{lem:chain-supply}).  The winner is sampled from the full digest.  The weights of an open duel cannot change, joins and top-ups act only on frontier branches, and an exit is executed only on a branch that is not in an open duel.  If neither player meets a deadline, branch $A$ advances, so the escrow can always be released.  The escrow always holds the seed prize plus the aggregate weights of all remaining branches: a duel moves weight from the loser to the winner, a join or top-up adds the same amount to a branch and to the escrow, and an exit removes it from both.  Every payout of Theorem~\ref{thm:main-fairness}, an exit or the final prize, is therefore covered.  A lottery fixes at creation the cap $W$ on the total stake ever contributed, which every registration, late join, and top-up is checked against, and a deadline after which late joins and top-ups are refused.  Because anyone may start the tournament after the registration deadline and each registered player may withdraw until it starts, a creator cannot lock stakes.  A requested exit marks a branch so that it is never paired again, and the payout of an exit always goes to the branch's player.  With hash chains, a link is accepted only at the entry's next index, an entry is in at most one open duel, and its head cannot change while it is.  In the multi-winner lottery, if trading is enabled, trades are accepted only before the first duel of a round, each round waits a trading window before its first duel so that honest players can trade, and at least one ticket per remaining prize stays in play.

\begin{proposition}[Liveness]
\label{prop:liveness}
Let $\tau_c$ and $\tau_r$ be the commit and reveal windows.
\begin{enumerate}
    \item Before the tournament starts, a registered player can recover its stake, or anyone can start the tournament, once the registration deadline has passed.
    \item Every open duel can be resolved within $\tau_c+\tau_r+\Delta$ of its opening, or $\tau_r+\Delta$ for a chained duel, which has no commit window: by its players, or, once a deadline has passed, by anyone who claims the timeout. It is resolved by then if some party submits that claim, which any honest player or third party can do.
    \item An honest player can request its exit at any time.  Its branch is then not paired again, and, once its open duel, if any, is resolved, the player receives the aggregate weight of its branch, which is zero if it lost that duel, within $\tau_c+\tau_r+2\Delta$ of the request.  The last remaining branch is instead paid the whole escrow.
    \item After the late-join deadline no branch is added and each duel removes one, so at most $n-1$ further duels are played.  If some party opens every duel and claims every expired timeout as soon as it can, which any honest player or third party can do, the lottery ends within $(n-1)(\tau_c+\tau_r+2\Delta)$ of the deadline, or of the start of the tournament if joins are disabled. With $k$ prizes this bound applies to each round, and the trading window between rounds and, outside strict chain mode, the rest between layers are added.
\end{enumerate}
\end{proposition}

\begin{proof}
(1) Starting the tournament and withdrawing a registration need only the deadline to have passed.  (2) The reveal window opens when the second commitment arrives, at most $\tau_c$ after the opening; once a window expires, anyone can claim the timeout, which is included within $\Delta$.  (3) After an exit request no duel accepts the branch, so once its current duel has ended, within $\tau_c+\tau_r+\Delta$ by (2), it waits, and anyone can execute the exit, which is included within $\Delta$.  (4) Each duel takes at most $\Delta$ to open and, by (2), at most $\tau_c+\tau_r+\Delta$ to resolve, and duels run one after another in the worst case.
\end{proof}

Without the join deadline, an adversary could keep joining with fresh stake; each join has a fair expected return, so it could prolong the lottery indefinitely at the cost of fees alone.

Table~\ref{tab:liveness} separates what the proofs need for safety from what they need for liveness.  Fairness never depends on a third party: an honest player only has to get its own transactions included in time.  Liveness needs someone to push the lottery forward, but every step that is not a payout to a specific player can be taken by anyone, including the honest player itself.

\begin{table}[t]
\centering
\small
\renewcommand{\arraystretch}{1.15}
\begin{tabular}{@{}>{\raggedright\arraybackslash}p{3.3cm}>{\raggedright\arraybackslash}p{6.2cm}>{\raggedright\arraybackslash}p{4.9cm}@{}}
\toprule
Guarantee & Assumption & Who must act \\
\midrule
Fairness (Thm.~\ref{thm:main-fairness}, Cor.~\ref{cor:coalition}) & $\varepsilon$-fair duel; the honest player's own commitments and openings are included within $\Delta$, and $\Delta$ is below every window & only the honest player \\
Refund before the start (Prop.~\ref{prop:liveness}(1)) & inclusion within $\Delta$ after the registration deadline & the registered player, or anyone starts the tournament \\
Duel resolution (Prop.~\ref{prop:liveness}(2)) & inclusion within $\Delta$ & either player or any third party \\
Exit (Prop.~\ref{prop:liveness}(3)) & inclusion within $\Delta$ & the player requests; anyone executes \\
Termination (Prop.~\ref{prop:liveness}(4)) & a late-join deadline; inclusion within $\Delta$ & anyone opens duels and claims expired timeouts \\
Final payout & inclusion within $\Delta$ & anyone finalizes; the winner claims \\
\bottomrule
\end{tabular}
\caption{Assumptions behind each guarantee.  No guarantee assumes an honest majority, an honest creator, or an external service; the chain is trusted for ordering, inclusion, and correct execution.}
\label{tab:liveness}
\end{table}

\paragraph{Griefing.}  An adversary cannot shift the outcome by more than the duel error, but it can make honest players pay transaction fees.  In each of its duels an honest player sends at most three transactions: a commitment, an opening, and a timeout claim; with hash chains, at most two.  Each of these duels is against a different branch, since one of the two is eliminated, and an adversarial branch is represented by a distinct corrupted entry.  Forcing $j$ duels on an honest player therefore costs the adversary at least $j$ registrations and locks $j$ stakes of at least the minimum stake; a branch that does not commit and open in time loses its duel, stake included, to the honest player.  Every forced duel is thus a fair bet for the honest player, and in our implementation the adversary pays about $1.5$ times the fees it imposes (Appendix~\ref{sec:practical-implementation}).  Because the adversary chooses the pairings, it can decide when these duels happen, but there are at most $n-1$ of them.  An honest player who does not want to keep paying can request its exit at any time and receive its current aggregate weight within one duel (Proposition~\ref{prop:liveness}).  With several prizes the bound on forced duels is $k(n-1)$, and a forfeit costs a corrupted entry its branch in that round only, not its tickets, so the same entries can return in every round; the ratio of $1.5$, which counts registrations, does not carry over, and the adversary then pays only the fees of its own transactions in each forced duel.

\paragraph{Fresh secrets.}  Theorems~\ref{thm:hash-duel} and~\ref{thm:hash-duel-qrom} assume a fresh secret for every duel, and our client samples a fresh 64-byte secret.  A player may instead derive each secret from one 512-bit seed $s$ as
\[
s_i=H(\texttt{secret}_0,s,\mathsf{ctx}_i)\,\|\,H(\texttt{secret}_1,s,\mathsf{ctx}_i).
\]
  This adds a term $q/2^{512}$ to Theorem~\ref{thm:hash-duel} and one more O2H step, about $4(q+1)/2^{256}$, to Theorem~\ref{thm:hash-duel-qrom}.  A derivation with a single 256-bit hash would reduce $\lambda$ to $256$ and the hiding term to about $2^{-62}$ at $q=2^{64}$.  The seed itself must have 512 bits of entropy: a 256-bit seed expanded to 512 bits gives the same $2^{-62}$.  With the extra step paid in both roles, $\varepsilon$ is about $2^{-186.04}$ at $q=2^{64}$, still below $2^{-186}$ but with almost no margin.  A forward hash chain $s_{i+1}=H(s_i)$ must \emph{not} be used: revealing $s_i$ would disclose every later secret, and a future opponent could choose its own secret to win.  The reverse chain of Section~\ref{sec:chain} is the safe way to commit once.

\subsection{Machine-Checked Proofs}
\label{sec:formal}

We formalized the classical parts of our proofs, and the arithmetic of the quantum ones, in Lean~4 with Mathlib, in the folder \texttt{formal} of the repository\repocite{}; there is no \texttt{sorry}, only the standard axioms are used, and a continuous-integration job rebuilds the proofs on every change.  Table~\ref{tab:formal} in Appendix~\ref{app:formal-table} lists, for each result, what is checked and what enters as a hypothesis or is proved by hand; the paragraphs below give the details that do not fit in it.  The statements of Appendix~\ref{app:additional-robustness} are not formalized, and there is no full refinement proof of the contract.

\paragraph{$\mathsf{WD}_H$ in a lottery.}  For Definition~\ref{def:eps-fair-duel} in the ROM, the lottery is a program that combines the adversary, the other honest players, the contract and any selection rule, and interacts with one honest player, who commits with fresh secrets and reveals once the opponent's commitment is posted.  We build the three-phase adversary that runs this program up to the marked duel, show that re-sampling the marked secret maps real runs to its runs, split the rule by the marked role, and obtain the bound of Proposition~\ref{prop:hash-lift-rom} for $\ell_c=\ell$ and $q$ oracle calls in total, with the accounting of its proof.

\paragraph{Quantum adversaries.}  For Theorems~\ref{thm:hash-duel-qrom} and~\ref{thm:chain-duel} the extraction and O2H lemmas are hypotheses, and so are the weighted game hops of the lifts to Definition~\ref{def:eps-fair-duel}; what is checked is the classical part listed in Table~\ref{tab:formal} and the arithmetic over the hops.  The O2H lemma itself has been machine-checked in Isabelle~\cite{heidler2025o2h}, so, among the cited lemmas, online extraction is the only one without a machine-checked proof that we know of.  That formalization is in another prover and is not linked to ours, and the side conditions of our O2H steps, the independence of $S$ and the bound on $\max_x\Pr[x\in S]$, are checked by hand.  For the chained duel, the figure $\varepsilon<2^{-186}$ rests on the hand proof of Proposition~\ref{prop:chain-lift}; the conditional lift that we check, for one honest entry with at most $2^{16}$ links, gives $\varepsilon<2^{-164}$.

\paragraph{The chained duel.}  For Theorem~\ref{thm:chain-duel} in the ROM we model the $d=m-j$ unopened links between the honest link $x_j$ and the seed as independent random functions that the adversary may query, replace them by fresh values one link at a time, and reduce to the checked proof of Theorem~\ref{thm:hash-duel}; this gives $\Pr[X\text{ wins}]\ge w_X/N-\mu_N-\bigl(q_1+q_1(q_1+1)/2+q_2+1+d(q_1+q_2)\bigr)/2^{\lambda}$, where $q_1$ and $q_2$ count the adversary's queries before and after it fixes its head.  We also check the lift to Definition~\ref{def:eps-fair-duel} in the ROM, for one honest entry with a chain and a rule that marks a duel in which this entry opens a given link in a given role.  The three-phase game of $\mathsf{WD}_H$ is extended so that the adversary's first phase sees the honest head, the same replacement is applied to the signed payoff of Definition~\ref{def:eps-fair-duel}, which costs twice as much per query, and the checked proof for $\mathsf{WD}_H$ finishes the argument.  For a rule that marks a duel in which the honest entry opens the link with $d$ links above it, this gives $\varepsilon=\mu+\bigl(q_1+q_1(q_1+1)/2+q_2+1+2d(q_1+q_2)\bigr)/2^{\lambda}$ for each role, with $\mu$ needed only in role $B$.  Adding the two roles gives $\varepsilon=\mu+\bigl(2q_1+q_1(q_1+1)+2q_2+2+4d(q_1+q_2)\bigr)/2^{\lambda}$ and covers the rule of Theorem~\ref{thm:main-fairness} when the $k$-th duel of the entry opens its $k$-th link, that is, within one round and without a replaced head.  The lottery with several rounds rests on the hand proof of Proposition~\ref{prop:chain-lift}, which also assumes that honest heads are never replaced.

\paragraph{The deployed contract.}  To connect the models with the deployed contract, a deductive verifier for the contract language checks that the commit and timeout-claim operations revert exactly outside the windows of the timed model and make its transitions, including the weight transfer, and generated unit tests replay random duel traces on the contract with the outcomes the Lean model predicts (Appendix~\ref{sec:practical-implementation}).

\section{Conclusion}
\label{sec:conclusion}

We presented a tournament lottery for one or several prizes whose only cryptographic primitive, beyond the transaction authentication of the underlying chain, is a hash function. With several prizes, fairness in expectation is not enough: we defined coalition dominance, showed that one-shot networks and parallel tournaments violate it, and proved that sequential rounds with ticket counters achieve it; trades between rounds at the price $R/T$ add top-ups, late joins, and early payouts without changing anyone else's expected payout, though not under coalition dominance. Both lotteries rest on a reduction of weighted $n$-player lotteries to weighted duels. We proved that any $\varepsilon$-fair duel, composed through a weight-carrying tournament, gives every honest player an expected payout of at least its stake and a winning probability of at least its stake share, both up to $(n-1)\varepsilon$, even under adaptive pairing and early exits; for equal stakes and a fixed bracket these correspond to the two notions of game-theoretic fairness of Chung et al.~\cite{chung2021game}. A player's funds are released within one duel after it requests its exit, and a lottery ends after at most $n-1$ duels once joins close. The security of the lottery therefore reduces to the security of a single duel. Theorem~\ref{thm:hash-duel-qrom} shows that our hash-based duel remains $\varepsilon$-fair against quantum adversaries in the quantum random-oracle model; end-to-end post-quantum security still requires post-quantum transaction authentication on the chain. A reverse hash chain lets each player commit once, so that a duel takes two messages. Our implementation uses the 512-bit commitments that the quantum bound calls for; its cost per player is within a small factor of Tyche's single-winner lottery, which was measured on a different network (Appendix~\ref{sec:practical-implementation}).

\appendix

\section{Related Work in Detail}
\label{app:related}

Several families of approaches already exist for on-chain randomness and lottery design, but each comes with meaningful tradeoffs.

\textbf{External randomness beacons.}
Distributed beacons such as DRAND~\cite{drand} and similar public randomness services provide verifiable randomness, but they introduce external dependencies and oracle-style assumptions.  In practice, these services can experience downtime or degraded availability, which directly affects applications that depend on them~\cite{cloudflare-beacon,drand-github}.  For systems that aim to be fully self-contained on-chain, this is a significant drawback.

\textbf{Block-hash-based randomness.}
A simple alternative is to derive randomness from recent block hashes.  This is attractive from an engineering perspective, but it is vulnerable to validator manipulation and grinding attacks~\cite{validator-grinding,bonneau2015bitcoin}.  If the value of influencing the lottery exceeds the cost of manipulating block production, the resulting randomness is no longer trustworthy.

\textbf{Advanced cryptographic constructions.}
More sophisticated protocols rely on threshold cryptography, verifiable delay functions, zero-knowledge systems, trusted execution environments, or related machinery~\cite{vdf-lottery,threshold-lottery,fplotto,tee-consensus}.  These designs often strengthen security, but they also add latency, implementation complexity, coordination overhead, or hardware trust assumptions.

\textbf{Native chain randomness.}
Several chains give contracts randomness that their validators produce.  Sui~\cite{sui-random}, Aptos, whose construction weights the shares by stake~\cite{aptos-aip41,das2024weighted}, Flow~\cite{flow-randomness}, and the Internet Computer~\cite{icp-randomness} run a threshold VRF, so that each output needs a stake-weighted threshold of validators.  Other chains derive it from the VRF outputs of block producers: on NEAR the seed is the producer's signature on the previous block, which the producer knows in advance~\cite{near-random}; on Polkadot it accumulates the VRF outputs of block authors and can be biased by those who produce blocks at epoch boundaries~\cite{substrate-babe}; Harmony feeds validators' VRF outputs into a VDF and exposes the result to contracts~\cite{harmony-vrf}.  Algorand offers a beacon contract to which a service of the Algorand Foundation submits VRF proofs~\cite{algorand-beacon}, and Ethereum exposes RANDAO, a commit--reveal beacon that the last revealer can bias~\cite{randao-eth}.  Raffles have been built on such beacons as well as on oracle VRFs and drand~\cite{chen2023raffle}.  On these chains the obvious question is why an application should not simply call the beacon.  The beacon is easier to use: one call settles a draw in a single transaction, with no interaction between players.  Its guarantees are of a different kind.  The output is unpredictable and unbiased only if the producers behave: at best, a stake-weighted threshold of validators does not collude, an assumption about the incentives of a committee rather than about the players; the application is tied to one chain; and the elliptic-curve and pairing-based VRFs behind these beacons are not post-quantum.  In our protocol only the players contribute randomness, no third party can predict or bias the outcome, and the chain is trusted only for ordering, timely inclusion, and correct contract execution.  We therefore treat native beacons as a different trust model rather than as competing constructions, and compare only costs, against \texttt{sui::random}, in Appendix~\ref{sec:practical-implementation}.

\textbf{Why forfeits suffice.}
Cleve~\cite{cleve1986limits} showed that two parties cannot toss an unbiased coin if one of them may abort.  Lotteries with deposits avoid this bound by turning an abort into a loss for the aborting player~\cite{andrychowicz2014secure,bentov2014zero}: withholding an opening can only hurt the player that withholds it.  Our duels apply the same rule through on-chain timeouts.

\textbf{Tournament-based lotteries.}
Andrychowicz et al.~\cite{andrychowicz2014secure} and Bentov and Kumaresan~\cite{bentov2014zero} built fair multiparty lotteries on Bitcoin that need collateral quadratic in $n$.  Miller and Bentov~\cite{miller2017zero} and, concurrently, Bartoletti and Zunino~\cite{bartoletti2017constant} avoided most of that cost by arranging duels between two players in a binary tournament of depth $O(\log n)$.  Uchizono, Nakai, Watanabe, and Iwamoto~\cite{uchizono2023constant} extend the protocol of Bartoletti and Zunino to any number of players and to $k$ winners among $n$, keeping the constant deposit.  PureLottery~\cite{ballweg2023purelottery,purelottery} uses a single-elimination tournament for leader election and already supports integer weights with the weight-carrying tournament described here: each duel is won with probability $w_1/(w_1+w_2)$, and the winner carries $w_1+w_2$ up the bracket.  It also makes the observation that every duel here relies on: leader election is easier than generating shared randomness, because a player who refuses to reveal only lowers its own chance.  Its thesis version discusses four ways to elect several leaders~\cite[Sec.~8.2]{purelottery}, which we revisit in Section~\ref{sec:multi}.  Tyche~\cite{tyche} gives coalition-resistant lotteries with arbitrary payouts, and its single-winner variant uses the same weighted tournament.  Tyche defines fairness through the expected payout of an honest player and requires that any honest player can drive the protocol to completion; Miller and Bentov ask for a payoff that stochastically dominates the ideal one and for termination by a fixed time.  Table~\ref{tab:guarantees} compares these guarantees with ours.  We build on these ideas. Our main contribution is a notion of fairness for several prizes and a lottery that meets it (Section~\ref{sec:multi}). It rests on a composition theorem that does not depend on how each duel is implemented and that holds under adversarial pairing while players join, top up, and exit (Section~\ref{sec:tournament}), which we instantiate with a duel that uses only a hash function and prove fair in the random-oracle model and against quantum adversaries (Section~\ref{sec:hash-duel}).

\textbf{Game-theoretically fair leader election.}
A line of work in cryptography studies the same tournament as a leader-election protocol. Chung, Chan, Wen, and Shi~\cite{chung2021game} define two notions of game-theoretic fairness against coalitions of any size: no coalition can raise its own probability of being elected, and no coalition can lower that of an honest player. They show that Blum's coin toss composed in a tournament tree meets both, up to a negligible error, when its commitments are publicly verifiable and non-malleable, and they study how few rounds suffice under approximate fairness. Komargodski, Matsuo, Shi, and Wu~\cite{komargodski2022logstar} reduce the number of rounds further, and Klein, Komargodski, and Zhu~\cite{klein2024impossibility} prove limits for commit-and-reveal protocols and note that the tournament tree is perfectly fair.  Komargodski et al.\ also elect committees of several members; their fairness notions bound a coalition's expected share of the seats and each honest player's probability of a seat~\cite[Sec.~3.2]{komargodski2022logstar}, which are bounds in expectation and on single players, not on the distribution of a coalition's seats as in Definition~\ref{def:dominance}.  Earlier, Chung, Guo, Lin, Pass, and Shi~\cite{chung2018coin} defined game-theoretic fairness for multiparty coin toss, and Wu, Asharov, and Shi~\cite{wu2022complete} characterized when it can be achieved against large coalitions; Abraham, Dolev, and Halpern~\cite{abraham2019leader} study leader election as an equilibrium among rational agents.  Thyagarajan, Soni, and Wu~\cite{thyagarajan2024sampling} study game-theoretically fair sampling from general distributions and observe that composing fair two-sided coin tosses need not give a fair many-sided one, and Chan, Kuang, and Xue~\cite{chan2024permutation} sample permutations position by position against coalitions, to approximate Shapley values; both treat sampling among parties without stakes. With one ticket for each player and equal prizes, a fair position-by-position sampler of a uniform permutation is our sequential lottery of Section~\ref{sec:sequential}; what we add is weighted tickets, non-increasing unequal prizes, a bound on every threshold of a coalition's total payout, and an error that holds for any $\varepsilon$-fair duel. The observation of Thyagarajan, Soni, and Wu does not reach our composition theorem, which is about leader election: each duel decides only between the branches of its own two players, every honest player wants its own branch to win in every duel it plays, and Definition~\ref{def:eps-fair-duel} is stated for that player. We study weighted on-chain lotteries with dynamic participation and the distribution of a coalition's aggregate payout. For equal stakes, a fixed bracket, and one prize, Corollary~\ref{cor:coalition} and the second bound of Theorem~\ref{thm:main-fairness} correspond to these two notions. That line of work fixes the players and gives them equal stakes, and mostly optimizes rounds; we keep the tournament and ask what fairness means for weighted stakes, an adversarially chosen schedule, players who join, top up, or exit, and several prizes, and we give concrete bounds in the random-oracle and quantum random-oracle models for a duel built from a hash function alone.

In contrast to the threshold, VDF, and TEE-based designs above, our protocol needs no setup, committee, or special hardware: each duel uses only a hash function and the chain's ordering, and the security of the whole lottery reduces to that of one duel.

\begin{table}[!t]
\centering
\footnotesize
\setlength{\tabcolsep}{3pt}
\renewcommand{\arraystretch}{1.15}
\begin{tabular}{@{}>{\raggedright\arraybackslash}p{1.7cm}*{5}{>{\raggedright\arraybackslash}p{2.72cm}}@{}}
\toprule
 & Miller--Bentov~\cite{miller2017zero} & Bartoletti--Zunino~\cite{bartoletti2017constant} & PureLottery~\cite{ballweg2023purelottery,purelottery} & Tyche, single winner~\cite{tyche} & This work \\
\midrule
Fairness & Payoff stochastically dominates the ideal lottery, up to $\mathrm{negl}(\lambda)$ & Expected payoff $\ge-\mathrm{negl}$ for any deposit~\cite[Thm.~5]{bartoletti2017constant}; ideal distribution in an honest execution, and also if $d>0$ and adversaries are rational~\cite[Thm.~4]{bartoletti2017constant} & With equal stakes, each honest player wins w.p.\ at least $1/n$~\cite[Sec.~7]{purelottery}; weights are defined in~\cite[Sec.~5.5]{purelottery} & Expected payout at least that of an honest execution~\cite[Def.~5]{tyche} & $\E[X_i]\ge\E[c_i]-(n-1)\varepsilon W$ and $\Pr[\text{win}]\ge\E[c_i]/W-(n-1)\varepsilon$ (Thm.~\ref{thm:main-fairness}) \\
Coalitions & up to $n-1$ players & up to $n-1$ players & up to $n-1$ players; a coalition of $t$ wins w.p.\ $\le t/n$ & up to $n-1$ players & up to $n-1$ players; without joins, top-ups, or early exits, a coalition wins w.p.\ $\le W_C/W+(n-1)\varepsilon$ (Cor.~\ref{cor:coalition}) \\
Proofs & argument in the text & cryptographic definitions and theorems; one proof is a sketch & argument in the text & short proofs in the text & composition proof for any $\varepsilon$-fair duel; ROM and QROM proofs for the hash duel \\
Stakes & equal & equal & weighted (integer) & weighted & weighted \\
Bracket & fixed & fixed & fixed at registration & fixed & chosen adaptively by the adversary \\
Joins, top-ups, exits & none & none & resign with refund during registration~\cite[Sec.~6]{purelottery}; none after & none & late joins and top-ups up to a cap; exit at any time; with several prizes, trades between rounds \\
Liveness & payouts by $T_{\mathrm{final}}=O(\log n)$ if any player is honest & ends within $6\log_2 n$ ledger delays after setup & proceeds past players who do not reveal; argued game-theoretically & any honest player can drive completion~\cite[Def.~7]{tyche} & exit paid within $\tau_c+\tau_r+2\Delta$; refund after the registration deadline; at most $n-1$ duels (Prop.~\ref{prop:liveness}) \\
Collateral & none & constant deposit $d\ge0$ & none required; a deposit is optional~\cite[Sec.~5]{purelottery} & none & none \\
Depth (duels in sequence) & $O(\log n)$ & $\log_2 n$ & $\lceil\log_2 n\rceil$ & $\log_2 n$, in $\log_2 n+3$ phases of communication~\cite[Sec.~4.3]{tyche} & $\lceil\log_2 n\rceil$ for a balanced schedule, at most $n-1$ \\
Assumptions & hash commitments, signatures, bounded delay; on Bitcoin, SegWit, CLTV, and $2^{O(n)}$ pre-signed transactions & hash, signatures, robust ledger; on Bitcoin, a signature mode that Bitcoin lacks & hash commitments; Ethereum contract with a finality break between layers & commitments from a collision-resistant hash function; bulletin board with a rough clock and censorship resistance & a hash function in the (Q)ROM; inclusion within $\Delta$ \\
Quantum adversaries & not addressed & not addressed & not addressed & not addressed & QROM proof (Thm.~\ref{thm:hash-duel-qrom}) \\
\bottomrule
\end{tabular}
\caption{Guarantees of tournament-based lotteries as stated in each paper.  ``Not addressed'' means that the paper does not discuss the point.  Miller--Bentov and Bartoletti--Zunino assume that $n$ is a power of two; Tyche's shuffling-network variants~\cite[Secs.~5.3 and~6]{tyche} are unweighted; its perfect-shuffling variant~\cite[Sec.~5.4]{tyche} is marked as weighted in Tyche's own comparison table, and its text notes that the weighted adaptation changes the distribution.  PureLottery's fairness and coalition bounds are for equal stakes.}
\label{tab:guarantees}
\end{table}

\textbf{Expected payout versus the outcome distribution.}
Tyche's fairness notion bounds an honest player's \emph{expected} payout~\cite[Def.~5]{tyche}.  When several prizes are paid, this does not determine the distribution of what a coalition holding several tickets receives.  In the correct shuffling network of~\cite[Fig.~7]{tyche} with eight wires and two equal prizes, the two prize positions always receive one ticket from an odd input wire and one from an even one (Appendix~\ref{sec:related-work}).  Two tickets on wires of the same parity therefore win exactly one prize with probability $\tfrac12$ and nothing otherwise, while two tickets on wires of different parity win $0$, $1$, or $2$ prizes with probabilities $\tfrac{9}{16},\tfrac{6}{16},\tfrac{1}{16}$: the mean is the same, the variance is not.  Tyche notes that outcomes of a correct but not perfect network depend on the initial order~\cite[Sec.~5.3]{tyche}, and PureLottery calls the same effect for several leaders the winning outcome variability problem~\cite[Sec.~8.2]{purelottery}.  Both propose to randomize the order with values revealed by the players.  Tyche itself observes that an adversary can bias its permutation by not revealing, at the price of expected payout, and regards this mitigation as sufficient against an almost risk-neutral adversary~\cite[Sec.~5.3]{tyche}.  If the order is computed from the values that were revealed, a player that reveals last can withhold the value of one of its tickets to choose among several orders, and we quantify what this does to the distribution.  None of this contradicts their theorems, which are about expectations.  With one prize and no early exits, the issue disappears: the payout of any player or coalition is either $0$ or the \emph{pot}, everything the lottery pays out, so a bound on its winning probability fixes its whole distribution.  This is why we state Theorem~\ref{thm:main-fairness} and Corollary~\ref{cor:coalition} as probability bounds, and why adversarial pairing, which lets a coalition place its own branches against each other, gains it nothing.  Section~\ref{sec:multi} turns this into a definition and gives a multi-winner lottery that meets it.

\textbf{What we claim about earlier work.}
We separate three kinds of statement.  \emph{Shown:} properties of the constructions as their sources specify them, which hold in an honest execution or by the placement of tickets alone.  The winning sets of one network or tournament with several survivors, and of parallel tournaments with de-election, are not uniform, so coalition dominance fails (Section~\ref{sec:shortcuts}).  These are counterexamples to a property that the sources do not claim, not to their theorems.  \emph{Underspecified:} points on which the published descriptions are silent, where our statement depends on a reading that we state.  One is that commitments are not bound to a duel or a role (Section~\ref{sec:weighted-hash-duel}), a safeguard that Miller and Bentov already required~\cite{miller2017zero}: in PureLottery's unweighted two-party game, with its registration order, copying contradicts its stated bound for an honest participant, while its weighted game limits the gain to at most $1/k$ for a node of weight $k$; with Tyche's ordering copying needs influence over transaction order; and an implementation of either may add the binding.  Another is how the order is computed when a reveal is withheld (Section~\ref{sec:shortcuts}).  A third is which two players' values decide each step of Tyche's perfect shuffling: under every such rule two colluding players gain, and using all values of the round removes the gain (Proposition~\ref{prop:tyche-shuffle}).  \emph{Not examined:} the generalizations of Tyche's perfect shuffling to parallel instances, PureLottery's reshuffle between layers, and every deployment.  We analyzed the published descriptions only; we did not test a deployed contract and claim no exploit of one.

\section{Deferred Proofs}
\label{app:deferred}

\subsection{Proof of Lemma~\ref{lem:extract-adaptive}}
\label{app:proof-lem:extract-adaptive}
\begin{proof}
\emph{Normal form.}  We first change the adversary without changing what the lemma bounds.  If it makes fewer than $q$ queries, it makes dummy queries on a fixed input after its last one and discards their answers; if it never outputs $t$, it outputs a fixed $t_0$ after its last query; if it would output $\bot$, it outputs a fixed $x_0$ and sets a classical flag.  These changes act only on registers that the lemma's joint distribution does not contain or that are traced out, so that distribution is a marginal of the new one, and the extraction failure of the lemma, which requires $x\ne\bot$, is contained in the extraction failure of the new adversary.  As in~\cite{don2022online}, the experiment ends with the check query $\mathcal{S}.\mathsf{RO}(x)$, which we count as query $q+1$.

\emph{State.}  The run alternates the adversary's operations on its own registers, which may include measurements, with oracle queries; the simulator keeps its database in a register $\mathsf{DB}$, and $\mathcal{S}.\mathsf{E}$ acts on $\mathsf{DB}$, on the classical register that holds $t$, and on a fresh register that receives $\hat{x}$.  We record every measurement outcome in a classical history $h$.  After each step the joint state is therefore a classical-quantum state $\sum_h p_h\,|h\rangle\langle h|\otimes\rho_h$, and the number $\tau(h)\in\{0,\dots,q\}$ of queries made before $t$ is output is a function of $h$.

\emph{Hybrids.}  For $j=0,\dots,q$, let $E_j$ be the simulated run in which $\mathcal{S}.\mathsf{E}(t)$ is applied right before query number $\max(\tau,j)+1$.  $E_0$ extracts when $t$ is output, and $E_q$ extracts right before the check query.  $E_q$ is the simulated run of Lemma~\ref{lem:extract} for the adversary that keeps $t$ until it has made all $q$ queries and then outputs it, with $q_1=q$ and $q_2=0$.  So the joint distribution in $E_q$ is within $8\sqrt2/2^{\ell_c/2}$ of the real run, and its extraction failure is at most $8\sqrt2/2^{\ell_c/2}+(40e^2(q+2)^3+2)/2^{\ell_c}$.

\emph{One step.}  Fix $j<q$.  On every history with $\tau(h)>j$, the runs $E_j$ and $E_{j+1}$ apply the same operations.  On a history with $\tau(h)\le j$, they differ only in the order of $\mathcal{S}.\mathsf{E}(t)$ and query $j+1$: $E_j$ applies the extraction before the query and $E_{j+1}$ after it, together with the adversary's operations up to query $j+2$.  Those operations act on the adversary's registers, which the extraction does not touch, so they commute with it exactly, measurements included.  The query register is part of the adversary's registers and is independent of the classical register of $t$, so for the state $\rho_h$ before query $j+1$ and the fixed value $t=t(h)$, the two orders give states within $\|[\mathcal{S}.\mathsf{E}_t,\mathcal{S}.\mathsf{RO}]\|\le 8\sqrt2/2^{\ell_c/2}$ in trace distance~\cite[Thm.~4.3, item~2(c)]{don2022online}: for a purification $|\psi\rangle$ of $\rho_h$, the two vectors differ by $[\mathcal{S}.\mathsf{E}_t,\mathcal{S}.\mathsf{RO}]|\psi\rangle$, and the trace distance between pure states is at most the norm of their difference.  Averaging over $h$, with weights $p_h$, the cq states of $E_j$ and $E_{j+1}$ at this point are within $\Pr[\tau\le j]\cdot 8\sqrt2/2^{\ell_c/2}$; the remaining operations are the same in both runs, and trace distance does not increase under them.

\emph{Sum.}  Summing over $j<q$ and adding the bounds for $E_q$ gives $8\sqrt2\,(q+1)/2^{\ell_c/2}$ for the distance of $E_0$ from the real run, for the adversary's outputs, its final state, the oracle value at $x$, and the flag, and $8\sqrt2\,(q+1)/2^{\ell_c/2}+(40e^2(q+2)^3+2)/2^{\ell_c}$ for the extraction failure in $E_0$, since the failure event is decided by registers that the hybrids compare.
\end{proof}

\subsection{Proof of Theorem~\ref{thm:hash-duel-qrom}}
\label{app:proof-thm:hash-duel-qrom}
\begin{figure}[t]
\centering
\begin{tikzpicture}[
    >=Latex, font=\small,
    game/.style={draw, rounded corners, thick, minimum height=1.35cm, align=center, fill=blue!7, text width=2.25cm},
    lab/.style={font=\scriptsize, align=center}
]
\node[game] (g0) {Real game\\[2pt]{\scriptsize oracle $H=(H_B,H_{\mathrm{rest}})$}};
\node[game, right=1.75cm of g0] (g1) {Game 1\\[2pt]{\scriptsize $\mathcal{S}$ simulates $H_B$ and extracts $\hat b$ from $c_B$}};
\node[game, right=1.75cm of g1] (g2) {Game 2\\[2pt]{\scriptsize $G$ replaces $H_{\mathrm{rest}}$ on $S_a$ until $A$ reveals}};
\node[game, right=1.75cm of g2, fill=green!10] (g3) {Ideal\\[2pt]{\scriptsize $Y$ uniform given $\hat b$; $B$ wins w.p.\ $\le w_B/N$}};
\draw[->, thick] (g0) -- node[lab, above]{Lem.~\ref*{lem:extract}} node[lab, below]{$2\delta+O\big(\tfrac{q^3}{2^{\ell_c}}\big)$} (g1);
\draw[->, thick] (g1) -- node[lab, above]{Lem.~\ref*{lem:o2h}} node[lab, below]{$\tfrac{4(q+1)}{2^{\lambda/2}}$} (g2);
\draw[->, thick] (g2) -- node[lab, above]{modulo} node[lab, below]{$\mu_N$} (g3);
\end{tikzpicture}
\caption{Games in the proof of Theorem~\ref{thm:hash-duel-qrom}, with the loss of each step; $\delta=8\sqrt2\,(q+1)/2^{\ell_c/2}$.  The lift to Definition~\ref{def:eps-fair-duel} runs the sequence once for each role of the marked player, which doubles the first two losses; Table~\ref{tab:qrom-terms} gives their size.}
\label{fig:qrom-games}
\end{figure}
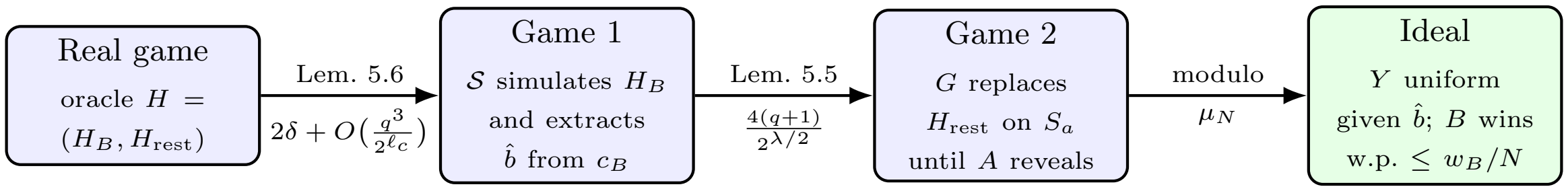

Figure~\ref{fig:qrom-games} shows the sequence of games used in the proof.

\begin{proof}
As in the classical proof, assume that $A$ is honest and $B$ is corrupted, and let $\mathsf{Win}$ be the event that $B$ posts a valid opening $b$ and $H(\texttt{draw},\mathsf{ctx},a,b)\bmod N\ge w_A$; a missing commitment or opening by $B$ makes $A$ win.  Split the oracle into $H_B$, its restriction to role-$B$ commitment inputs $(\texttt{commit},\mathsf{ctx},B,\cdot)$ of this duel, and $H_{\mathrm{rest}}$, its restriction to all other inputs.  These are independent random oracles, and each query to $H$ is answered with one query to each.

\emph{Game~1 (extraction).}  Fix $a$ and $H_{\mathrm{rest}}$, which are independent of $H_B$.  The adversary is then a two-stage algorithm with oracle $H_B$ that outputs $t=c_B$ and later $x=b$; the contract's check of the opening is the final query $\mathcal{S}.\mathsf{RO}(b)$.  Here $b$ is the opening that the contract accepts; attempts that it rejects are among the $q$ queries, and if $B$ posts no commitment or no valid opening, it forfeits.  Replace $H_B$ by $\mathcal{S}$ and compute $\hat b\leftarrow\mathcal{S}.\mathsf{E}(c_B)$ when $c_B$ is posted.  With $\delta=8\sqrt2\,(q+1)/2^{\ell_c/2}$, Lemma~\ref{lem:extract-adaptive} gives $\Pr_0[\mathsf{Win}]\le\Pr_1[\mathsf{Win}]+\delta$, where $\Pr_0$ and $\Pr_1$ refer to the real game and Game~1, and $\Pr_1[b\ne\hat b\wedge b\text{ valid}]\le\delta+(40e^2(q+2)^3+2)/2^{\ell_c}$.  Let $F$ be the event that $\hat b\neq\bot$ and $H_{\mathrm{rest}}(\texttt{draw},\mathsf{ctx},a,\hat b)\bmod N\ge w_A$.  Since $\mathsf{Win}\wedge b=\hat b$ implies $F$,
\[
\Pr_1[\mathsf{Win}]\;\le\;\delta+\frac{40e^2(q+2)^3+2}{2^{\ell_c}}+\Pr_1[F].
\]
By the ordering rule, $c_B$ and hence $\hat b$ are fixed before $A$ reveals $a$, so $F$ is determined by $a$, by $H_{\mathrm{rest}}$ on $S_a$ (defined below), and by the classical value $\hat b$ at the time $A$ reveals.

\emph{Game~2 (hiding).}  Let $S_a$ be the set of inputs of $H_{\mathrm{rest}}$ that contain $a$ as $A$'s secret: $(\texttt{commit},\mathsf{ctx},A,a)$ and every $(\texttt{draw},\mathsf{ctx},a,\cdot)$.  Let $G$ equal $H_{\mathrm{rest}}$ outside $S_a$ and be an independent random function on $S_a$, and let $z=(c_A,a,H_{\mathrm{rest}}|_{S_a})$.  Define $\mathcal{A}=(\mathcal{A}_1,\mathcal{A}_2)$: $\mathcal{A}_1$ receives only $c_A$, runs Game~1 up to $A$'s reveal (including $\mathcal{S}$, the contract and, when the duel is part of a lottery, the other honest players), and outputs $\hat b$; $\mathcal{A}_2$ makes no query and outputs $\mathbf{1}[F]$, computed from $\hat b$ and $z$.  Then $\Pr[\mathcal{A}^{H_{\mathrm{rest}}}(z)=1]=\Pr_1[F]$.  All queries are made by $\mathcal{A}_1$.  Whatever the value of $a$, $G$ is a uniformly random function and $c_A$ is uniform and independent of $G$, so $S_a$ is independent of $(G,c_A)$, and $\max_x\Pr[x\in S_a]=2^{-\lambda}$, since each input lies in $S_a$ for at most one value of $a$.  The simulator $\mathcal{S}$ answers only role-$B$ inputs, which lie outside $S_a$, and its randomness is independent of $H_{\mathrm{rest}}$ and $a$, so it is part of $\mathcal{A}_1$; Lemma~\ref{lem:o2h} allows arbitrary internal state.  Oracle calls by honest players and the contract before the reveal are at inputs outside $S_a$, where $G$ and $H_{\mathrm{rest}}$ agree.  Lemma~\ref{lem:o2h} gives
\[
\Pr_1[F]\;\le\;\Pr[\mathcal{A}^{G}(z)=1]+2\sqrt{(q+1)\cdot4q\cdot2^{-\lambda}}\;\le\;\Pr[\mathcal{A}^{G}(z)=1]+\frac{4(q+1)}{2^{\lambda/2}} .
\]
In $\mathcal{A}^{G}(z)$, $\hat b$ is a function of $G$, $c_A$, and the state of $\mathcal{S}$, while $H_{\mathrm{rest}}(\texttt{draw},\mathsf{ctx},a,\hat b)$ is uniform and independent of these, so $\Pr[\mathcal{A}^{G}(z)=1]\le w_B/N+\mu_N$ by Lemma~\ref{lem:appendix-modulo-cdf}.  In this role the bias of $Y\bmod N$ favors the honest player, so the bound holds even without $\mu_N$; the term is needed only when the honest player has role $B$, as in the classical case.  Combining the three inequalities, $\Pr_0[\mathsf{Win}]$ is at most $w_B/N$ plus the error terms of the theorem.
\end{proof}

\subsection{Proof of Proposition~\ref{prop:hash-lift-qrom}}
\label{app:proof-prop:hash-lift-qrom}
\begin{proof}
In a lottery the context of the marked duel and the marked role are chosen adaptively, so the proof of Theorem~\ref{thm:hash-duel-qrom} is run with context-independent sets.  The reduction below needs to be bounded only in its number of oracle queries, not in its running time, since Lemmas~\ref{lem:extract-adaptive} and~\ref{lem:o2h} hold for query-bounded algorithms with arbitrary internal state; this is why it may hold a whole table of oracle values.  The opponent of the marked player may be honest or corrupted: in either case its commitment is evaluated through $\mathcal{S}$, and its calls count towards $q$.  Split the selection rule into the rule that keeps only marks of role $A$ and the rule that keeps only marks of role $B$; the left side of Definition~\ref{def:eps-fair-duel} is the sum of the two parts.  Consider role $A$ (event $D^A$).  The marked player samples its secret $a$ after the duel is opened, uniformly and independently of everything before, so we may sample $a$ at the start.  Let $H_B$ be the restriction of $H$ to \emph{all} role-$B$ commitment inputs $(\texttt{commit},\cdot,B,\cdot)$, a fixed domain, and $H_{\mathrm{rest}}$ the rest.  $\mathcal{S}$ simulates $H_B$; the at most $2k(n-1)$ role-$B$ commitment evaluations by honest players and the contract ($2(n-1)$ for one prize) are now queries to $\mathcal{S}$ and are added to $q$.  Extraction returns $\hat x$; set $\hat b$ to its secret if $\hat x=(\texttt{commit},\mathsf{ctx},B,\hat b)$ for the context of the marked duel, and $\bot$ otherwise.  Let $S_a$ contain $(\texttt{commit},\mathsf{ctx}',A,a)$ and $(\texttt{draw},\mathsf{ctx}',a,\cdot)$ for \emph{every} $\mathsf{ctx}'$; still $\max_x\Pr[x\in S_a]=2^{-\lambda}$.  Give $\mathcal{A}_1$ the table $r(\mathsf{ctx}')=H_{\mathrm{rest}}(\texttt{commit},\mathsf{ctx}',A,a)$ in place of $c_A$; $r$ is a uniform function independent of $(G,a)$, so $S_a$ is independent of $(G,r)$.  $\mathcal{A}_1$ runs the lottery up to the marked player's reveal and outputs $(\mathbf 1[D^A],\mathsf{ctx},\hat b)$; $\mathcal{A}_2$ outputs $1$ with probability $\mathbf 1[D^A]\,\mathbf 1[F]\,N/W$.  The three inequalities of the proof then give
\[
\E\big[\mathbf 1[D^A]\,N\,\mathbf 1[\mathsf{Win}]\big]\;\le\;\E\big[\mathbf 1[D^A]\,(w_B+N\mu_{N})\big]+W\varepsilon_{\mathrm{bad}},
\]
where $\mathsf{Win}$ is the event that the role-$B$ player wins the marked duel and $\varepsilon_{\mathrm{bad}}$ is given in the statement.  The pair $(\mathbf 1[D^A],\mathsf{ctx})$ is fixed when the marked duel is opened, before $a$, $r$, or $\mathcal{S}.\mathsf{E}$ is used; up to that point $\mathcal{S}$ simulates $H_B$ perfectly and the adversary's oracle is a uniformly random function in every game, so the expectation on the right is the same in all games.  Since the honest marked player never aborts, $N\,\mathbf 1[A\text{ wins}]-w_A=w_B-N\,\mathbf 1[\mathsf{Win}]$, so the role-$A$ part of the left side of Definition~\ref{def:eps-fair-duel} is at least $-\E[\mathbf 1[D^A]N\mu_N]-W\varepsilon_{\mathrm{bad}}$.  The same holds for role $B$ with the roles exchanged.  Adding the two parts gives the claim for every selection rule.
\end{proof}

\subsection{Proof of Theorem~\ref{thm:chain-duel}}
\label{app:proof-thm:chain-duel}
\begin{proof}
Assume that $A$ is honest, $B$ is corrupted, and $A$ opens $x_j$ in this duel; $j\le m$ by hypothesis, so $A$ has a link to open and does not abort.  Let $t^\ast$ be the time at which $B$'s current head $h_B$ was stored, at its registration or its previous opening.  This is before the duel is opened, so $A$ has not opened $x_j$ at $t^\ast$.  The values $x_0,\dots,x_m$ are those of a random function at the inputs $(\texttt{link},\mathsf{lotteryId},A,i,x_i)$, which are distinct because their indices are, so they are independent and uniform.  Consider four bad events.
\begin{itemize}
    \item $E_0$: two of $x_0,\dots,x_m$ coincide.  $\Pr[E_0]\le m^2/2^{\lambda}$.
    \item $E_1$: before $A$ opens $x_j$, the adversary queries an input that contains one of $x_j,\dots,x_m$.  Until then its information about these values consists of $x_{j-1},\dots,x_0$, oracle values at inputs it has not queried, so outside $E_0$ each of them is uniform given its view.  A query contains at most two of them, so $\Pr[E_1]\le 2mq/(2^{\lambda}-q)\le 4mq/2^{\lambda}$ for $q\le2^{\lambda-1}$.
    \item $E_2$: two distinct queries $L_B(j_B+1,\cdot)$ return the same value.  $\Pr[E_2]\le q^2/2^{\lambda+1}$.
    \item $E_3$: $B$ later opens a value $y$ whose query $L_B(j_B+1,y)$ was not made before $t^\ast$.  $\Pr[E_3]\le(q+1)/2^{\lambda}$.
\end{itemize}
Outside $E_2\cup E_3$, the only link $B$ can open is the unique preimage of $h_B$ among its queries before $t^\ast$, a function of the adversary's view at $t^\ast$.  Outside $E_0\cup E_1$ that view is independent of $x_j$, and the sampling input $(\texttt{draw},\mathsf{ctx},x_j,y_B)$ has not been queried before $A$ opens.  The rest is the proof of Theorem~\ref{thm:hash-duel}.

In the QROM, Game~1 is unchanged, with $H_B$ the restriction of $H$ to the link inputs of $B$ and $t=h_B$, a classical value output at $t^\ast$.  In Game~2, let $S$ consist of the link inputs $(\texttt{link},\mathsf{lotteryId},A,i,x_i)$ with $i\ge j$ and of the sampling inputs with $x_j$ in $A$'s position, and give the first stage $z_1=(x_0,\dots,x_{j-1})$ instead of $c_A$.  Conditioned on $x_j,\dots,x_m$, the value $x_{j-1}$ of $H_{\mathrm{rest}}$ at the link input of $x_j$, which lies in $S$, is uniform and independent of $G$, and $x_{j-2},\dots,x_0$ are computed from $x_{j-1}$ with $G$ at link inputs with indices below $j$, which lie outside $S$.  This conditional distribution of $(G,z_1)$ does not depend on $x_j,\dots,x_m$, so $S$ is independent of $(G,z_1)$, exactly and without excluding $E_0$.  Moreover $\max_x\Pr[x\in S]\le 2^{-\lambda}$: an input lies in $S$ only if the one link that its index selects, or $x_j$ for a sampling input, equals the value it contains, and each link is uniform.  Lemma~\ref{lem:o2h} then loses $2\sqrt{(q+1)\cdot 4q\cdot 2^{-\lambda}}\le 4\,(q+1)/2^{\lambda/2}$, and the rest of the proof of Theorem~\ref{thm:hash-duel-qrom} applies with $\ell_c=\lambda$.
\end{proof}

\subsection{Proof of Proposition~\ref{prop:chain-lift}}
\label{app:proof-prop:chain-lift}
\begin{proof}
Write $x^e_i$ for the links of honest entry $e$, and $w_{\mathrm{opp}}$ for the weight of the marked player's opponent.  By Lemma~\ref{lem:chain-supply}, an honest entry never aborts, so
\[
N\,\mathbf 1[\text{the marked player wins}]-w\;=\;w_{\mathrm{opp}}-N\,\mathbf 1[\text{the opponent wins}].
\]

\emph{(1)}  The link inputs $(\texttt{link},\mathsf{lotteryId},e,i,x^e_i)$ of the honest entries are distinct, because their entries or indices are, so all honest links are independent and uniform.  The lottery is therefore distributed as the following game $\mathsf{G}_1$: sample all honest links independently and uniformly, let $G$ be an independent random function, and answer an oracle call at the link input of an honest link $x^e_i$ with $x^e_{i-1}$ and every other call with $G$.  Game $\mathsf{G}_2$ is the same, except that the link input of $x^e_i$ is answered with $x^e_{i-1}$ only after $x^e_i$ has been opened, and with $G$ before.  In $\mathsf{G}_2$ a link is not used before it is opened, so we may sample it at that moment, independently of everything before.  The two games agree until the event $\mathsf{Bad}_1$ that a call is made at the link input of an honest link that is not yet opened.  A link call names one entry and one index, so $\Pr[\mathsf{Bad}_1]\le q_h/2^{\lambda}$, where $q_h$ counts the calls at link inputs of honest entries.  In $\mathsf{G}_2$ consider three more events.
\begin{itemize}
    \item $\mathsf{Bad}_2$: a call $(\texttt{draw},\mathsf{ctx},u,v)$ is made before the marked link is opened, where $\mathsf{ctx}$ is the context of the marked duel and the marked link is $u$ if the marked role is $A$ and $v$ if it is $B$.  Fix a call.  For an honest link $x^e_i$, the event that it is the marked link and is opened in the duel with this context after the call is decided before $x^e_i$ is sampled; for different links these events are disjoint.  So the call is of this form with probability at most $2^{-\lambda}$, although the context names no entry, and $\Pr[\mathsf{Bad}_2]\le q_d/2^{\lambda}$ for $q_d$ sampling calls.
    \item $E_2$: two distinct calls of the link function of one corrupted entry at one index return the same value.  $\Pr[E_2]\le q^2/2^{\lambda+1}$.
    \item $E_3$: a call $L_{e'}(i,y)$ for a corrupted entry $e'$, at an input not called before, returns the head stored for $e'$ at that moment while its index is $i-1$.  $\Pr[E_3]\le q_c/2^{\lambda}$ for $q_c$ calls at link inputs of corrupted entries.
\end{itemize}
Let the opponent in the marked duel be corrupted, and let its head have been stored at time $t^\ast$; the head does not change until the opponent opens.  Outside $E_2\cup E_3$ the only link it can open is the unique $y$ for which a call before $t^\ast$ returned the head, a function $\hat y$ of the view at $t^\ast$, also if the head was replaced.  If the opponent is honest, let $\hat y$ be its next link, which is independent of the marked link.  Outside $\mathsf{Bad}_2$ the sampling input of the marked duel has not been called when the marked link $x$ is opened, and $x$ is sampled at that moment, so $Y$ is uniform given the view at that time, $x$, and $\hat y$.  By Lemma~\ref{lem:appendix-modulo-cdf}, in $\mathsf{G}_2$,
\[
\E\big[\mathbf 1[D]\,N\,\mathbf 1[\text{the opponent wins}]\big]\;\le\;\E\big[\mathbf 1[D]\,(w_{\mathrm{opp}}+N\mu_N)\big]+W\,\big(\Pr[\mathsf{Bad}_2]+\Pr[E_2]+\Pr[E_3]\big).
\]
The quantity $\psi=\mathbf 1[D]\,(N\,\mathbf 1[\text{the opponent wins}]-w_{\mathrm{opp}}-N\mu_N)$ lies in $[-(1+\mu)W,\,W]$, and its value is the same in both games outside $\mathsf{Bad}_1$, so its expectation in $\mathsf{G}_1$ exceeds that in $\mathsf{G}_2$ by at most $(2+\mu)W\Pr[\mathsf{Bad}_1]$.  Since $q_h+q_d+q_c\le q$, the expectation of $\psi$ in the lottery is at most $W(3q/2^{\lambda}+q^2/2^{\lambda+1})$, which is the claim.

\emph{(2)}  Let $H_C$ be the restriction of $H$ to the link inputs of the corrupted entries, that is, to all link inputs whose identifier is not the address of an honest owner, a fixed domain because the honest addresses are fixed in advance, and $H_{\mathrm{rest}}$ the rest; the link inputs of honest entries and all sampling inputs belong to $H_{\mathrm{rest}}$.  Let $\psi_+=\mathbf 1[D]\,N\,\mathbf 1[\text{the opponent wins}]/W$ and $\psi_-=\mathbf 1[D]\,(w_{\mathrm{opp}}+N\mu_N)/W\in[0,1+\mu]$, and write $\E_0$ for the lottery.

\emph{Extraction, once.}  The whole lottery, with $H_{\mathrm{rest}}$ and the honest entries, is a two-stage adversary with oracle $H_C$.  Its first stage ends when the marked duel is opened and outputs as $t$ the head of the opponent at that moment if the opponent is corrupted; if the opponent is honest, or at the end if no duel is marked, it outputs a fixed string.  Its second stage runs the lottery to the end and outputs the link input $x$ of the opponent's opening.  The head cannot change while the duel is open, so an accepted opening has $H_C(x)=t$.  Game~1 replaces $H_C$ by $\mathcal{S}$ and computes $\hat x\leftarrow\mathcal{S}.\mathsf{E}(t)$ when $t$ is output.  If the opponent is corrupted, let $\hat y$ be the link in $\hat x$ if $\hat x$ is a link input of the opponent at its next index with a link of $\lambda$ bits, and $\bot$ otherwise; if it is honest, let $\hat y$ be its next link.  Let $F$ be the event that $\hat y\ne\bot$ and that the digest $H_{\mathrm{rest}}(\texttt{draw},\mathsf{ctx},\cdot,\cdot)$ of the marked link and $\hat y$, each in its role, makes the opponent win.  With $\delta=8\sqrt2\,(q+1)/2^{\lambda/2}$, Lemma~\ref{lem:extract-adaptive} gives
\[
\E_0[\psi_+]\;\le\;\E_1[\psi_+]+\delta,\qquad
\E_1[\psi_+]\;\le\;\E_1\big[\mathbf 1[D]\,\mathbf 1[F]\,N/W\big]+\delta+\frac{40e^2(q+2)^3+2}{2^{\lambda}} .
\]
The value of $\psi_-$ is fixed by the first stage.  Applying Lemma~\ref{lem:extract} to the adversary that stops after the first stage, with $q_2=0$, shows that the transcript of the first stage has the same distribution in the lottery and in Game~1 up to $8\sqrt2/2^{\lambda/2}$, so $\E_1[\psi_-]\le\E_0[\psi_-]+(1+\mu)\,8\sqrt2/2^{\lambda/2}$.  The three losses add up to at most $\varepsilon_{\mathrm{ext}}$.

\emph{Hiding, for all honest entries at once.}  We work in Game~1.  Let $S$ be the set of the link inputs $(\texttt{link},\mathsf{lotteryId},e,i,x^e_i)$ of all honest links, let $G$ equal $H_{\mathrm{rest}}$ outside $S$ and be an independent random function on $S$, and let $z$ consist of the chains of all honest entries.  The algorithm $\mathcal{A}$ receives $z$ and runs Game~1, with $\mathcal{S}$, the contract, and the honest entries, whose links it takes from $z$.  We call an honest link \emph{opened} from the moment it is posted, and a head from registration.  $\mathcal{A}$ answers an oracle call of the lottery at the link input of an opened honest link, including the call by which the contract checks that opening, with the link below it, which is the value of $H_{\mathrm{rest}}$ there, and passes every other call to its own oracle.  For a quantum call it does this in superposition: controlled on the input being one of the opened link inputs, which are classical and known, it exchanges the query registers with ancillas that hold a fixed input $x_0$ outside $S$ and outside the domain of $H_C$ and the uniform superposition $|\phi_+\rangle=2^{-\lambda/2}\sum_{y}|y\rangle$ of all outputs, makes its oracle query on the ancillas, applies $|x,y\rangle\mapsto|x,y\oplus v(x)\rangle$ itself to the exchanged registers, where $v(x)$ is the known link below $x$, and exchanges them back.  The query on the ancillas leaves them unchanged whatever the oracle, since $y\mapsto y\oplus H(x_0)$ only permutes the terms of $|\phi_+\rangle$.  So each call of the lottery costs exactly one oracle query of $\mathcal{A}$, whether or not its input is an opened link input, and the answers are those of Game~1.  At the end of the run, if a duel is marked and $\hat y\ne\bot$, $\mathcal{A}$ makes one more query, at the sampling input of the marked link $x$ and $\hat y$, and outputs $1$ with probability $\mathbf 1[D]\,\mathbf 1[F]\,N/W$; otherwise it outputs $0$.  So $\mathcal{A}$ makes at most $q+1$ queries, and the last one is at a sampling input.  With oracle $H_{\mathrm{rest}}$ this is Game~1.

Consider the run $\mathcal{A}^{G}(z)$.  The honest links are independent and uniform, and $G$ is a uniform function independent of them, since the chains determine $H_{\mathrm{rest}}$ only on $S$.  Before its last query the run uses a link only from the moment it is opened, because the honest entries and the selection rule act on the public history and on the links that have been posted, and on nothing else.  So at every time the links not yet opened are uniform and independent of $G$ and of the state of the run.  A query that $\mathcal{A}$ passes on is never at the link input of an opened link, so its measured input $T$ lies in $S$ only if it is the link input of a link that is not yet opened, which has probability at most $2^{-\lambda}$, because a link input names its entry and index.  The last query is at a sampling input, which is not in $S$, so the input of a uniformly random one of the $q+1$ queries lies in $S$ with probability at most $\tfrac{q}{q+1}\,2^{-\lambda}$.  Lemma~\ref{lem:o2h} with $q+1$ queries gives $P_{\mathrm{find}}\le4q/2^{\lambda}$ and a loss of at most $2\sqrt{(q+2)\cdot4q/2^{\lambda}}\le\eta_0$, because $q(q+2)\le(q+1)^2$.  In the same run, when $x$ is about to be opened it is uniform and independent of $G$, of the mark, of the context, and of $\hat y$.  Sampling inputs lie outside $S$, so the digest is a value of $G$, and given $G$ the opponent wins with probability equal to the fraction of the $2^{\lambda}$ values $u$ for which the digest of $u$ in the marked position and $\hat y$ in the other, under this context, makes it win.  For a fixed context, a fixed $\hat y$, and a fixed position, this fraction is the mean of $2^{\lambda}$ independent indicators, each of expectation at most $w_{\mathrm{opp}}/N+\mu_N$ by Lemma~\ref{lem:appendix-modulo-cdf}, so by Hoeffding's inequality~\cite{hoeffding1963} it exceeds this expectation by $\theta/2^{\lambda/2}$ with probability at most $e^{-2\theta^2}\le2^{-(\kappa+2\lambda+1)}$.  Contexts are encoded in exactly $\kappa$ bits and $\hat y\in\{0,1\}^{\lambda}$, so there are at most $2^{\kappa+\lambda+1}$ such triples, so with probability at least $1-2^{-\lambda}$ over $G$ no fraction does.  Hence $\mathcal{A}^{G}(z)$ outputs $1$ with probability at most the expectation of $\psi_-$ in that run plus $\theta/2^{\lambda/2}+2^{-\lambda}$.  This expectation is not the one in Game~1, because the heads in $z$ are used from registration on and are values of $H_{\mathrm{rest}}$ on $S$, not of $G$.  We apply Lemma~\ref{lem:o2h} a second time, to $\mathcal{A}$ with the final output $1$ with probability $\psi_-/(1+\mu)$, which loses $(1+\mu)\eta_0$.  Hence
\[
\E_1\big[\mathbf 1[D]\,\mathbf 1[F]\,N/W\big]\;\le\;\E_1[\psi_-]+(2+\mu)\,\eta_0+\frac{\theta}{2^{\lambda/2}}+\frac{1}{2^{\lambda}} .
\]
Combining with the extraction step, $\E_0[\psi_+]\le\E_0[\psi_-]+\varepsilon_{\mathrm{ext}}+(2+\mu)\eta_0+\theta/2^{\lambda/2}+2^{-\lambda}$, and $\E_0[\psi_+-\psi_-]\,W=-\E_0[\mathbf 1[D](N\,\mathbf 1[\text{the marked player wins}]-w)]-\E_0[\mathbf 1[D]N\mu_N]$.
\end{proof}

\subsection{Proof of Proposition~\ref{prop:tyche-shuffle}}
\label{app:proof-prop:tyche-shuffle}
\begin{proof}
A lottery that uses the value of an honest player has the right distribution, whatever the other values are.  From any state, an honest continuation ranks the remaining players uniformly over the free positions~\cite[Thm.~4]{tyche}, whatever their order.

(1) The deviator's only decisions are to withhold a value, after it has seen the honest values of the round. Withholding gives it the worst free position, or, after an earlier move in the round, the worst position left after the moved player. Fix a set $S$ that contains the deviator. If the revealed values would move a member of $S$, withholding moves a member of $S$ as well, and the positions of $S$ have the same distribution, because the honest continuation depends neither on which member remains nor on the order; otherwise the coupling in the proof of~(3) makes the positions of $S$ pointwise worse. So condition~1 of Theorem~\ref{thm:one-shot} holds, and the honest execution realizes $\mathcal{F}$.

(2) In an honest execution each player takes the first place with probability $1/3$~\cite[Thm.~4]{tyche}, so the coalition takes it with probability $2/3$.  Let $a,b$ be the coalition, $h$ the honest player, and $\ell$ the player whom the first lottery may move.  If $\ell=h$, the coalition fixes the outcome to move $h$ and takes the first place with probability~$1$.  Otherwise $\ell\in\{a,b\}$, and the coalition fixes the outcome to move no one.  The second lottery then moves $h$ with probability $1/2$ if it uses $h$'s value, and the coalition can make it move $h$ if it does not; once $h$ is last, the final round is between $a$ and $b$.  Otherwise a coalition member is last, and the final round is a lottery that uses $h$'s value, which $h$ wins with probability $1/2$.  So $h$ takes the first place with probability at most $1/4$.

(3) Every lottery of a round with an honest player now has the right distribution, so the coalition's only decisions are to withhold values; a round without honest players does not change the coalition's set of positions.  Fix a round with $m$ remaining players and $s$ coalition members.  If the revealed values move a coalition member, withholding moves a coalition member too, and the coalition's positions have the same distribution, because the honest continuation depends neither on which member remains nor on the order.  If they move an honest player, the coalition's positions in the honest continuation are a uniform $s$-subset $A$ of $\{1,\dots,m-1\}$, while withholding gives $\{m\}$ together with a uniform $(s-1)$-subset of $\{1,\dots,m-1\}$; removing a uniform element of $A$ and adding $m$ couples the two so that the second is pointwise worse.  A value withheld after an earlier move in the round is handled in the same way, with $m-1$ in place of $m$. If several members withhold, they take the worst free positions, and applying the coupling once for each of them shows that this is pointwise worse than withholding none. Theorem~\ref{thm:one-shot}(1) applies.
\end{proof}

\subsection{Proof of Proposition~\ref{prop:trading}}
\label{app:proof-prop:trading}
\begin{proof}
(1) $t\,(R+dR/T)/(T+d)=tR/T$.  (2), (3) Fix an honest entry $i$ with $t$ tickets at the start of round $r$, when $T$, $R$, and the prize $p$ are fixed.  If it wins the round, it receives $p$ and its holding is worth $(t-1)(R-p)/(T-1)$; otherwise it is worth $t(R-p)/(T-1)$.  The difference $\Gamma=p-(R-p)/(T-1)$, and $\Gamma=p$ if $T=1$, when no later prize is left, is fixed before the round starts, and $0\le \Gamma\le p$, because the later prizes are each at most $p$ and there are at most $T-1$ of them.  With $Z=\mathbf 1[\text{$i$ wins round $r$}]$, the prize plus the new value equals $tR/T+(Z-t/T)\,\Gamma$.  Trades of $i$ change its cash and its value by opposite amounts, and by~(1) trades of others leave its value unchanged.  Since the value is $0$ after the last round, the net payout of $i$ is $\sum_r(Z_r-t_r/T_r)\,\Gamma_r$.  With ideal duels, $\Pr[Z_r=1]\ge t_r/T_r$ given the history, with equality if no duel is forfeited, which gives~(2).  For~(3), $\Gamma_r(Z_r-t_r/T_r)=(\Gamma_r/T_r)(X-t_r)$, where $X\in\{0,T_r\}$ is the final aggregate weight of $i$'s branch in round $r$, and $\Gamma_r/T_r\le p_r/T_r\le R_r/T_r\le\pi$.  Writing $\Gamma_r/T_r=\int_0^{\pi}\mathbf 1[\Gamma_r/T_r>u]\,du$ and marking the $j$-th duel of $i$ in round $r$ when $\Gamma_r/T_r>u$, as in Step~3 of Theorem~\ref{thm:sequential}, bounds $\E[\mathbf 1[\Gamma_r/T_r>u]\,(X-t_r)]$ below by $-(n-1)\varepsilon W$ for each $u$; integrating over $u\in[0,\pi]$ gives $\E[\Gamma_r(Z_r-t_r/T_r)]\ge-(n-1)\varepsilon W\pi$ for each of the $k$ rounds.  The contract rounds each purchase up and each sale down, to whole units, so an entry's net payout is lower than the exact one by at most one unit for each of its trades.
\end{proof}

\section{Hash Sampling and Modulo Bias}
\label{app:hash-sampling}

A duel reduces its digest $Y$, an integer that is uniform on $\{0,\dots,M-1\}$ under the random-oracle idealization, to $R=Y\bmod N$ with $N=w_A+w_B$, and $A$ wins if $R<w_A$.  The sampling input binds the digest to the lottery identifier, the duel identifier, and both weights, and the roles enter through the order of the two revealed secrets, so a value revealed in one duel cannot be reused as randomness in another.  The distribution of $R$ is exactly uniform only if $N$ divides $M$; the following two lemmas bound the deviation, first for a single residue and then for the events that decide a duel.

\begin{lemma}[Pointwise modulo-bias bound]
\label{lem:appendix-modulo-pointwise}
Let $U$ be uniform over $\{0,1,\dots,M-1\}$ and let $N \le M$.  Then for every residue $k \in \{0,1,\dots,N-1\}$,
\[
\left|
\Pr[U \bmod N = k] - \frac{1}{N}
\right|
\le
\frac{1}{\lfloor M/N \rfloor}.
\]
\end{lemma}

\begin{proof}
Write $M = qN + r$ with $q=\lfloor M/N\rfloor$ and $0 \le r < N$.  When the integers $\{0,1,\dots,M-1\}$ are reduced modulo $N$, the first $r$ residues occur $q+1$ times and the remaining $N-r$ residues occur $q$ times, so $\Pr[U \bmod N = k]$ is $(q+1)/M$ if $k<r$ and $q/M$ otherwise.  Comparing either value with $1/N$ gives an error bounded by $1/q$.
\end{proof}

A duel is decided by a cumulative event, $R<w_A$, which needs a cumulative rather than a pointwise bound.

\begin{lemma}[Cumulative modulo-bias bound]
\label{lem:appendix-modulo-cdf}
Let $U$ be uniform over $\{0,1,\dots,M-1\}$ and let $N \le M$.  Then for every $k \in \{0,1,\dots,N-1\}$,
\[
\left|
\Pr[U \bmod N \le k] - \frac{k+1}{N}
\right|
\le
\frac{1}{\lfloor M/N \rfloor}.
\]
\end{lemma}

\begin{proof}
Again write $M = qN + r$ with $q=\lfloor M/N\rfloor$ and $0 \le r < N$.  As above, the first $r$ residues occur $q+1$ times and the remaining residues occur $q$ times.  Summing over the residues $0,1,\dots,k$ gives $\Pr[U \bmod N \le k]=\bigl(q(k+1) + \min(k+1,r)\bigr)/(qN+r)$, and hence
\[
\Pr[U \bmod N \le k]-\frac{k+1}{N}\;=\;\frac{N\min(k+1,r)-r(k+1)}{NM}\;\in\;\Big[0,\ \frac{r(N-r)}{NM}\Big]\;\subseteq\;\Big[0,\ \frac{N}{4M}\Big],
\]
so the bias is one-sided, in favor of the residues below $w_A$ (role $A$), and at most $N/(4M)\le 1/(4q)$.  In particular, it is bounded by $1/q$.
\end{proof}

For the weighted duel, the relevant event is $R<w_A$; applying Lemma~\ref{lem:appendix-modulo-cdf} with $k=w_A-1$ bounds its deviation from the ideal probability $w_A/N$ by the same quantity.

\begin{corollary}[Practical modulo-bias bound]
\label{cor:appendix-practical-bias}
Let $M=2^{256}$ and let $N=w_A+w_B<2^{64}$.  Then the cumulative bias in the duel decision satisfies $\mu\le 1/\lfloor 2^{256}/N \rfloor<2^{-192}$.
\end{corollary}

\begin{proof}
If $N \le 2^{64}-1$, then $2^{256}/N \ge 2^{256}/(2^{64}-1) > 2^{192}+2^{128}$, so $\lfloor 2^{256}/N \rfloor > 2^{192}$.
\end{proof}

\paragraph{Why not rejection sampling.}  Accepting only the digests below $\lfloor M/N\rfloor N$ and retrying otherwise would give an exactly uniform sample.  We do not adopt it: it introduces retry logic, additional latency, and potentially additional on-chain interaction, while modulo reduction resolves a duel in a single pass with a bias far below standard security levels such as $2^{-128}$.

\section{Formal Weighted Duel Primitive}
\label{app:weighted-duel}

\subsection{Ideal Weighted Duel}
\label{app:ideal-weighted-duel}

The ideal weighted duel abstracts away cryptographic realization and timeout details.  It simply specifies the target input-output behavior that each local tournament edge should satisfy.

\begin{definition}[Ideal weighted duel]
\label{def:ideal-weighted-duel}
Let $A$ and $B$ be two players with positive integer weights $w_A,w_B \in \mathbb{N}_{>0}$.  The ideal weighted duel is the random experiment
\[
\mathsf{WD}^{\star}(A,B;w_A,w_B)
\]
that outputs either $A$ or $B$ such that
\[
\Pr[\mathsf{WD}^{\star}(A,B;w_A,w_B)=A] = \frac{w_A}{w_A+w_B},
\]
and
\[
\Pr[\mathsf{WD}^{\star}(A,B;w_A,w_B)=B] = \frac{w_B}{w_A+w_B}.
\]
\end{definition}

This idealized object is the exact local rule required by the tournament proof in the main body.  The only question is how to realize it concretely on-chain.

\section{A VRF-Based Instance}
\label{app:vrf-extension}

This appendix shows that a VRF-based duel is a second instance of Definition~\ref{def:eps-fair-duel}, so that the interface is not tied to commit--reveal.  It takes two messages per duel, as the chained hash duel of Section~\ref{sec:chain} does, and a single public value certifies the outcome.  It is less practical than the hash duels.  Every duel needs an on-chain elliptic-curve proof verification instead of a few hash evaluations; every player needs a long-term key that the contract must validate and that serves all its duels; and its security rests on elliptic-curve assumptions, so it is not post-quantum.  It should not be confused with the native beacons of Section~\ref{sec:existing-solutions} and Appendix~\ref{app:related}, which are threshold VRFs evaluated by the validators: here each VRF key belongs to one of the two players, so, as in the hash duels, no committee is trusted.

A verifiable random function $\mathsf{VRF}=(\mathsf{KeyGen},\mathsf{Prove},\mathsf{Verify})$ maps a secret key $sk$ and an input $x$ to an output $y$ and a proof $\pi$ that anyone can check against the public key $pk$~\cite{micali1999vrf}.  We use \emph{full uniqueness}: for each $(pk,x)$ at most one output has a valid proof.  We also use \emph{pseudorandomness}: to anyone without $sk$, the output on a new input is indistinguishable from uniform, even after seeing outputs on other inputs.

\begin{protocol}[VRF-based weighted duel $\mathsf{WD}_{\mathsf{VRF}}$]
\label{prot:appendix-vrf-weighted-duel}
Player $A$ registers a key pair $(pk_A,sk_A)$ before the duel is opened.  Let $N=w_A+w_B$.
\begin{enumerate}
    \item \textbf{Challenge.} $B$ posts a challenge $x$.  If it does not do so before the deadline, $A$ wins.
    \item \textbf{Response.} $A$ posts $(y,\pi)\leftarrow\mathsf{Prove}(sk_A,\alpha)$ for the VRF input $\alpha=(\mathsf{lotteryId},\mathsf{duelId},x)$, which the contract encodes as $\mathrm{SHA\text{-}256}(\texttt{tag}\,\|\,\mathsf{lotteryId}\,\|\,\mathsf{duelId}\,\|\,x)$.  If it does not post a valid proof before the deadline, $B$ wins.
    \item \textbf{Sample.} Let $Y$ be the first 256 bits of $y$ and $R=Y\bmod N$.  $A$ wins if $R<w_A$, and $B$ wins otherwise.
\end{enumerate}
\end{protocol}

Because $\mathsf{duelId}$ is unique, $\alpha$ is new in every duel, so a corrupted $B$ cannot reuse a challenge whose output is already public.  Each step has a deadline, so a duel with at least one honest player ends after at most two timeouts.  Let $\mu=1/\lfloor 2^{256}/N\rfloor$ be the modulo bias of Lemma~\ref{lem:appendix-modulo-cdf}.

\begin{theorem}[Fairness of the VRF-based duel]
\label{thm:appendix-implementation-duel-fairness}
Assume that the VRF has full uniqueness, that verification rejects invalid public keys (in particular the identity element), and that the output is a hash of the unique proof point, modeled as a random oracle, as in ECVRF~\cite{rfc9381}.  Assume that an honest challenger samples $x$ uniformly from $\{0,1\}^{\lambda}$, and let the adversary make at most $q$ oracle queries.  Then for each honest player $X\in\{A,B\}$,
\[
\Pr[\mathsf{WD}_{\mathsf{VRF}}=X]\;\ge\;\frac{w_X}{w_A+w_B}-\mu-\varepsilon_X,
\]
where $\varepsilon_B\le q/2^{\lambda}+q/|\mathbb{G}|+\varepsilon_{\mathsf{uniq}}$ for the VRF group $\mathbb{G}$, and $\varepsilon_A=\varepsilon_{\mathsf{VRF}}$ is the advantage against \emph{full} pseudorandomness~\cite{rfc9381}, where the adversary chooses the target input after seeing $A$'s outputs and proofs in earlier duels.  For ECVRF, pseudorandomness reduces to DDH in $\mathbb{G}$ in the random-oracle model~\cite{papadopoulos2017nsec5}; the reduction for full pseudorandomness loses a factor of about $Q$, the number of proofs $A$ has published under its key~\cite[Sec.~7.3]{rfc9381}.
\end{theorem}

\begin{proof}
\emph{$B$ honest, $A$ corrupted.}  $A$ fixed $pk_A$ at registration, and the duel weights are fixed when the duel is opened, both before $x$ is posted.  Since $x$ is uniform, $A$ queried the hash-to-curve oracle at the VRF input before $x$ appeared with probability at most $q/2^{\lambda}$.  By full uniqueness and key validation, $(pk_A,\alpha)$ determines a single valid output, namely the random-oracle hash of a group element that depends on a fresh oracle value; the adversary queried that hash at this element in advance with probability at most $q/|\mathbb{G}|$.  Apart from these events, the output is therefore uniform and independent of $A$'s view at the time $pk_A$ and the weights were fixed.  $A$ learns the output before $B$, but it can only post it or abort, and aborting makes $B$ win.  Lemma~\ref{lem:appendix-modulo-cdf} bounds the remaining modulo bias.

\emph{$A$ honest, $B$ corrupted.}  $B$ chooses $x$, possibly depending on $A$'s outputs in earlier duels under the same key.  Since $\alpha$ contains the unique $\mathsf{duelId}$, it is a new input.  By full pseudorandomness, replacing $A$'s output on it with a uniform string changes $B$'s winning probability by at most $\varepsilon_{\mathsf{VRF}}$, and Lemma~\ref{lem:appendix-modulo-cdf} bounds the uniform case.
\end{proof}

\begin{remark}
Key validation is essential.  If verification accepted the identity element as a public key ($sk_A=0$), the output would be the same for every input.  $A$ would know it in advance and could, for instance, adjust its weight with a top-up before the duel is opened so that it wins.  Our contract relies on Sui's ECVRF verification for this check: \texttt{register\_participant} stores the key unchecked, and \texttt{submit\_proof} verifies with \texttt{ecvrf\_verify}, which rejects the identity key; Ristretto255 has prime order.  A port to another chain must check the same property.
\end{remark}

By Theorem~\ref{thm:appendix-implementation-duel-fairness}, $\mathsf{WD}_{\mathsf{VRF}}$ is $\varepsilon$-fair in the sense of Definition~\ref{def:eps-fair-duel}, with $\varepsilon=\mu+(n-|C|)\,\varepsilon_A+\varepsilon_B$: as for $\mathsf{WD}_H$, split the selection rule by the marked role; the role-$B$ part loses at most $W\varepsilon_B$, and the role-$A$ part is reduced to pseudorandomness under the key of one honest player, guessed in advance, which loses the factor $n-|C|$ (no guess is needed for the rule of Theorem~\ref{thm:main-fairness}, where $\varepsilon=\mu+\varepsilon_A+\varepsilon_B$).  Here $\mu<2^{-192}$ for $N<2^{64}$ (Corollary~\ref{cor:appendix-practical-bias}).  Theorem~\ref{thm:main-fairness} and Corollary~\ref{cor:coalition} therefore apply to it unchanged.

\section{Robustness and Practical Variants}
\label{app:additional-robustness}
\label{app:practical-variants}
\label{app:security-catalogue}

\paragraph{Mutual abort.}
\label{app:mutual-abort}
If neither player meets a deadline, the contract advances branch $A$.  Removing both branches or refunding them would also be compatible with Theorem~\ref{thm:main-fairness}: only corrupted players miss deadlines, so any of these policies only moves weight among corrupted players, and the proof of Theorem~\ref{thm:main-fairness} is unaffected, since it only uses the duels of honest players.  We advance $A$ because this never removes weight from the tournament and never leaves the escrow locked.

\paragraph{Ordering and censorship.}
\label{rem:appendix-censorship}
Once both openings are posted, the winner is determined by the openings, the digest, and the weights, so transaction ordering cannot change it.  Whoever can delay a transaction past a deadline can, however, turn a normal duel into a forfeit.  This is why the model assumes inclusion within $\Delta$ and the contract enforces a minimum timeout.  An adversary that censors an honest player for longer than a timeout is outside the model.

\paragraph{Grinding and replay.}
Each player commits before seeing the other's opening, so neither can search over outcomes.  The duel identifier and both weights enter every hash input, so a commitment or opening from one duel is not valid in another.

\paragraph{Expected number of duels.}
\label{app:expected-rounds}
For a fixed bracket and ideal duels, let $S_0\subset S_1\subset\dots\subset S_h$ be the subtrees on the path from $P_i$'s leaf to the root.  $P_i$ plays the duel above $S_t$ exactly when it wins $S_t$, which by Theorem~\ref{thm:main-fairness} applied to $S_t$ happens with probability $w_i/W(S_t)$.  Hence
\[
\E[d_i]=\sum_{t=0}^{h-1}\frac{w_i}{W(S_t)},
\]
which equals $2-2^{1-k}<2$ in a perfect equal-weight bracket of $n=2^k$ players.  By Remark~\ref{rem:refined-loss}, the modulo-bias part of the loss scales with $\E[d_i]$, so for a typical player it is far below $(n-1)\mu$.

\paragraph{Safe mutations and early exit.}
\label{app:dynamic-join-formal}
\label{app:stake-topup-formal}
Joins, top-ups, and exits may change only frontier branches.  Changing the weights of an open duel would change its probability split after the commitments are fixed, and replacing a branch representative without the duel that produced it would break the weight accounting.  With these restrictions, Theorem~\ref{thm:main-fairness} covers joins, top-ups, and exits, with $c_i$ the stake that $P_i$ actually contributes.  Planned top-ups do not count: an eliminated player cannot top up, so a player that plans a large top-up after its first duel may contribute only its initial stake.  An early exit is a stopping time for the process in the proof of Theorem~\ref{thm:main-fairness}.  The exiting player receives the current aggregate weight of its branch, which for ideal duels equals its expected payout from the staked funds if it stayed; what it gives up is its chance at the seed prize.  Because the adversary may decide adaptively whether and how much to join, the final total stake $W_T$ is a random variable, and Theorem~\ref{thm:main-fairness} is stated against a bound $W\ge W_T$ fixed in advance.  The weaker target $\E[w_i/W_T]$ is not achievable: if $P_i$ and a corrupted player start with stake $1$ each, and the adversary joins with stake $M$ only after $P_i$ wins the first duel, then $P_i$ wins with probability $1/(M+2)$, whereas $\E[w_i/W_T]>1/4$.  This matches the bound of Theorem~\ref{thm:main-fairness} with $W=M+2$.  Our contract therefore fixes $W$ as a cap at creation and refuses late joins and top-ups after a deadline (Section~\ref{sec:practical-implementation}).

\section{Implementation on Sui}
\label{sec:practical-implementation}

We implemented both instances in one Sui Move module, \texttt{fair\_lottery::paper\_lottery}\repocite{}.  A lottery fixes its duel instance at creation (\texttt{create\_hash\_lottery}, or \texttt{create\_lottery} for the VRF instance); the tournament logic is shared.

\paragraph{Objects.}  \texttt{Lottery} holds the phase, the two timeouts, the escrow, and the number of remaining branches.  \texttt{Participant} records the current aggregate weight of a player's branch.  \texttt{FrontierTicket} marks a branch as eligible for pairing: opening a duel consumes and deletes the tickets of both branches, and resolving it issues a new ticket to the winner with the aggregate weight, unless the winner is paired again in the same transaction.  \texttt{HashDuel} stores the two branches, their weights frozen at opening, the deadlines, the commitments and openings, and the winner.  All four are shared objects.  The contract never stores the bracket, only the remaining branches, which is the adaptive schedule allowed by Theorem~\ref{thm:main-fairness}.

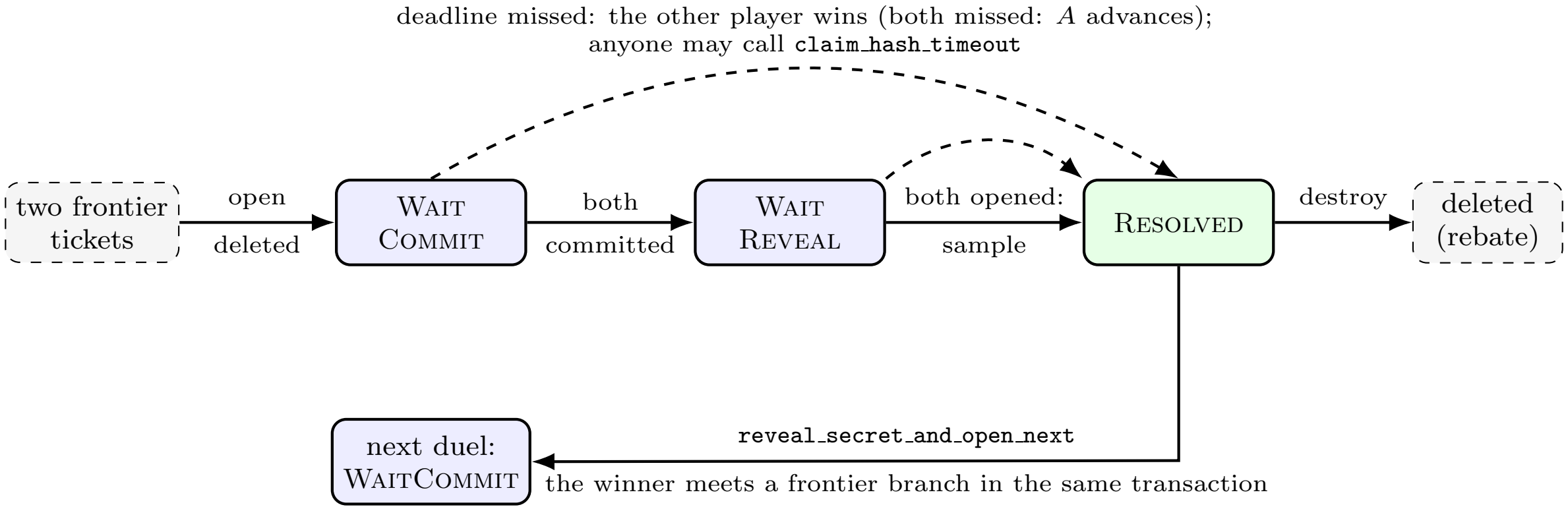
\begin{figure}[t]
\centering
\begin{tikzpicture}[
    >=Latex, font=\footnotesize,
    st/.style={draw, rounded corners, thick, minimum width=1.9cm, minimum height=0.85cm, align=center, fill=blue!7, inner sep=3pt},
    fin/.style={st, fill=green!10},
    gone/.style={draw, dashed, rounded corners, minimum width=1.5cm, minimum height=0.8cm, align=center, fill=gray!8, inner sep=3pt},
    lab/.style={font=\scriptsize, align=center}
]
\node[gone] (tix) at (0,0) {two frontier\\tickets};
\node[st] (wc) at (3.4,0) {\textsc{Wait}\\\textsc{Commit}};
\node[st] (wr) at (7.0,0) {\textsc{Wait}\\\textsc{Reveal}};
\node[fin] (res) at (10.9,0) {\textsc{Resolved}};
\node[gone] (del) at (14.0,0) {deleted\\(rebate)};
\node[st] (next) at (3.4,-2.4) {next duel:\\\textsc{WaitCommit}};
\draw[->, thick] (tix) -- node[lab, above]{open} node[lab, below]{deleted} (wc);
\draw[->, thick] (wc) -- node[lab, above]{both} node[lab, below]{committed} (wr);
\draw[->, thick] (wr) -- node[lab, above]{both opened:} node[lab, below]{sample} (res);
\draw[->, thick] (res) -- node[lab, above]{destroy} (del);
\draw[->, thick, dashed] (wc.north) to[out=30, in=150] node[lab, above]{deadline missed: the other player wins (both missed: $A$ advances);\\anyone may call \texttt{claim\_hash\_timeout}} (res.north);
\draw[->, thick, dashed] (wr.north east) to[out=40, in=140] (res.north west);
\draw[->, thick] (res.south) -- ++(0,-1.95) -- node[lab, above, pos=0.42]{\texttt{reveal\_secret\_and\_open\_next}} node[lab, below, pos=0.42]{the winner meets a frontier branch in the same transaction} (next.east);
\end{tikzpicture}
\caption{States of a \texttt{HashDuel} object in the contract.  Solid arrows are the path of an honest execution and dashed arrows the timeout paths.  Consumed tickets are deleted, and resolved duels can be deleted with \texttt{destroy\_hash\_duel}; both return their storage deposit to the sender.}
\label{fig:hash-duel-states}
\end{figure}

\paragraph{Lifecycle of a hash duel.}
\begin{enumerate}
    \item \texttt{open\_hash\_duel} consumes and deletes the \texttt{FrontierTicket} objects of two frontier branches and creates a \texttt{HashDuel}.  Anyone may call it.
    \item \texttt{submit\_commitment} stores the 512-bit commitment ($\ell_c=512$)
    \[
    c=\mathrm{SHA3\text{-}256}(\texttt{commit}_0\,\|\,m)\,\|\,\mathrm{SHA3\text{-}256}(\texttt{commit}_1\,\|\,m),\qquad m=\mathsf{ctx}\,\|\,\rho\,\|\,s,
    \]
    where $\rho$ is the caller's role.  Here $\mathsf{ctx}$ is the 80-byte concatenation of the lottery identifier, the duel identifier, and both weights, and $s$ is a 64-byte secret ($\lambda=512$).  Once both commitments are stored, the reveal window opens.
    \item \texttt{reveal\_secret} checks an opening against the caller's commitment.  When both openings are known, the contract computes $Y=\mathrm{SHA3\text{-}256}(\texttt{draw}\,\|\,\mathsf{ctx}\,\|\,s_A\,\|\,s_B)$, reduces the full 256-bit value modulo $w_A+w_B$, advances the winner, and emits the full transcript as an event.  The same transaction can then delete the duel with \texttt{destroy\_hash\_duel}.  Alternatively, \texttt{reveal\_secret\_and\_open\_next} performs the resolving opening and immediately pairs the winner with a frontier branch in a new duel, without issuing an intermediate ticket.
    \item \texttt{claim\_hash\_timeout} resolves an expired duel in favor of the side that met the deadline.  Anyone may call it.
\end{enumerate}
Finally, \texttt{claim\_prize} pays the escrow to the final winner.  Figure~\ref{fig:hash-duel-states} summarizes the states of a duel.

\paragraph{Contract operations.}  Table~\ref{tab:entry-points} maps the operations of Section~\ref{sec:contract} to entry points.  Every timeout is at least 60 seconds, well above Sui's inclusion latency.  The default constructors disable late joins and top-ups and set the cap to $2^{63}$ MIST.  \texttt{request\_exit} marks a branch so that it is not paired again, not even by \texttt{reveal\_secret\_and\_open\_next}.

\begin{table}[t]
\centering
\small
\begin{tabular}{@{}>{\raggedright\arraybackslash}p{5cm}>{\raggedright\arraybackslash}p{9.5cm}@{}}
\toprule
Operation (Section~\ref{sec:contract}) & Entry point \\
\midrule
register; start; withdraw a registration & \texttt{register\_participant}; \texttt{close\_registration\_after\_deadline}; \texttt{withdraw\_registration} \\
open a duel & \texttt{open\_hash\_duel} \\
commit; reveal; claim a timeout & \texttt{submit\_commitment}; \texttt{reveal\_secret}; \texttt{claim\_hash\_timeout} \\
join late; top up & \texttt{late\_join}; \texttt{top\_up\_stake} \\
request an exit; execute it & \texttt{request\_exit}; \texttt{prune\_subtree\_exit} \\
finalize; claim the prize & \texttt{finalize\_lottery}; \texttt{claim\_prize} \\
\bottomrule
\end{tabular}
\caption{Entry points of the Sui implementation for the contract operations.  The creator may also start the tournament before the deadline with \texttt{close\_registration}.}
\label{tab:entry-points}
\end{table}

\paragraph{Variants.}  The entry points \texttt{late\_join}, \texttt{top\_up\_stake}, and \texttt{prune\_subtree\_exit} let a player join an active lottery, add stake to a frontier branch, or exit with the current aggregate weight of its branch.  All three act only on frontier branches, and joins and top-ups are accepted only before the deadline and within the cap.  Theorem~\ref{thm:main-fairness} covers joins, top-ups, and exits directly, with $W$ the cap.  An early exit pays out the branch's current aggregate weight, which is its expected share of the staked funds, so the only thing a player gives up by exiting is its chance at the seed prize (Appendix~\ref{app:practical-variants}).  Two players with equal stakes can still take very different paths through the bracket; this affects how long they stay in the tournament, not their probability of winning.

\paragraph{Testing.}  The single-winner module has 42 hand-written unit tests.  Twenty-one cover the hash instance and the timeout rules.  They check that the winner agrees with an independent re-derivation of the sampling rule, that commitments are accepted in either order, that openings are rejected before both commitments are stored, and that wrong or copied openings are rejected.  They also check that a missing commitment or opening leads to a forfeit, that a third party can resolve an expired duel, that a mutual abort advances branch $A$, and that timeouts below the minimum are refused.  Among them, further tests check that consumed tickets and resolved duels are deleted, that an unresolved duel cannot be deleted, and that the combined opening runs a three-player bracket, and one test pins the commitment and sampling encoding to test vectors computed by the TypeScript client.  Fourteen tests cover the stake cap, the join and registration deadlines, refunds, exit requests, and the escrow balance after a top-up, an exit, and the final claim.  Seven cover the VRF instance.  On Sui testnet, six end-to-end scenarios run the hash instance: a two-player lottery in an honest execution, a three-player bracket whose final is opened in the transaction that resolves the semifinal, a missing commitment, a missing opening, a mutual abort, and a lottery with a late join, a top-up up to the cap, a refused top-up beyond it, and an exit that a third party executes after the player requested it.  Nine further scenarios run the VRF instance, including an invalid proof, both timeouts, and four-player brackets.  In every scenario the on-chain winner matched the client's re-derivation, and expired duels were resolved by a third party.

\paragraph{Multiple winners.}  A second module, \texttt{multi\_lottery}, implements the sequential lottery of Section~\ref{sec:sequential}, with trading between rounds (Section~\ref{sec:trading}) and either duel, fixed at creation: fresh commitments ($\mathsf{WD}_H$) or hash chains ($\mathsf{WD}_H^{\mathrm{chain}}$).  A lottery fixes a ticket price, the prizes as shares in basis points, whether trading is enabled, and, if it is, a trading window of at least 60 seconds; the constructor rejects shares that are not positive, not non-increasing, or do not sum to the whole.  Every stake is a whole number of tickets.  The contract keeps, for each entry, its ticket counter, its aggregate weight in the current round, and in chain mode its head and link index, so no \texttt{FrontierTicket} objects are needed.  Anyone may pair two frontier branches of the current round once its trading window has passed.  When one branch is left, its entry is assigned the round's prize, which it can claim at once, and loses one ticket, and the next round reloads the counters as weights; a round in which only one entry holds tickets is awarded without a duel.  Prize $r$ is $\lceil R\,b_r/(b_r+\dots+b_k)\rceil$ and the last prize takes what is left, so the amounts stay non-increasing between trades.  Before the first duel of a round, \texttt{top\_up}, \texttt{join}, and \texttt{sell\_tickets} trade $n$ tickets for $\lceil nR/T\rceil$ and $\lfloor nR/T\rfloor$, and \texttt{set\_chain\_head} replaces the head of an entry that is not in a duel.  Commitments and openings name their role, because one address may own several entries, and the link function includes the owner.  The duel context of this module also contains the round, as an 8-byte field after the duel identifier, so $\mathsf{ctx}$ has 88 bytes; the extra field only binds every hash input further and changes none of the bounds.  In chain mode the contract accepts a link from any sender, since a link authenticates itself: only the owner knows a preimage of its head, and the link function includes the owner.  A client can therefore hand its openings to a session key that holds only gas, so that a player signs once, at registration. Whoever holds the openings knows the entry's future links, and if it colludes with the adversary, the adversary can compute the outcome of every pairing in advance and choose the pairings accordingly; the session key must therefore be trusted for fairness, not only for liveness, and should stay on the player's own device; a prize is paid to the winning entry's owner whoever asks for the payout.  Forty unit tests cover honest executions in both modes, an entry that wins two prizes, awards without a duel, a mutual abort and a one-sided timeout, the rounding of prizes, wrong and reused links, commitments refused in chain mode, head replacement, the trading window and its minimum, trade prices, a lottery with trading disabled, a sale that leaves one entry, the rule of one ticket per remaining prize, the checks on prize order, ticket count, and stake, access control, openings and payouts requested by a third party, double claims, and withdrawal before the start.

On Sui testnet a duel with fresh commitments costs about $6.0\times10^{6}$ MIST net: $3.02\times10^{6}$ to open it, $1.49$--$1.56\times10^{6}$ per commitment, $1.50\times10^{6}$ and $1.59\times10^{6}$ for the two openings, and a refund of $3.12\times10^{6}$ when it is deleted.  A chained duel posts no commitments and takes three transactions instead of five, and a chained registration also stores the $64$-byte head; their costs on the current package are given with Table~\ref{tab:compare}.  A lottery with three entries holding $3$, $2$, and $1$ tickets and two prizes took four duels and cost $3.67\times10^{7}$ MIST with fresh commitments, including creation, registrations, and both claims.  In chain mode the same lottery cost $3.06\times10^{7}$ MIST, plus $5.9\times10^{6}$ for a top-up, a late join, and a sale between the rounds, each about $2\times10^{6}$ MIST; $R/T$ stayed at $0.048$ SUI through the three trades.

\paragraph{Contract verification.}  The Sui Prover verifies the two specifications mentioned in Section~\ref{sec:formal}, for \texttt{submit\_commitment} and \texttt{claim\_hash\_timeout}.

\paragraph{Cost on Sui testnet.}  Table~\ref{tab:gas} reports the gas of each entry point of the hash instance, measured on Sui testnet over the six hash scenarios above (November 2026; costs scale with the reference gas price).  Every transaction was charged the minimum computation cost of $10^{6}$ MIST ($10^{9}$ MIST $=1$ SUI); the rest is storage minus the rebate for deleted or rewritten objects, which Sui pays to the transaction sender.  Because consumed tickets and resolved duels are deleted, opening a duel and resolving it return more storage than they use.  A complete duel (opening, two commitments, two openings) costs $3.22\times10^{6}$ MIST in the two-player run, about $0.003$ SUI, in five transactions; before we added the deletions it cost $11.6\times10^{6}$ MIST.  The 512-bit commitments use more storage than 256-bit ones, but it is refunded when the duel is deleted, so the cost of a duel is the same for both.  When the resolving opening also opens the next duel, the two steps cost $-2.81\times10^{6}$ MIST together instead of $-0.25-1.16=-1.41$, which saves $1.40\times10^{6}$ MIST and one transaction.  Summing the entry points, an $n$-player lottery costs about
\[
\bigl(6.1+5.4\,n+3.2\,(n-1)\bigr)\times 10^{6}\ \text{MIST}
\]
without combined openings, roughly $0.0086$ SUI per player, and as little as $0.0072$ SUI per player when each resolving opening also opens the next duel; this is not the chained hash duel of Section~\ref{sec:chain}.  The measured totals were $20.2\times10^{6}$ MIST for $n=2$ and $27.3\times10^{6}$ MIST for $n=3$ with one such combined opening.  Registration, which creates a player's record and its first ticket, is now the largest per-player cost.  The two commitments of a duel can be submitted in parallel, and a silent player delays its duel by at most one timeout.

\begin{figure}[t]
\centering
\begin{tikzpicture}
\begin{axis}[
    xbar, width=0.78\linewidth, height=6.2cm, bar width=7pt,
    xmin=0, xmax=20, xlabel={Net cost per player ($10^{6}$ MIST)},
    symbolic y coords={sr,tsw,ours-chain,tcoop,ours-chained,ours,tyche,ours-old},
    ytick=data, y dir=reverse,
    yticklabels={\texttt{sui::random} baseline, Tyche single winner, This work (chained duel), \textsc{Tyche-Coop}, This work (combined openings), This work, \textsc{Tyche}, This work before deletions},
    yticklabel style={font=\small}, xticklabel style={font=\small}, xlabel style={font=\small},
    nodes near coords={\pgfmathprintnumber[fixed,fixed zerofill,precision=1]{\pgfplotspointmeta}}, nodes near coords style={font=\scriptsize}, enlarge y limits=0.08,
    axis x line*=bottom, axis y line*=left,
]
\addplot[fill=blue!35, draw=blue!60!black] coordinates {(1.3,sr) (2.3,tsw) (5.2,ours-chain) (5.5,tcoop) (7.2,ours-chained) (8.6,ours) (11.2,tyche) (17.0,ours-old)};
\end{axis}
\end{tikzpicture}
\caption{Net cost per player on Sui for large $n$, from Table~\ref{tab:compare}; the last bar is registration ($5.4$) plus the $11.6\times10^6$ MIST a duel cost before we added the deletions.  Tyche figures are those reported for $n=1024$~\cite{tyche}, measured on a local network; \textsc{Tyche} and \textsc{Tyche-Coop} select several winners.  The chained duel is the \texttt{multi\_lottery} module with one prize.}
\label{fig:cost-per-player}
\end{figure}
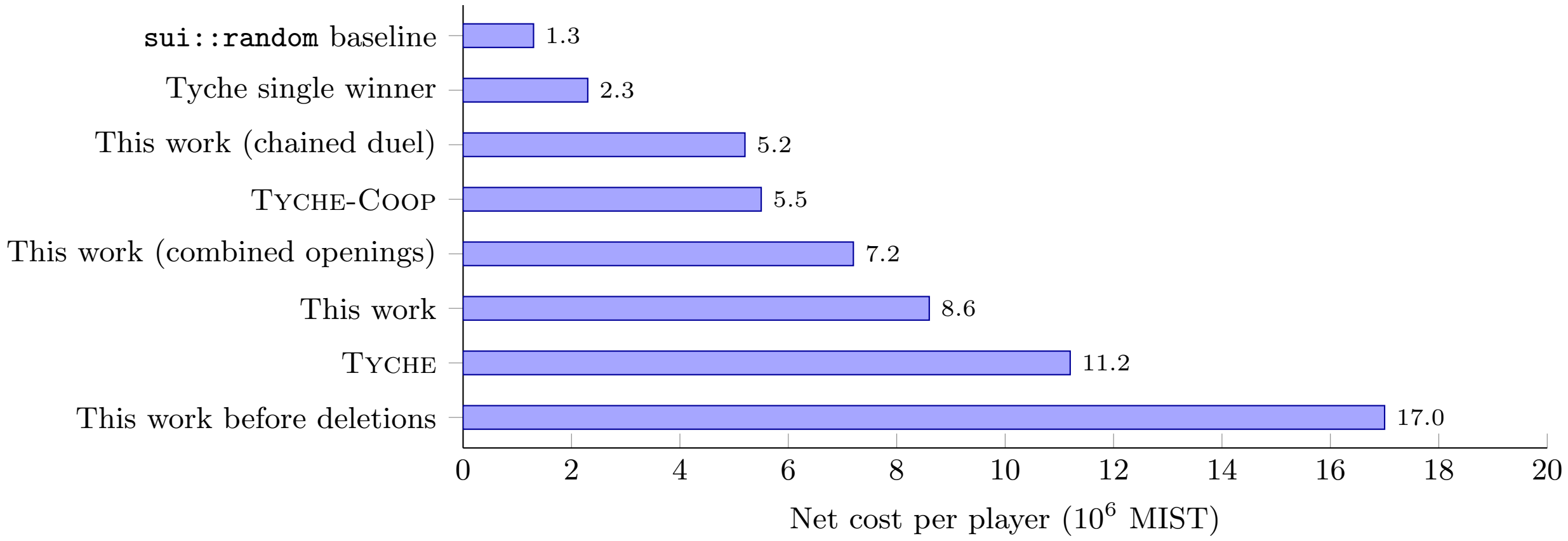

\begin{table}[t]
\centering
\small
\begin{tabular}{lrr}
\toprule
Entry point & Runs & Net cost ($10^{6}$ MIST) \\
\midrule
\texttt{create\_hash\_lottery} (with or without limits) & 6 & 3.16 \\
\texttt{register\_participant} & 13 & 5.42 \\
\texttt{close\_registration} & 6 & 1.00 \\
\texttt{open\_hash\_duel} & 6 & $-1.16$ \\
\texttt{submit\_commitment} & 11 & 1.52 \\
\texttt{reveal\_secret}, first opening & 5 & 1.50 \\
\texttt{reveal\_secret} + \texttt{destroy\_hash\_duel} (resolves) & 3 & $-0.25$ \\
\texttt{reveal\_secret\_and\_open\_next} (resolves, opens next) & 1 & $-2.81$ \\
\texttt{claim\_hash\_timeout} + \texttt{destroy\_hash\_duel} & 3 & 0.69 \\
\texttt{late\_join} & 1 & 5.42 \\
\texttt{top\_up\_stake} & 1 & 1.00 \\
\texttt{request\_exit} & 1 & 1.00 \\
\texttt{prune\_subtree\_exit} (exit) & 1 & $-0.28$ \\
\texttt{finalize\_lottery} & 1 & 1.24 \\
\texttt{claim\_prize} & 6 & 1.99 \\
\bottomrule
\end{tabular}
\caption{Net gas per entry point of the hash instance on Sui testnet: computation ($10^{6}$ MIST for every transaction) plus storage minus storage rebate, averaged over the runs shown; a negative value means the rebate exceeds the new storage.  A ``+'' joins two calls in one transaction.  $10^{9}$ MIST $=1$ SUI.}
\label{tab:gas}
\end{table}
\paragraph{Comparison.}  Table~\ref{tab:compare} compares the hash instance with Tyche~\cite{tyche} and with a baseline that draws the winner with \texttt{sui::random}~\cite{sui-random}.  The Tyche figures are those of its authors, who ran Sui in a local network; ours come from Sui testnet, so the comparison across the two is indicative only.  The baseline is a stake-weighted lottery in which each player joins with one transaction and the creator then draws the winner in one transaction; we measured it on Sui testnet at $(3.95+1.30\,n)\times10^{6}$ MIST for $n=2,3,8$.  Tyche's figures are those reported for $n=1024$ on a local Sui network at a gas price of $1{,}000$ MIST, the same computation price we observed on testnet.  Per-player figures for this work and the baseline are the limits of the fitted formulas for large $n$; Figure~\ref{fig:cost-per-player} plots them.  Each per-player figure is the total fee of a whole lottery divided by $n$.  For this work it includes creation, every registration, every duel with the transaction that opens it, the start, and the winner's claim.  Tyche's are the totals of its Table~2 for a whole run with $1024$ participants ($3{,}072$, $11{,}266$, and $6{,}145$ transactions and $2.39$, $11.5$, and $5.64$ SUI) divided by $1024$; we did not rerun Tyche's contracts.  The number of transactions per player does not depend on the network or on the gas price, and it is the more robust column.  For the chained duel we measured honest single-prize lotteries of the \texttt{multi\_lottery} module with $n=2,4,8$ one-ticket entries on Sui testnet in December 2026: $14.57$, $24.94$, and $45.68\times10^{6}$ MIST in $4n$ transactions, that is, $(4.2+5.18\,n)\times10^{6}$ MIST.  A registration cost $2.18\times10^{6}$ MIST and a duel about $3.0\times10^{6}$: $3.08\times10^{6}$ to open it, $1.50\times10^{6}$ for the first opening, and $-1.56\times10^{6}$ for the second, which settles the duel and deletes it.  The lottery totals quoted above for the multi-winner module were measured on an earlier version of the package.

\paragraph{Scale.}  To measure larger lotteries, we ran the package on a local Sui network (Sui 1.86.1, one validator, a reference gas price of 1,000 MIST as on testnet) with honest one-ticket entries and equal prizes, driven by a script in the repository that sends from 16 to 24 accounts in parallel.  Table~\ref{tab:scale} gives the results.  For $n\le256$ the cost of each entry point is within 2\% of the testnet figures above.  Every run paid all its prizes.  In strict chain mode, which has no rest, a round of $256$ entries takes about $33$\,s and one of $1000$ entries about $85$\,s; the time is set by how fast the client sends transactions.  Over repeated runs the cost does not vary, since gas is deterministic, and the round time stays within a quarter of its median.  The non-strict chain mode makes an entry rest $15$\,s after a round begins and after each of its duels (Section~\ref{sec:chain}), which raises a round to about $19$\,s per layer of its schedule: $160$\,s at $n=256$ and $229$\,s at $n=1000$ in an earlier run.  The rest is needed because an entry's chain head cannot change while it is in a duel: without it, whoever settles a duel could open the next duel on the same entry in the same transaction, before the owner can replace a chain that is used up or exposed; the three transactions of a duel take about 2\,s together.  Our harness pairs two branches as soon as both are free, so the depth can exceed $\lceil\log_2 n\rceil$ by up to two, as with $12$ at $n=1000$.  The cost per player of the chained module is $5.4\times10^{6}$ MIST up to $n=256$, in both chain modes, but $11.5\times10^{6}$ in strict mode and $11.3\times10^{6}$ without it at $n=1000$: the module keeps per-entry state in vectors inside the shared lottery object, and every transaction that touches the object rewrites its storage, so opening a duel costs $4.89\times10^{6}$ MIST at $n=1000$ instead of $3.1\times10^{6}$.  The hash instance keeps its per-player records in separate objects and stays at $8.4\times10^{6}$ MIST.  A variant that moves the per-entry data that no round start touches (owner, withdrawn flag, chain head, link index, delegate) into dynamic fields of 64 entries each removes the growth: it costs $5.4\times10^{6}$ MIST per entry at both $n=256$ and $n=1000$, and the unit tests of the contract pass unchanged with it.  One dynamic field per entry and field costs more, $12.3\times10^{6}$ MIST at $n=1000$, because each registration then pays the storage of five new objects.  The deployed module does not include the variant yet.  With $k$ prizes the chained module repeats a full round per prize, at about the cost and time of a single-prize lottery each, minus one entry per round.  Weights add no kind of transaction: with entry $i$ holding $1+(i\bmod 8)$ tickets and four prizes, the time matches the equal-weight run and the cost is 2\% higher.  We also ran an adversarial schedule that plays one duel at a time and always pits the deepest branch against a fresh entry, with three entries that withhold their opening.  With $n=64$ in strict mode the round reaches depth $n-1=63$, the bound of Proposition~\ref{prop:liveness}, and takes $292$\,s, of which three timeouts of $64$\,s; the cost per player is that of the honest run.  Building a strict-mode chain costs the client two SHA3-256 calls per link: $36$\,ms for the $999$ links of a single-prize lottery with $n=1000$, and $1.8$\,s and $3.2$\,MB for the $49\,950$ links that $k=50$ prizes need (median of five runs, Node~22, on the machine that ran the network).  The contract's windows in all runs are $\tau_c=\tau_r=60$\,s; on the local network a transaction is included within about $0.6$ to $0.8$\,s, which stands for $\Delta$.

\begin{table}[t]
\centering
\small
\setlength{\tabcolsep}{4pt}
\begin{tabular}{lrrrrrr}
\toprule
Duel & $n$ & $k$ & Transactions & Depth & Time per round (s) & Net cost per player ($10^{6}$ MIST) \\
\midrule
chained, strict & 16 & 1 & 64 & 4 & 6.6 [6.2, 8.1] & 5.62 \\
chained, strict & 64 & 1 & 256 & 6 & 11.9 [11.6, 12.2] & 5.36 \\
chained, strict & 256 & 1 & 1\,024 & 8--9 & 33.2 [32.1, 34.0] & 5.37 \\
chained, strict & 1\,000 & 1 & 4\,000 & 12 & 85.3 [82.2, 87.1] & 11.49 \\
chained, strict & 64 & 4 & 808 & 6--7 & 11.7 [11.3, 13.7] & 14.11 \\
chained, strict, weighted$^{\dagger}$ & 64 & 4 & 820--826 & 6--7 & 11.9 [10.6, 13.7] & 14.40 \\
chained, strict & 256 & 2 & 1\,787 & 8--9 & 32.2 [29.9, 33.1] & 8.45 \\
chained, strict$^{\S}$ & 1\,000 & 2 & 6\,995 & 11--12 & 73.4 [72.0, 73.7] & 19.96 \\
chained, strict, adv.$^{\ddagger}$ & 64 & 1 & 256 & 63 & 292 & 5.36 \\
chained, rest & 64 & 8 & 1\,502 & 6 & 111--113 & 25.12 \\
chained, rest & 1\,000 & 2 & 6\,995 & 11 & 236--237 & 19.74 \\
chained, rest, chunked$^{*}$ & 256 & 1 & 1\,024 & 8 & 161 & 5.41 \\
chained, rest, chunked$^{*}$ & 1\,000 & 1 & 4\,000 & 10 & 222 & 5.42 \\
fresh commitments & 16 & 1 & 94 & 4 & 12 & 8.67 \\
fresh commitments & 64 & 1 & 382 & 7 & 21 & 8.46 \\
fresh commitments & 256 & 1 & 1\,534 & 10 & 60 & 8.41 \\
fresh commitments & 1\,000 & 1 & 5\,998 & 15 & 154 & 8.40 \\
\bottomrule
\end{tabular}
\caption{Lotteries on a local Sui network, December 2026, honest except where marked.  \emph{Strict}: the \texttt{multi\_lottery} module in strict chain mode, the configuration that the analysis covers; median and [minimum, maximum] of the round time over five runs, three for $n=1000$ and for $k>1$, and one for the adversarial run; the cost was the same in every run.  \emph{Rest}: the non-strict chain mode with its rest of $15$\,s, one run.  \emph{Fresh commitments}: the \texttt{paper\_lottery} module, one run.  Costs include creation, registrations, every duel, and the claims, divided by $n$; times exclude registration.  Depth is the longest chain of duels in a round.  The client sends from $8$ accounts for $n=16$, $16$ for $n=64$ and $256$, and $24$ for $n=1000$.  $^{*}$With the chunked storage of the text, which the deployed module does not use; measured in non-strict mode only, and we have not measured strict mode with this layout.  $^{\dagger}$Entry $i$ holds $1+(i\bmod 8)$ tickets, $288$ in all.  $^{\ddagger}$One duel at a time, the deepest branch against a fresh entry; three entries withhold their opening, and their duels end by timeout.  $^{\S}$Three runs on an Apple M4 Pro with 24\,GB, where the network of the other runs ran out of memory; on that machine the strict single-prize run with $n=1000$ takes $74.5$ and $76.0$\,s at the same cost.}
\label{tab:scale}
\end{table}

\begin{table}[t]
\centering
\small
\setlength{\tabcolsep}{3.5pt}
\begin{tabular}{lllccc}
\toprule
Lottery & Randomness & Depth & Tx/player & SUI/pl. & Quantum$^{\dagger}$ \\
\midrule
This work (hash duel) & players' hash commitments & $\lceil\log_2 n\rceil$ & $\approx 5$--$6$ & 0.0072--0.0086 & QROM (Thm.~\ref{thm:hash-duel-qrom}) \\
This work (chained duel) & players' hash commitments & $\lceil\log_2 n\rceil$ & $4$ & 0.0052 & QROM (Prop.~\ref{prop:chain-lift}) \\
Tyche, single winner~\cite{tyche} & players' hash commitments & $\log_2 n$ & 3 & 0.0023 & not analyzed \\
\textsc{Tyche}~\cite{tyche} & players' hash commitments & $O(\log n)$ & $\approx 11$ & 0.011 & not analyzed \\
\textsc{Tyche-Coop}~\cite{tyche} & players' hash commitments & $O(\log n)$ & $\approx 6$ & 0.0055 & not analyzed \\
\texttt{sui::random} baseline & validator beacon & 1 & 1 & 0.0013 & no \\
\bottomrule
\end{tabular}
\caption{Comparison on Sui.  Tyche values are derived from the totals reported for $1024$ players~\cite{tyche}, which were measured on a local Sui network, for \textsc{Tyche-Coop} in the best case in which all players cooperate, whereas ours were measured on Sui testnet; \textsc{Tyche} and \textsc{Tyche-Coop} select several winners.  Depths for this work assume a balanced bracket; Table~\ref{tab:scale} gives measured depths and costs up to $n=1000$, where the chained figure rises to $0.011$ SUI, or stays at $0.0054$ SUI with chunked storage.  The chained row is the \texttt{multi\_lottery} module with one prize.  $^{\dagger}$A proof of the lottery logic in the quantum random-oracle model; the instantiation of the oracle by a concrete hash function is heuristic, and Sui's transaction signatures are not post-quantum.}
\label{tab:compare}
\end{table}

The \texttt{sui::random} baseline is about $5$--$7\times$ cheaper per player because it needs no interaction between players, but it trusts the validator threshold behind the beacon, whose cryptography is not post-quantum.  Tyche and this work both derive randomness from the players alone.  Our implementation costs about $3$--$4\times$ more per player than Tyche's single-winner lottery and more than \textsc{Tyche-Coop} ($0.0055$ SUI), and less than \textsc{Tyche}; the latter two select several winners.  Tyche's single-winner lottery, like PureLottery, also supports stake weights.  The gap comes mostly from registration, which creates two objects per player, and from the number of transactions: five or six per player, against three.  The chained duel narrows it to four transactions and about $0.0052$ SUI per player, about $2.3\times$ the figure of Tyche's single-winner lottery.

\paragraph{Griefing costs.}  By Table~\ref{tab:gas}, the three transactions an honest player sends in a duel cost at most $(1.52+1.50+0.69)\times10^{6}=3.71\times10^{6}$ MIST, and each registration the adversary needs costs $5.42\times10^{6}$ MIST and locks at least $\texttt{MIN\_STAKE}=10^{8}$ MIST, so the adversary pays about $1.5$ times the gas it imposes.

\section{Further Related Work and Details of the Counterexamples}
\label{sec:related-work}

Section~\ref{sec:existing-solutions} and Appendix~\ref{app:related} cover the closest work.  We add three lines of work here and the details of the examples of Section~\ref{sec:shortcuts}.

\paragraph{Randomness services and commit--reveal beacons.}  Oracle services such as Chainlink VRF~\cite{chainlink-vrf} and threshold beacons~\cite{dfinity-randomness,drand} give contracts public randomness, at the price of trusting an external service or a committee; the validator-run beacons of Sui, Aptos, Flow, and the Internet Computer make the same trade inside the chain (Appendix~\ref{app:related}).  RANDAO-style beacons~\cite{randao-eth} aggregate commit--reveal contributions from many parties and inherit the last-revealer problem that motivates our duels.  Verifiable delay functions~\cite{boneh-vdfs} remove that bias at the cost of latency and specialized evaluation.

\paragraph{Discrete sampling.}  A weighted duel samples from a two-point distribution.  Work on random-bit efficiency, from von Neumann~\cite{vonneumann1951various} and Knuth and Yao~\cite{knuth1976complexity} to the fast dice roller~\cite{lumbroso2013optimal}, minimizes the number of random bits such sampling needs.  We instead reduce one fixed-length digest modulo $N$, which takes a single pass and has negligible bias (Appendix~\ref{app:hash-sampling}).

\paragraph{VRFs.}  VRFs were introduced by Micali, Rabin, and Vadhan~\cite{micali1999vrf}, and ECVRF is standardized in RFC 9381~\cite{rfc9381}.  Blockchains use them mainly for leader election, as in Algorand~\cite{algorand-vrf} and Ouroboros Praos~\cite{ouroboros-praos}.  Appendix~\ref{app:vrf-extension} instead uses a VRF to resolve a single application-level duel.

\paragraph{Order dependence in Tyche's shuffling network.}  For $n=2^k$, layer $r\in\{0,\dots,k-1\}$ of the network of~\cite[Fig.~7]{tyche} splits the wires into $2^r$ blocks of $2^{k-r}$ consecutive wires and plays a duel between each wire of the lower half of a block and the wire $2^{k-r-1}$ positions above it; the winner moves up.  For $k=3$ the strides are $4,2,1$.  The two top output positions are filled from wires $1$ and $2$ after layer~1, which hold the winners of the layer-1 duels on wires $(1,3)$ and $(2,4)$; after layer~0, wire $j\le4$ holds a ticket from input wire $j$ or $j+4$.  So one top position always receives an odd input wire and the other an even one.  Every input wire reaches each output with probability $\tfrac18$, so the network is correct, and a ticket reaches the top two with probability $\tfrac14$.  Enumerating all $2^{12}$ coin outcomes confirms the distributions stated in Appendix~\ref{app:related}: for input wires $\{1,3\}$ or $\{1,5\}$, one prize with probability $\tfrac12$; for $\{1,2\}$ or $\{1,6\}$, zero, one, or two prizes with probabilities $\tfrac9{16},\tfrac6{16},\tfrac1{16}$.  With a payout of half the pot per prize, both placements have expected payout $\tfrac14$ of the pot, but variances $\tfrac1{16}$ and $\tfrac3{32}$ of its square.

\paragraph{Selective sacrifice and external rewards.}  If the order is derived from values revealed by the players and non-revealers are disqualified, a coalition that holds $m$ of $n$ tickets and reveals last can withhold one opening and obtain another candidate order.  With fresh randomness afterwards, each withheld ticket costs $(n-m)/(n(n-1))$ of the pot in expectation, $0.39\%$ for $n=128$ and $m=64$.  PureLottery computes its permutation from all values revealed in the previous layer~\cite[Sec.~8.2]{purelottery} and does not address a withheld value explicitly.  Tyche says that the revealed values determine the initial permutation, notes that not revealing can bias it at the price of expected payout, and does not say how it is computed when a value is withheld~\cite[Sec.~5.3]{tyche}.  The numbers below assume that the order is a function of the set of valid reveals, for example a hash of the revealed values, which we model as uniform and independent for each set; this reading is ours.  Take five tickets, three of them held by the coalition, and two equal prizes from a pot of $500$.  After one withheld ticket, Tyche's four-wire network gives the coalition exactly one prize if its two tickets sit on wires of the same parity, which a uniform order does with probability $\tfrac13$.  Trying the three possible sacrifices succeeds with probability $1-(2/3)^3=\tfrac{19}{27}$, so, if the coalition otherwise reveals everything and gets its ideal $90\%$, the probability of at least one prize rises to $97.0\%$ while the expected payout falls from $300$ to $264.8$.  If the creator or another contract pays the coalition $B$ whenever it holds a winning ticket, the sacrifice gains $0.0704\,B-35.2$ in expectation, which is positive for $B>500$, that is, for a reward above the whole pot, even for a risk-neutral coalition.  These values are checked in Lean.  Under other readings the same example gives other values, which we computed with a script in the repository\repocite{}.  If the order is fixed for each ticket and the remaining tickets close up after a withheld one, then, with the honest outcome idealized as above, the probability of at least one prize is $\tfrac{19}{20}$ and the expected payout $275$ ($\tfrac{37}{40}$ and $287.5$ if the five tickets are placed in a padded eight-wire network), so dominance still fails and the break-even reward is again $500$.  If the position of the withheld ticket stays empty and its opponent advances, withholding one ticket never helps in the instances we enumerated, which have two equal prizes and four to eight tickets; but such an order cannot be a function of the revealed values alone, since nobody else knows the withheld one.  If the ordering phase is restarted with fresh commitments, the result depends on what the coalition sees before it withholds: a blind restart lowers both its probability ($\tfrac56$) and its expected payout ($250$), while in the padded network, where the first order is informative, a coalition that withholds only after an unfavorable order reaches $\tfrac{11}{12}$ at no expected cost in this example, and gains in ten of the fifteen instances we enumerated.  The dominance failure claimed in Section~\ref{sec:shortcuts} thus holds when the order is recomputed from the remaining reveals, when it is kept and closed up, and, in the padded network, after a restart; it does not hold when the position stays empty or after a blind restart.  The statement that the deviation needs an external reward above the pot is for the first two readings, for the deviation that aims at one prize or more, and with the honest outcome idealized.

\paragraph{Parallel tournaments with de-election.}  With four equal players, two prizes, the bracket $(1,2),(3,4)$, and PureLottery's rule that a player who already won is replaced by its last opponent~\cite[Sec.~8.2]{purelottery}, exact enumeration of an honest execution gives each of the four pairs that span both halves probability $\tfrac3{16}$ and each of the other two $\tfrac18$, instead of $\tfrac16$ each.  A coalition on players $1$ and $3$ therefore wins both prizes with probability $\tfrac3{16}>\tfrac16$.  The source does not claim uniform winning sets.

\section{Overview of the Machine-Checked Proofs}
\label{app:formal-table}

Table~\ref{tab:formal} summarizes Section~\ref{sec:formal}: for each result, what is checked in Lean, and what enters as a hypothesis, is proved by hand, or is tested by a script.  The file \texttt{formal/MANIFEST.md} of the repository maps every numbered statement, by its label, to the Lean declarations that check it.  A full build of the formalization (18\,288 jobs, Lean v4.36.0) reports no errors and no \texttt{sorry}.  Corollary~\ref{cor:sequential-error}, the bound with $B$ in place of $W$ in Proposition~\ref{prop:hash-lift-rom}, the simulation-based remark of Section~\ref{sec:dominance}, Table~\ref{tab:modes}, and the query budgets of Section~\ref{sec:hash-duel-rom} are proved by hand and not checked in Lean.

\begin{table}[!htp]
\centering
\footnotesize
\renewcommand{\arraystretch}{1.15}
\begin{tabular}{@{}>{\raggedright\arraybackslash}p{3.0cm}>{\raggedright\arraybackslash}p{7.0cm}>{\raggedright\arraybackslash}p{5.0cm}@{}}
\toprule
Result & Checked in Lean & Hypothesis (H), by hand (M), or by script (S) \\
\midrule
Modulo bias (Appendix~\ref{app:hash-sampling}) & Lemma~\ref{lem:appendix-modulo-cdf} in the sharper one-sided form $0\le\Pr[Y\bmod N<w]-w/N\le 1/(4\lfloor M/N\rfloor)$ & \\
Composition (Thm.~\ref{thm:main-fairness}, Cor.~\ref{cor:coalition}) & both statements, for an abstract state machine of the contract with registrations, late joins, top-ups, duels, and exits, with Definition~\ref{def:eps-fair-duel} as a hypothesis; the exact weight-share winning probability with ideal duels under every adaptive schedule & M: the link between this state machine and the program model in which Definition~\ref{def:eps-fair-duel} is checked for the duels; Lemma~\ref{lem:local-global} \\
$\mathsf{WD}_H$, ROM (Thm.~\ref{thm:hash-duel}) & the theorem; Definition~\ref{def:eps-fair-duel} with $\varepsilon=\mu+2q/2^{\lambda}+(q^2+3q+2)/2^{\ell}$ & M: the numerical evaluation in Corollary~\ref{cor:hash-duel-params} \\
$\mathsf{WD}_H$, QROM (Thm.~\ref{thm:hash-duel-qrom}) & in a classical model of the transcript: the event inclusion of Game~1, the ideal game, and $\max_x\Pr[x\in S_a]\le 2^{-\lambda}$; the arithmetic over the hops; the lift with $\varepsilon=\mu+2\varepsilon_{\mathrm{bad}}$; $\varepsilon<2^{-186}$ for $q\le 2^{64}$ & H: Lemmas~\ref{lem:o2h} and~\ref{lem:extract}, and the weighted game hops of the lift \\
$\mathsf{WD}_H^{\mathrm{chain}}$, one duel (Thm.~\ref{thm:chain-duel}) & ROM: a sharper bound without the collision event, in a model where the links above the honest one are independent random functions.  QROM: $\Pr[E_0]\le m^2/2^{\lambda}$, the cruder condition $\max_x\Pr[x\in S]\le 2m/2^{\lambda}$, and the cruder bound that follows from them, below $2^{-181}$ for $\lambda=512$, $q\le2^{64}$, and $m\le2^{16}$ & H: the two quantum lemmas.  M: the condition $\max_x\Pr[x\in S]\le 2^{-\lambda}$ that the theorem uses, and that the model of the ROM bound is the oracle game \\
$\mathsf{WD}_H^{\mathrm{chain}}$ in a lottery (Prop.~\ref{prop:chain-lift}) & ROM: Definition~\ref{def:eps-fair-duel} for one honest entry and a rule that marks a duel in which it opens a given link in a given role.  The arithmetic of both parts: the three losses of the extraction add up to at most $\varepsilon_{\mathrm{ext}}$, and the parameters in both models & M: part~1 for arbitrary rules and several honest entries, with one bad event for the whole lottery; part~2: the single extraction, the O2H step with the set of all honest link inputs, and the bound on the row averages \\
VRF duel (Thm.~\ref{thm:appendix-implementation-duel-fairness}) & the bound for honest $B$ in the ROM, with uniqueness and key validation built into the model; the bound for honest $A$ from pseudorandomness, including the guess of the honest key that costs the factor $n-|C|$ & H: VRF pseudorandomness \\
Several prizes (Thm.~\ref{thm:one-shot}, Lem.~\ref{lem:lookahead}, Props.~\ref{prop:nonuniform} and~\ref{prop:dyadic}) & the four statements, the first two for finite binary trees; the parity property of Tyche's network for every $n=2^m$; the examples of Section~\ref{sec:multi} & S: the values for the alternative readings in Appendix~\ref{sec:related-work}.  M: Lemma~\ref{lem:equal-means}, Corollary~\ref{cor:one-prize}, Proposition~\ref{prop:positions} \\
Sequential lottery (Thm.~\ref{thm:sequential}) & Step~1, by induction on the rounds; the identity of Step~2; Step~3 in the contract model of Theorem~\ref{thm:main-fairness}; the conclusion from per-round bounds & M: that the per-round quantity of the abstract model is the one bounded in the contract model \\
Trading (Prop.~\ref{prop:trading}) & part~(1); the identity for one round; that an ideal round preserves the value of a holding in expectation; $\Gamma\ge0$; the two examples of Section~\ref{sec:trading} & S: part~(2), for random histories and trading strategies.  M: parts~(2) and~(3) beyond the one-round identity and $\Gamma\ge0$ \\
Liveness (Prop.~\ref{prop:liveness}) & a timed model of one duel with the contract's strict deadline checks, which needs one extra clock tick that we absorb into $\Delta$ & M: the parts beyond one duel \\
\bottomrule
\end{tabular}
\caption{What is machine-checked.  H marks a statement that enters the Lean development as a hypothesis, M a step that is proved by hand in this paper and not formalized, and S a value or statement that is tested by a script in the repository and not checked in Lean.}
\label{tab:formal}
\end{table}

\setcounter{biburlnumpenalty}{100}
\setcounter{biburlucpenalty}{100}
\setcounter{biburllcpenalty}{100}
\begingroup\sloppy
\printbibliography

@inproceedings{micali1999vrf,
  author       = {Micali, Silvio and Rabin, Michael O. and Vadhan, Salil P.},
  title        = {Verifiable Random Functions},
  booktitle    = {Proceedings of the 40th Annual Symposium on Foundations of Computer Science (FOCS)},
  pages        = {120--130},
  year         = {1999},
  organization = {IEEE},
  doi          = {10.1109/SFFCS.1999.814584}
}

@techreport{rfc9381,
  author       = {Goldberg, Sharon and Reyzin, Leonid and Papadopoulos, Dimitrios and V{\v{c}}el{\'a}k, Jan},
  title        = {Verifiable Random Functions (VRFs)},
  type         = {RFC},
  number       = {9381},
  institution  = {RFC Editor},
  year         = {2023},
  month        = aug,
  doi          = {10.17487/RFC9381},
  url          = {https://www.rfc-editor.org/rfc/rfc9381.html},
  urldate      = {2026-04-08}
}

@inproceedings{algorand-vrf,
  author       = {Gilad, Yossi and Hemo, Rotem and Micali, Silvio and Vlachos, Georgios and Zeldovich, Nickolai},
  title        = {Algorand: Scaling Byzantine Agreements for Cryptocurrencies},
  booktitle    = {Proceedings of the 26th Symposium on Operating Systems Principles (SOSP)},
  pages        = {51--68},
  year         = {2017},
  organization = {ACM},
  doi          = {10.1145/3132747.3132757}
}

@inproceedings{ouroboros-praos,
  author       = {David, Bernardo and Ga{\v{z}}i, Peter and Kiayias, Aggelos and Russell, Alexander},
  title        = {Ouroboros Praos: An Adaptively-Secure, Semi-Synchronous Proof-of-Stake Blockchain},
  booktitle    = {Advances in Cryptology -- EUROCRYPT 2018},
  pages        = {66--98},
  year         = {2018},
  publisher    = {Springer},
  doi          = {10.1007/978-3-319-78375-8_3}
}

@inproceedings{knuth1976complexity,
  author       = {Knuth, Donald E. and Yao, Andrew C.},
  title        = {The Complexity of Nonuniform Random Number Generation},
  booktitle    = {Algorithms and Complexity: New Directions and Recent Results},
  editor       = {Traub, J. F.},
  pages        = {357--428},
  year         = {1976},
  publisher    = {Academic Press},
  address      = {New York}
}

@article{vonneumann1951various,
  author       = {von Neumann, John},
  title        = {Various Techniques Used in Connection with Random Digits},
  journal      = {National Bureau of Standards Applied Mathematics Series},
  volume       = {12},
  pages        = {36--38},
  year         = {1951}
}

@misc{lumbroso2013optimal,
  author       = {Lumbroso, J{\'e}r{\'e}mie},
  title        = {Optimal Discrete Uniform Generation from Coin Flips, and Applications},
  year         = {2013},
  eprint       = {1304.1916},
  archivePrefix= {arXiv},
  primaryClass = {cs.DS},
  url          = {https://arxiv.org/abs/1304.1916}
}

@misc{drand,
  author       = {{League of Entropy}},
  title        = {drand: Distributed Randomness Beacon},
  howpublished = {Project website},
  year         = {2026},
  url          = {https://drand.love/},
  urldate      = {2026-04-08}
}

@misc{drand-github,
  author       = {{drand Team}},
  title        = {drand: A Distributed Randomness Beacon Daemon},
  howpublished = {GitHub repository},
  year         = {2026},
  url          = {https://github.com/drand/drand},
  urldate      = {2026-04-08}
}

@misc{cloudflare-beacon,
  author       = {{Cloudflare}},
  title        = {Randomness Beacon},
  howpublished = {Cloudflare developer documentation},
  year         = {2026},
  url          = {https://developers.cloudflare.com/randomness-beacon/},
  urldate      = {2026-04-08}
}

@thesis{purelottery,
  author       = {Ballweg, Jonas},
  title        = {PureLottery: Fair and Bias-Resistant Leader Election with a Novel Single-Elimination Tournament Algorithm},
  type         = {Bachelor's thesis},
  institution  = {Technical University of Munich},
  year         = {2024},
  eprint       = {2402.17459},
  eprinttype   = {arXiv},
  url          = {https://arxiv.org/abs/2402.17459}
}

@misc{tyche,
  author       = {Kniep, Quentin and Wattenhofer, Roger},
  title        = {Tyche: Collateral-Free Coalition-Resistant Multiparty Lotteries with Arbitrary Payouts},
  year         = {2024},
  eprint       = {2409.03464},
  archivePrefix= {arXiv},
  primaryClass = {cs.DC},
  url          = {https://arxiv.org/abs/2409.03464}
}

@inproceedings{fplotto,
  author       = {Pan, Yuechen and Zhao, Yiwen and Liu, Xiaoguang and Wang, Gang and Su, Ming},
  title        = {{FPLotto}: A Fair Blockchain-based Lottery Scheme for Privacy Protection},
  booktitle    = {2022 IEEE International Conference on Blockchain (Blockchain)},
  pages        = {21--28},
  year         = {2022},
  organization = {IEEE}
}

@inproceedings{bentov2014zero,
  author       = {Bentov, Iddo and Kumaresan, Ranjit},
  title        = {How to Use Bitcoin to Design Fair Protocols},
  booktitle    = {Advances in Cryptology -- CRYPTO 2014},
  pages        = {421--439},
  year         = {2014},
  publisher    = {Springer},
  doi          = {10.1007/978-3-662-44381-1_24}
}

@inproceedings{threshold-lottery,
  author       = {Syta, Ewa and Jovanovic, Philipp and Kokoris-Kogias, Eleftherios and Gailly, Nicolas and Gasser, Linus and Khoffi, Ismail and Fischer, Michael J. and Ford, Bryan},
  title        = {Scalable Bias-Resistant Distributed Randomness},
  booktitle    = {2017 IEEE Symposium on Security and Privacy (SP)},
  pages        = {444--460},
  year         = {2017},
  organization = {IEEE},
  doi          = {10.1109/SP.2017.45}
}

@inproceedings{vdf-lottery,
  author       = {Pietrzak, Krzysztof},
  title        = {Simple Verifiable Delay Functions},
  booktitle    = {10th Innovations in Theoretical Computer Science Conference (ITCS 2019)},
  volume       = {124},
  pages        = {60:1--60:15},
  year         = {2019},
  publisher    = {Schloss Dagstuhl -- Leibniz-Zentrum f{\"u}r Informatik},
  doi          = {10.4230/LIPIcs.ITCS.2019.60}
}

@inproceedings{tee-consensus,
  author       = {Das, Poulami and Eckey, Lisa and Frassetto, Tommaso and Gens, David and Host{\'a}kov{\'a}, Kristina and Jauernig, Patrick and Faust, Sebastian and Sadeghi, Ahmad-Reza},
  title        = {FastKitten: Practical Smart Contracts on Bitcoin},
  booktitle    = {28th USENIX Security Symposium (USENIX Security 19)},
  pages        = {801--818},
  year         = {2019},
  organization = {USENIX Association}
}

@inproceedings{boneh-vdfs,
  author       = {Boneh, Dan and Bonneau, Joseph and B{\"u}nz, Benedikt and Fisch, Ben},
  title        = {Verifiable Delay Functions},
  booktitle    = {Advances in Cryptology -- CRYPTO 2018},
  pages        = {757--788},
  year         = {2018},
  publisher    = {Springer},
  doi          = {10.1007/978-3-319-96884-1_25}
}

@inproceedings{andrychowicz2014secure,
  author       = {Andrychowicz, Marcin and Dziembowski, Stefan and Malinowski, Daniel and Mazurek, {\L}ukasz},
  title        = {Secure Multiparty Computations on Bitcoin},
  booktitle    = {2014 IEEE Symposium on Security and Privacy},
  pages        = {443--458},
  year         = {2014},
  organization = {IEEE},
  doi          = {10.1109/SP.2014.35}
}

@inproceedings{validator-grinding,
  author       = {Brown-Cohen, Jonah and Narayanan, Arvind and Psomas, Christos-Alexandros and Weinberg, S. Matthew},
  title        = {Formal Barriers to Longest-Chain Proof-of-Stake Protocols},
  booktitle    = {Proceedings of the 2019 ACM Conference on Economics and Computation (EC)},
  pages        = {459--473},
  year         = {2019},
  organization = {ACM},
  doi          = {10.1145/3328526.3329567}
}

@misc{sui-implementation,
  author       = {{CommandOSS Labs}},
  title        = {FairLottery},
  howpublished = {GitHub repository},
  year         = {2026},
  url          = {https://github.com/CommandOSSLabs/FairLottery},
  urldate      = {2026-04-08},
  note         = {Implementation repository for the protocol described in this paper}
}

@misc{chainlink-vrf,
  author       = {{Chainlink Labs}},
  title        = {Chainlink VRF v2.5 Documentation},
  howpublished = {Official documentation},
  year         = {2026},
  url          = {https://chain.link/vrf},
  urldate      = {2026-04-08}
}

@misc{randao-eth,
  author       = {{Ethereum Foundation}},
  title        = {Ethereum Proof-of-Stake Consensus Specifications},
  howpublished = {Official consensus specifications},
  year         = {2026},
  url          = {https://ethereum.github.io/consensus-specs/},
  urldate      = {2026-04-08}
}

@misc{dfinity-randomness,
  author       = {Hanke, Timo and Movahedi, Mahnush and Williams, Dominic},
  title        = {DFINITY Technology Overview Series: Consensus and Random Beacon},
  howpublished = {DFINITY Foundation white paper / technology overview},
  year         = {2018},
  url          = {https://dfinity.org/pdf-viewer/library/dfinity-consensus.pdf},
  urldate      = {2026-04-08}
}

@inproceedings{miller2017zero,
  author    = {Miller, Andrew and Bentov, Iddo},
  title     = {Zero-Collateral Lotteries in {Bitcoin} and {Ethereum}},
  booktitle = {2017 IEEE European Symposium on Security and Privacy Workshops (EuroS\&PW)},
  pages     = {4--13},
  year      = {2017},
  doi       = {10.1109/EuroSPW.2017.44}
}

@inproceedings{bartoletti2017constant,
  author    = {Bartoletti, Massimo and Zunino, Roberto},
  title     = {Constant-Deposit Multiparty Lotteries on {Bitcoin}},
  booktitle = {Financial Cryptography and Data Security -- FC 2017 International Workshops},
  series    = {LNCS},
  volume    = {10323},
  pages     = {231--247},
  publisher = {Springer},
  year      = {2017},
  doi       = {10.1007/978-3-319-70278-0_15}
}

@misc{chen2023raffle,
  author        = {Chen, Eason and Liang, Justa and Huang, Ray and Hung, Pierce and Chen, Damien and Hsu, Ashley and Chalkias, Konstantinos and Pleros, Stefanos},
  title         = {Building Random, Fair, and Verifiable Games on Blockchain. {Raffle} Smart Contract Designs on {Sui} Network},
  year          = {2023},
  eprint        = {2310.12305},
  archivePrefix = {arXiv},
  primaryClass  = {cs.CR}
}

@misc{sui-random,
  author       = {{Mysten Labs}},
  title        = {On-Chain Randomness ({\texttt{sui::random}})},
  howpublished = {Sui documentation},
  year         = {2026},
  url          = {https://docs.sui.io/guides/developer/advanced/randomness-onchain},
  urldate      = {2026-11-25}
}

@misc{bonneau2015bitcoin,
  author       = {Bonneau, Joseph and Clark, Jeremy and Goldfeder, Steven},
  title        = {On {Bitcoin} as a Public Randomness Source},
  howpublished = {Cryptology ePrint Archive, Paper 2015/1015},
  year         = {2015}
}

@inproceedings{unruh2016collapse,
  author    = {Unruh, Dominique},
  title     = {Computationally Binding Quantum Commitments},
  booktitle = {Advances in Cryptology -- EUROCRYPT 2016},
  publisher = {Springer},
  year      = {2016},
  note      = {Full version: Cryptology ePrint Archive, Paper 2015/361}
}

@inproceedings{zhandry2019compressed,
  author    = {Zhandry, Mark},
  title     = {How to Record Quantum Queries, and Applications to Quantum Indifferentiability},
  booktitle = {Advances in Cryptology -- CRYPTO 2019},
  series    = {LNCS},
  volume    = {11693},
  pages     = {239--268},
  publisher = {Springer},
  year      = {2019}
}

@inproceedings{ambainis2019o2h,
  author    = {Ambainis, Andris and Hamburg, Mike and Unruh, Dominique},
  title     = {Quantum Security Proofs Using Semi-classical Oracles},
  booktitle = {Advances in Cryptology -- CRYPTO 2019},
  series    = {LNCS},
  volume    = {11693},
  pages     = {269--295},
  publisher = {Springer},
  year      = {2019}
}

@inproceedings{bht1998,
  author    = {Brassard, Gilles and H{\o}yer, Peter and Tapp, Alain},
  title     = {Quantum Cryptanalysis of Hash and Claw-Free Functions},
  booktitle = {LATIN'98: Theoretical Informatics},
  series    = {LNCS},
  volume    = {1380},
  pages     = {163--169},
  publisher = {Springer},
  year      = {1998}
}

@inproceedings{don2022online,
  author    = {Don, Jelle and Fehr, Serge and Majenz, Christian and Schaffner, Christian},
  title     = {Online-Extractability in the Quantum Random-Oracle Model},
  booktitle = {Advances in Cryptology -- EUROCRYPT 2022, Part III},
  series    = {LNCS},
  pages     = {677--706},
  publisher = {Springer},
  year      = {2022},
  doi       = {10.1007/978-3-031-07082-2_24}
}

@inproceedings{cleve1986limits,
  author    = {Cleve, Richard},
  title     = {Limits on the Security of Coin Flips when Half the Processors Are Faulty},
  booktitle = {Proceedings of the 18th Annual ACM Symposium on Theory of Computing (STOC)},
  pages     = {364--369},
  year      = {1986},
  publisher = {ACM},
  doi       = {10.1145/12130.12168}
}

@inproceedings{ballweg2023purelottery,
  author    = {Ballweg, Jonas and Cai, Zhuo and Goharshady, Amir Kafshdar},
  title     = {{PureLottery}: Fair Leader Election without Decentralized Random Number Generation},
  booktitle = {2023 IEEE International Conference on Blockchain (Blockchain)},
  year      = {2023},
  publisher = {IEEE},
  doi       = {10.1109/Blockchain60715.2023.00051}
}

@inproceedings{heidler2025o2h,
  author    = {Katharina Heidler and Dominique Unruh},
  title     = {Formalizing the One-Way to Hiding Theorem},
  booktitle = {Proceedings of the 14th ACM SIGPLAN International Conference on Certified Programs and Proofs (CPP)},
  pages     = {243--256},
  year      = {2025},
  doi       = {10.1145/3703595.3705887}
}

@misc{papadopoulos2017nsec5,
  author       = {Dimitrios Papadopoulos and Duane Wessels and Shumon Huque and Moni Naor and Jan V{\v{c}}el{\'a}k and Leonid Reyzin and Sharon Goldberg},
  title        = {Making {NSEC5} Practical for {DNSSEC}},
  howpublished = {Cryptology ePrint Archive, Paper 2017/099},
  year         = {2017},
  url          = {https://eprint.iacr.org/2017/099}
}

@misc{aptos-aip41,
  author       = {{Aptos Foundation}},
  title        = {{AIP-41}: Move {APIs} for Public Randomness Generation},
  howpublished = {Aptos Improvement Proposal},
  year         = {2024},
  url          = {https://github.com/aptos-foundation/AIPs/blob/main/aips/aip-41.md},
  urldate      = {2026-11-27}
}

@misc{das2024weighted,
  author       = {Das, Sourav and Pinkas, Benny and Tomescu, Alin and Xiang, Zhuolun},
  title        = {Distributed Randomness using Weighted {VUFs}},
  howpublished = {Cryptology {ePrint} Archive, Paper 2024/198},
  year         = {2024},
  url          = {https://eprint.iacr.org/2024/198}
}

@misc{flow-randomness,
  author       = {{Flow Foundation}},
  title        = {Randomness on {Flow}},
  howpublished = {Flow developer documentation},
  year         = {2026},
  url          = {https://developers.flow.com/build/advanced-concepts/randomness},
  urldate      = {2026-11-27}
}

@misc{icp-randomness,
  author       = {{DFINITY Foundation}},
  title        = {Onchain Randomness},
  howpublished = {Internet Computer documentation},
  year         = {2026},
  url          = {https://docs.internetcomputer.org/building-apps/network-features/randomness},
  urldate      = {2026-11-27}
}

@misc{near-random,
  author       = {{NEAR Protocol}},
  title        = {Random Numbers},
  howpublished = {NEAR documentation},
  year         = {2026},
  url          = {https://docs.near.org/smart-contracts/security/random},
  urldate      = {2026-11-27}
}

@misc{substrate-babe,
  author       = {{Parity Technologies}},
  title        = {Crate \texttt{pallet\_babe}: On-Chain Randomness from {VRF} Outputs},
  howpublished = {Polkadot SDK documentation},
  year         = {2026},
  url          = {https://paritytech.github.io/polkadot-sdk/master/pallet_babe/index.html},
  urldate      = {2026-11-27}
}

@misc{harmony-vrf,
  author       = {Lan, Rongjian},
  title        = {Introducing {Harmony} Verifiable Random Function ({VRF})},
  howpublished = {Harmony blog},
  year         = {2021},
  url          = {https://medium.com/harmony-one/introducing-harmony-vrf-4fc51e175c2},
  urldate      = {2026-11-27}
}

@misc{algorand-beacon,
  author       = {{Algorand Foundation}},
  title        = {Usage and Best Practices for Randomness Beacon},
  howpublished = {Algorand developer portal},
  year         = {2022},
  url          = {https://developer.algorand.org/articles/usage-and-best-practices-for-randomness-beacon},
  urldate      = {2026-11-27}
}

@article{hoeffding1963,
  author       = {Hoeffding, Wassily},
  title        = {Probability Inequalities for Sums of Bounded Random Variables},
  journal      = {Journal of the American Statistical Association},
  volume       = {58},
  number       = {301},
  pages        = {13--30},
  year         = {1963},
  doi          = {10.1080/01621459.1963.10500830}
}

@inproceedings{joux2004multicollisions,
  author    = {Joux, Antoine},
  title     = {Multicollisions in Iterated Hash Functions. Application to Cascaded Constructions},
  booktitle = {Advances in Cryptology -- {CRYPTO} 2004},
  series    = {LNCS},
  volume    = {3152},
  pages     = {306--316},
  publisher = {Springer},
  year      = {2004},
  doi       = {10.1007/978-3-540-28628-8_19}
}

@inproceedings{bertoni2008sponge,
  author    = {Bertoni, Guido and Daemen, Joan and Peeters, Micha{\"e}l and Van Assche, Gilles},
  title     = {On the Indifferentiability of the Sponge Construction},
  booktitle = {Advances in Cryptology -- EUROCRYPT 2008},
  series    = {LNCS},
  volume    = {4965},
  pages     = {181--197},
  publisher = {Springer},
  year      = {2008}
}

@inproceedings{czajkowski2018sponge,
  author    = {Czajkowski, Jan and Groot Bruinderink, Leon and H{\"u}lsing, Andreas and Schaffner, Christian and Unruh, Dominique},
  title     = {Post-quantum Security of the Sponge Construction},
  booktitle = {Post-Quantum Cryptography -- PQCrypto 2018},
  series    = {LNCS},
  volume    = {10786},
  pages     = {185--204},
  publisher = {Springer},
  year      = {2018}
}

@misc{alagic2025sponge,
  author       = {Alagic, Gorjan and Carolan, Joseph and Majenz, Christian and Tokat, Saliha},
  title        = {The Sponge is Quantum Indifferentiable},
  howpublished = {arXiv:2504.16887},
  year         = {2025}
}

@inproceedings{chung2021game,
  author    = {Chung, Kai-Min and Chan, T.-H. Hubert and Wen, Ting and Shi, Elaine},
  title     = {Game-Theoretic Fairness Meets Multi-party Protocols: The Case of Leader Election},
  booktitle = {Advances in Cryptology -- CRYPTO 2021},
  series    = {LNCS},
  volume    = {12826},
  pages     = {3--32},
  publisher = {Springer},
  year      = {2021},
  doi       = {10.1007/978-3-030-84245-1_1},
  note      = {Full version: Cryptology ePrint Archive, Paper 2020/1591}
}

@inproceedings{komargodski2022logstar,
  author    = {Komargodski, Ilan and Matsuo, Shin'ichiro and Shi, Elaine and Wu, Ke},
  title     = {$\log^*$-Round Game-Theoretically-Fair Leader Election},
  booktitle = {Advances in Cryptology -- CRYPTO 2022},
  series    = {LNCS},
  volume    = {13509},
  pages     = {409--438},
  publisher = {Springer},
  year      = {2022},
  doi       = {10.1007/978-3-031-15982-4_14}
}

@inproceedings{klein2024impossibility,
  author    = {Klein, Ohad and Komargodski, Ilan and Zhu, Chenzhi},
  title     = {On the (Im)possibility of Game-Theoretically Fair Leader Election Protocols},
  booktitle = {Theory of Cryptography -- TCC 2024},
  series    = {LNCS},
  pages     = {383--412},
  publisher = {Springer},
  year      = {2024},
  doi       = {10.1007/978-3-031-78011-0_13}
}

@inproceedings{uchizono2023constant,
  author    = {Shun Uchizono and Takeshi Nakai and Yohei Watanabe and Mitsugu Iwamoto},
  title     = {Constant-Deposit Multiparty Lotteries on {Bitcoin} for Arbitrary Number of Players and Winners},
  booktitle = {Information Security and Cryptology -- {ICISC} 2023, Part {II}},
  series    = {LNCS},
  volume    = {14562},
  pages     = {133--156},
  publisher = {Springer},
  year      = {2024},
  doi       = {10.1007/978-981-97-1238-0_8}
}

@inproceedings{chung2018coin,
  author    = {Kai-Min Chung and Yue Guo and Wei-Kai Lin and Rafael Pass and Elaine Shi},
  title     = {Game Theoretic Notions of Fairness in Multi-Party Coin Toss},
  booktitle = {Theory of Cryptography -- {TCC} 2018},
  series    = {LNCS},
  volume    = {11239},
  pages     = {563--596},
  publisher = {Springer},
  year      = {2018},
  doi       = {10.1007/978-3-030-03807-6_21}
}

@inproceedings{wu2022complete,
  author    = {Ke Wu and Gilad Asharov and Elaine Shi},
  title     = {A Complete Characterization of Game-Theoretically Fair, Multi-Party Coin Toss},
  booktitle = {Advances in Cryptology -- {EUROCRYPT} 2022, Part {I}},
  series    = {LNCS},
  volume    = {13275},
  pages     = {120--149},
  publisher = {Springer},
  year      = {2022},
  doi       = {10.1007/978-3-031-06944-4_5}
}

@article{abraham2019leader,
  author    = {Ittai Abraham and Danny Dolev and Joseph Y. Halpern},
  title     = {Distributed Protocols for Leader Election: A Game-Theoretic Perspective},
  journal   = {ACM Transactions on Economics and Computation},
  volume    = {7},
  number    = {1},
  year      = {2019},
  doi       = {10.1145/3303712}
}

@inproceedings{thyagarajan2024sampling,
  author    = {Sri Aravinda Krishnan Thyagarajan and Pratik Soni and Ke Wu},
  title     = {Game-Theoretically Fair Distributed Sampling},
  booktitle = {Advances in Cryptology -- {CRYPTO} 2024, Part {VIII}},
  series    = {LNCS},
  volume    = {14927},
  publisher = {Springer},
  year      = {2024},
  note      = {Full version: Cryptology ePrint Archive, Paper 2024/223}
}

@inproceedings{chan2024permutation,
  author    = {T.-H. Hubert Chan and Qipeng Kuang and Quan Xue},
  title     = {Game-Theoretically Secure Distributed Protocols for Fair Allocation in Coalitional Games},
  booktitle = {Proceedings of the 24th International Conference on Autonomous Agents and Multiagent Systems ({AAMAS} 2025)},
  publisher = {IFAAMAS},
  year      = {2025},
  note      = {Full version: arXiv:2412.19192}
}
\endgroup
 
\end{document}